\documentclass[11pt,a4paper]{article}

\usepackage[T1]{fontenc}
\usepackage[utf8]{inputenc}
\usepackage[a4paper,left=2.4cm,right=2.4cm,
top=2.4cm,bottom=2.4cm]{geometry}

\usepackage{amsmath,amsfonts,amssymb,amsthm}
\usepackage{mathtools,mathrsfs}
\usepackage{graphicx}
\usepackage{xcolor}
\usepackage{enumitem}
\usepackage{booktabs}
\usepackage{float}
\usepackage[numbers,sort,compress,square]{natbib}
\usepackage{tikz} 
\usepackage[draft=false]{hyperref}
\hypersetup{
colorlinks=true, 
breaklinks=true, 
urlcolor= blue, 
linkcolor= red, 
citecolor=blue, 
pdftitle={}, 
pdfauthor={}, 
pdfsubject={} 
}

\allowdisplaybreaks[2]

\theoremstyle{plain}
\newtheorem{thm}{Theorem}[section]
\newtheorem{cor}[thm]{Corollary}
\newtheorem{lem}[thm]{Lemma}
\newtheorem{prop}[thm]{Proposition}
\newtheorem{ass}[thm]{Assumption}

\theoremstyle{definition}

\newtheorem{example}{Example}[section]

\theoremstyle{remark}
\newtheorem{rem}{Remark}[section]
\numberwithin{equation}{section}

\renewcommand{\ge}{\geqslant}
\renewcommand{\le}{\leqslant}

\newcommand{\E}{\mathbb E}
\newcommand{\BP}{\mathbb P}
\newcommand{\g}{\mathbf w}

\newcommand{\1}{\mathbf 1}

\newcommand{\dd}{\mathop{}\!\mathrm d}
\newcommand{\dr}{\mathop{}\!\mathrm d r}
\newcommand{\ds}{\mathop{}\!\mathrm d s}
\newcommand{\dt}{\mathop{}\!\mathrm d t}

\newcommand{\dz}{\mathop{}\!\mathrm d z}
\newcommand{\dw}{\mathop{}\!\mathrm d W}
\newcommand{\ddp}{\mathop{}\!\mathrm d p}

\DeclareMathOperator{\CE}{CE}
\DeclareMathOperator{\sgn}{sgn}
\DeclareMathOperator{\Cov}{Cov}
\DeclareMathOperator{\supp}{supp}
\DeclareMathOperator*{\argmax}{arg\,max}

\DeclareMathOperator*{\esssup}{ess\,sup}
\DeclareMathOperator{\AC}{AC}

\newif\ifredline
\redlinefalse   

\newcommand{\paperfig}[4][0.96]{%
	\begin{figure}[H]
		\centering
		\IfFileExists{#2}{%
			\includegraphics[width=#1\linewidth]{#2}%
		}{%
			\ifredline
			\fbox{%
				\parbox[c][3.0cm][c]{0.88\linewidth}{%
					\centering
					\small\ttfamily\detokenize{#2}%
				}%
			}%
			\else
			\includegraphics[width=#1\linewidth]{#2}%
			\fi
		}%
		\caption{#4}
		\label{#3}
	\end{figure}%
}

\title{\textbf{Optimal Insurance Design with an Intractable Claim
		under Dependence Ambiguity}}

\author{
	Jiacheng Fan\thanks{
		Department of Applied Mathematics,
		The Hong Kong Polytechnic University,
		Hong Kong SAR, China.
		Email:
		\href{mailto:jiacheng.fan@polyu.edu.hk}
		{jiacheng.fan@polyu.edu.hk}
	}
	\and
	Zuo Quan Xu\thanks{
		Department of Applied Mathematics,
		The Hong Kong Polytechnic University,
		Hong Kong SAR, China.
		Email:
		\href{mailto:maxu@polyu.edu.hk}
		{maxu@polyu.edu.hk}
	}
}

\date{}

\begin{document}
	
	\maketitle
	\thispagestyle{empty}
\begin{abstract}
	We study optimal insurance for a primary loss alongside an
	uninsurable background risk with known marginals under Huber
	contamination dependence ambiguity. The buyer selects a no-sabotage
	indemnity, finances its distortion premium from wealth, and
	maximises worst-case expected utility. One anti-comonotonic mixture
	is uniformly least favourable, yielding layerwise and three-region
	characterisations, full-insurance and policy-limit thresholds, and
	nonquadratic tail welfare costs. Ambiguity lowers dependence
	exposure, yet under prudence, it reduces expenditure across open
	classes of smooth reference densities despite rising gross hedging
	gains. We also establish payment comparisons and deductible conditions, and show that under exponential utility the problem is equivalent to a rank-dependent utility
	model whose attainable probability weights are characterised by
	convex order.
\end{abstract}

		\medskip
		
		
		\medskip
		
		
		\medskip
		
		
		\medskip
		
	
	
\section{Introduction}
\label{sec:intro}

Insurance transfers risk by conditioning payments on an observable
loss. Yet the financial consequences of the underlying event are
rarely fully contractible. A property owner may insure physical
damage while remaining exposed to post-loss reconstruction inflation
or lost rental income; a firm may hedge a directly observable
operating loss without being able to insure the accompanying
disruption to its business---or, conversely, market adjustments may
partially offset the damage.\footnote{For instance, in its 2024
	catastrophe programme, \citet[pp.~3, 7]{citizens2024program}
	secured approximately USD~630 million of residential cover above
	a USD~3.514 billion attachment while excluding non-residential
	claims, noting that a severe residential storm can produce very
	different return-period severities across residential and
	commercial portfolios. Conversely, during the 2024 Red Sea
	disruption, \citet[p.~8]{maersk2024q3} reported a 54\%
	year-on-year rise in ocean freight rates alongside a 14\%
	increase in bunker consumption from rerouting.}
In such settings, the value of insurance depends not only on the
distribution of the insured loss, but also on the financial
circumstances in which each indemnity payment is received.

To analyse this interaction under model uncertainty, we study a
risk-averse policyholder facing a contractible primary loss $X\ge0$
and an uninsurable, possibly signed secondary cash flow $Y$, which
we call an intractable claim following \citet{hou2016robust} and
\citet{li2023robust}. Both marginal distributions are known, whereas
the joint dependence is imperfectly specified: the policyholder
holds a reference joint law $C_0$ and evaluates no-sabotage
indemnities by the maxmin expected utility criterion of
\citet{GilboaSchmeidler1989} over fixed-marginal
$\epsilon$-contamination sets around $C_0$ motivated by
\citet{huber1964robust} and \citet{NishimuraOzaki2006}, financing a
general distortion premium directly out of initial wealth. As the
ambiguity radius $\epsilon\in[0,1]$ varies from full confidence in
$C_0$ to complete dependence uncertainty, both marginal
distributions, preferences, and the prices of all insurance layers
remain fixed. Changes in contract structure or expenditure therefore
arise solely from uncertainty about which secondary outcomes
accompany which primary losses---neither from a shift in the
actuarial distribution of $X$ nor from a repricing of coverage.

Within this framework, greater concern about adverse dependence
associates large insurance payments with states in which the
policyholder faces additional financial distress, so it is natural
to expect her to purchase more insurance. We show that this
intuition can fail in a particularly strong sense: \emph{optimal
	insurance expenditure can fall strictly even when the gross
	marginal hedging benefit of every insurance layer increases}.
The reason is that insurance payments and insurance premiums
transfer wealth in fundamentally different ways. An additional unit
of coverage on a loss layer delivers wealth only when the primary
loss exceeds that layer, whereas its premium reduces wealth in every
state. Adverse dependence can raise both the marginal utility of an
insurance payment and the marginal utility of the wealth required to
finance it, and insurance demand is governed by their relative
adjustment. Under prudence (\citet{kimball1990precautionary}), the
wealth effect can dominate even when the gross hedging benefit rises
strictly throughout the loss distribution.

Our analysis develops four main sets of results. First, we establish
the robust reduction and the local geometry of optimal contracts for
arbitrary distortion premiums. Because the premium depends only on
the primary-loss marginal and retention is nondecreasing, a single
anti-comonotonic mixture
$C_\epsilon^*=(1-\epsilon)C_0+\epsilon C^-$ is uniformly least
favourable across all admissible contracts
(Proposition~\ref{prop:wc_coupling}), reducing the maxmin design to
a strictly concave quantile programme whose unique solution varies
continuously in $\epsilon$ (Lemma~\ref{thm:exist_unique_K}).
Financing premiums out of wealth yields a layerwise switching rule
comparing the buyer's marginal-utility-weighted tail probability
against the insurer's loaded distorted tail probability
(Theorem~\ref{lem:vi}). Locally, comparing a net hedging gradient
against a pricing gradient partitions loss ranks into full marginal
coverage, coinsurance, and retention (Theorem~\ref{thm:shape}),
generating multi-segment alternating schedules under inverse-$S$
pricing and collapsing under exponential utility to a parameter-free
double-obstacle boundary-value problem
(Proposition~\ref{prop:obstacle} and
Corollary~\ref{cor:cara_ode_global}).

Second, we characterise both boundaries of coverage and uncover a
phase transition in welfare sensitivity. Full insurance drives dependence exposure to zero and, once optimal,
stays optimal at every larger radius. We establish a necessary and
sufficient condition for full insurance together with the critical
threshold $\epsilon_{\mathrm{full}}$ (Theorem~\ref{thm:full}) and
attainability conditions at both ends of the loss distribution
(Corollary~\ref{cor:attain}). In particular, full coverage can arise
even when every layer costs more than its expected payout---either
through a positive no-loss probability under positive proportional
loading, or without a no-loss atom under concave distortion loading
when hedging outpaces pricing (Proposition~\ref{prop:fair}). At
the upper tail, when the distortion has infinite slope at zero,
bounded secondary losses always induce an endogenous policy limit,
whereas a sufficiently heavy unbounded adverse secondary tail
restores full marginal coverage at every $\epsilon>0$---governed
under exponential utility by two logarithmic tail indices
(Proposition~\ref{prop:tail_race} and
Corollary~\ref{cor:tail_index}). Although optimal indemnities
converge uniformly as $\epsilon\downarrow0$, an arbitrarily small
ambiguity radius flips the terminal marginal slope from zero to one;
we derive exact asymptotic laws for both the probability width
$s_\epsilon$ and monetary width $L(s_\epsilon)$ of this terminal
layer (Theorem~\ref{thm:tail_width}). For bounded secondary claims,
the reference-law welfare cost of designing at radius $\epsilon$
obeys classical quadratic scaling $\mathcal P_\epsilon(C_0)=O(\epsilon^2)$;
for unbounded secondary tails, however, the revived terminal layer
can dominate the bulk quadratic perturbation, yielding exact
nonquadratic scaling
(Theorem~\ref{thm:tail_welfare}), illustrated by an explicit
decreasing absolute risk aversion (DARA) model with
$\mathcal P_\epsilon(C_0)\asymp\epsilon^{7/4}$
(Example~\ref{ex:nonquadratic}).

Third, we resolve how dependence ambiguity moves exposure,
expenditure, and indemnity schedules across partial coverage.
Greater ambiguity always lowers the optimal contract's dependence
exposure---the utility gap between $C_0$ and $C^-$
(Proposition~\ref{prop:exposure})---while under prudence raising
both the gross hedging benefit of every layer and the marginal value
of wealth (Proposition~\ref{prop:two_marginal_effects}). To order
global expenditure after all layers reoptimise, we prove a
contract-free interval comparison principle
(Theorem~\ref{prop:general_falling}) and deduce a primitive
contraction criterion from necessarily retained layers
(Proposition~\ref{prop:primitive_contraction}). Complementarily, by applying a level-crossing principle to total
wealth outflows (Proposition~\ref{prop:global_Y_reallocation}), we
obtain distinct conditions along the initial optimal outflow for
three comparative-statics regimes: single-crossing gross indemnities,
higher expenditure with single-crossing net payments $I(x)-\pi$, and
pointwise higher gross indemnities.
 For
general smooth reference laws---including independence and
negatively correlated Gaussian copulas---this yields primitive
expenditure monotonicity and, under DARA with monotone likelihood
ratio dependence, pointwise indemnity dominance without presupposing
the direction of spending (Corollary~\ref{cor:general_independence}).
Combining our downward and upward criteria via Bernstein copula
constructions, we prove a universal smooth contraction theorem: for
any strictly prudent utility, arbitrary distortion with a mandatory
retention region, and bounded continuous secondary
claim, there exists a relatively $C^0$-open class of smooth,
strictly positive reference copula densities yielding strictly
decreasing expenditure on $[0,1]$ even though every layer's gross
hedging benefit rises strictly at every fixed contract; when the primitive ratio condition is bounded away from equality,
this effect persists across a smooth expanding neighbourhood of
independence (Theorem~\ref{thm:smooth_reversal}), as illustrated
under DARA preferences and strictly concave pricing with strict
coinsurance (Example~\ref{ex:smooth_dara_reversal}).

Fourth, we establish global conditions for straight-deductible
optimality and uncover a structural duality under exponential
utility. Without imposing differentiability, we give two sufficient
routes---a pricing condition and a hedging condition---under which
the optimal contract collapses to a straight deductible
(Theorem~\ref{thm:ded} and Corollary~\ref{cor:cara_ded}), where
expenditure is monotone in $\epsilon$ in the exact direction
dictated by the insured-state marginal-utility share
(Proposition~\ref{thm:demand}). Separately, under exponential
utility, changing variables to the pricing rank converts distortion
pricing into expected-value pricing and yields an exact
rank-dependent utility (RDU) formulation---extending the link
between exponential utility and probability distortion in
\citet{li2023robust}---whose probability weighting function
$\omega_\epsilon$ shifts weight monotonically towards larger losses
as $\epsilon$ rises (Proposition~\ref{prop:induced_rdu}). This duality unifies
our exponential-utility shape, full-insurance, and expenditure
comparisons geometrically, explaining why a first-order shift in
induced weights can still coexist with falling expenditure whereas
a monotone likelihood ratio ordering forces pointwise dominance.
Solving the converse problem via the martingale coupling theorem of
\citet{strassen1965}, we prove that convex order characterises
precisely which probability weighting functions can be generated
from a prescribed secondary marginal
(Theorem~\ref{thm:rdu_attainability}).

Our work contributes to three strands of literature. First, in
insurance with background risk (see \citet{doherty1983optimal};
\citet{dana2007optimal}; \citet{chi2018higher};
\citet{lu2018optimal}; \citet{chi2020optimal}), the joint
distribution is typically known and pricing is linear; in
particular, \citet{chi2020optimal} characterise optimal no-sabotage
contracts and correlated-risk exceptions to
\citet{mossin1968aspects} (see also \citet{hong2011mossin}) under
general known dependence. Our precautionary wealth channel echoes
\citet{eeckhoudt1991increases}, who show that a mean-preserving
spread below a deductible can raise the deductible under prudence,
while \citet{AlaryGollierTreich2013}, \citet{gollier2014ambiguous},
\citet{wang2024background}, and \citet{chipeterwei2025straight}
analyse insurance demand under marginal or smooth ambiguity. Fixing
both marginals isolates pure dependence ambiguity and establishes
universal expenditure contraction under smooth reference densities,
concave pricing, coinsurance, and strictly rising gross hedging
gains across all loss layers.

Second, within robust insurance and portfolio optimisation,
\citet{carlier2003epsilon} study contaminated utilities,
\citet{birghila2023optimal} and \citet{boonen2024robust} study
distributionally robust insurance design, and \citet{chi2022goal}
and \citet{fadina2025multivariate} study dependence uncertainty
under a goal-reaching criterion and multivariate contractible
reinsurance, respectively. Leaving one exposure uninsurable creates
the hedging-versus-wealth trade-off driving our demand and boundary
results. Our modelling of an intractable claim builds directly on
\citet{hou2016robust}, \citet{li2023robust}, and
\citet{chen2026alpharobust}; extending the exponential-utility
probability-distortion link in \citet{li2023robust} to endogenous
distortion-premium insurance motivates our induced RDU
representation and convex-order attainability theorem.

Third, our layerwise analysis connects to the marginal
indemnification approach of \citet{assa2015optimal} and
\citet{zhuang2016marginal} and to distortion pricing
(\citet{wang1996premium}; \citet{young1999optimal}), as well as
studies of belief heterogeneity and probability weighting
(\citet{chi2019deductible}; \citet{chi2020belief};
\citet{liang2022}; \citet{jaspersen2023weighting}). Our obstacle
formulation relates to rank-dependent insurance and
ruin-minimisation problems (\citet{bernard2015optimal};
\citet{xu2019rdu}; \citet{jin2024moral}; \citet{xu2025moral}),
extending the double-obstacle approach to an endogenous
wealth-coupled kernel that becomes parameter-free under exponential
utility, while providing endogenous counterparts to the exogenous
policy limits of \citet{cummins2004demand} and nonquadratic welfare
asymptotics for unbounded tails.

The remainder of the paper is organised as follows.
Section~\ref{sec:formulation} introduces the model, derives the
uniform least-favourable coupling, and establishes well-posedness
and stability in $\epsilon$. Section~\ref{sec:main} proves the
layerwise optimality rule and the local three-region shape theorem.
Section~\ref{sec:tail} characterises the boundaries of coverage---%
full insurance, endogenous policy limits, exact terminal-layer
widths, and the quadratic-versus-nonquadratic dichotomy in welfare
sensitivity. Section~\ref{sec:expenditure} develops the comparative statics of
dependence exposure, endogenous expenditure, and gross and net
payments, culminating in the universal smooth expenditure-reversal
theorem.
Section~\ref{sec:demand} characterises straight-deductible
optimality and the direction of expenditure within that regime,
Section~\ref{sec:rdu} develops the induced rank-dependent duality
and convex-order attainability characterisation under exponential
utility, and Section~\ref{sec:conclusion} concludes. Technical
proofs, the global obstacle equivalence, discretisation consistency,
and supplementary examples are collected in the appendices.
	
	\section{Model and Robust Reduction}
	\label{sec:formulation}
	
	\subsection{The insurance-design problem}
	\label{subsec:setup_dist}
	
	The policyholder has initial wealth $\varpi>0$ and faces a
	contractible primary loss $X\ge0$ and an intractable claim $Y$.
	The indemnity $I(X)$ depends on the realised primary loss,
	whereas $Y$ enters the policyholder's wealth but lies outside
	the contract. The marginal distributions $F_X$ and $F_Y$ are
	known. The policyholder holds a reference joint law $C_0$ but
	does not fully trust its dependence specification.
	
	The policyholder chooses the indemnity before either outcome
	is realised and pays its premium $\Pi_{\g}(I)$ directly out
	of initial wealth. Writing $\mathfrak F$ for the class of
	admissible indemnities, her design problem is
	\begin{equation}
		\label{eq:endogenous_premium_primal}
		\sup_{I\in\mathfrak F}
		\inf_{D\in\mathcal C_\epsilon}
		\E_D\left[
		u\bigl(\varpi-\Pi_{\g}(I)-X+I(X)+Y\bigr)
		\right].
	\end{equation}
	
	\begin{ass}[Utility function]
		\label{ass:u}
		The function $u:\mathbb R\to\mathbb R$ satisfies
		$u\in C^2(\mathbb R)$ with $u'>0$ and $u''<0$ everywhere.
	\end{ass}
	
	Let $\mathcal C$ denote the Fr\'echet class of all joint
	laws of $(X,Y)$ with marginals $F_X$ and $F_Y$.
	Given $C_0\in\mathcal C$, we model dependence ambiguity
	through the $\epsilon$-contamination set of \citet{huber1964robust}:
	\begin{equation}
		\label{eq:Ceps}
		\mathcal C_\epsilon
		:=
		\bigl\{
		(1-\epsilon)C_0+\epsilon C:C\in\mathcal C
		\bigr\},
		\qquad 0\le\epsilon\le1.
	\end{equation}
	Convexity of $\mathcal C$ implies
	\[
	\{C_0\}=\mathcal C_0
	\subseteq\mathcal C_{\epsilon_1}
	\subseteq\mathcal C_{\epsilon_2}
	\subseteq\mathcal C_1=\mathcal C,
	\qquad
	0\le\epsilon_1<\epsilon_2\le1.
	\]
	Indeed, the contaminating law at radius $\epsilon_1$
	can be mixed with $C_0$ to obtain an admissible
	contaminating law at radius $\epsilon_2$.
	Thus $\epsilon$ measures the extent of ambiguity about
	dependence.
	
	The intractable claim $Y$ is a net secondary cash flow:
	positive realisations correspond to gains or recoveries,
	and negative realisations represent additional losses.
	We assume that changing the indemnity on $X$ does not alter
	the underlying risks or their joint law. The indemnity belongs to the admissible class
	\begin{equation}
		\label{eq:feas_class}
		\mathfrak F
		:=
		\left\{
		f:[0,\infty)\to[0,\infty):
		\begin{array}{l}
			f\text{ is absolutely continuous},
			f(0)=0,\quad 0\le f'\le1\text{ a.e.}
		\end{array}
		\right\}.
	\end{equation}
	Write $R(x):=x-I(x)$ for the retained loss.
	Clearly $I\in\mathfrak F$ if and only if
	$R\in\mathfrak F$, so both the indemnity and the retention
	are nondecreasing in the primary loss.
These are the standard no-sabotage or incentive-compatibility
constraints (\citet{huberman1983optimal}; \citet{carlier2003pareto};
\citet{xu2019rdu}), which rule out ex-post moral hazard where the
insured might conceal or exaggerate realised losses.
	The insurer charges a distortion premium:
	\begin{equation}
		\label{eq:dist_premium}
		\Pi_{\g}(I)
		:=
		(1+\theta)\int_0^\infty
		\g\bigl(\BP(I(X)\ge z)\bigr)\dz,
		\qquad \theta\ge0,
	\end{equation}
	where $\theta$ is the proportional safety loading and
	$\g$ is the pricing distortion satisfying the following assumption.
	
	\begin{ass}
		\label{ass:dist}
		The function $\g:[0,1]\to[0,1]$ is continuous on $[0,1]$,
		twice continuously differentiable on $(0,1)$, and satisfies
		$\g(0)=0$, $\g(1)=1$, and $\g'(s)>0$ for all $s\in(0,1)$.
		The endpoint limits
		\[
		\g'(0^+):=\lim_{s\downarrow0}\g'(s),
		\qquad
		\g'(1^-):=\lim_{s\uparrow1}\g'(s)
		\]
		exist in the extended real line $(0,+\infty]$.
	\end{ass}
	
	Assumption~\ref{ass:dist} places no restriction on the sign of
	$\g''$. When $\g(s)=s$, \eqref{eq:dist_premium} yields the
	expected-value premium $(1+\theta)\E[I(X)]$. A concave distortion,
	such as $\g(s)=s+\delta s(1-s)$ with $0<\delta<1$, charges premiums
	no smaller than expected-value pricing at the same loading, whereas a
	convex distortion reverses the comparison. Assumption~\ref{ass:dist}
	also accommodates inverse-$S$ catastrophe distortions, including the
	two-parameter Wang transform
	$\g(s)=\Phi_{\mathrm N}(a_{\g}+b_{\g}\Phi_{\mathrm N}^{-1}(s))$ with $0<b_{\g}<1$ (\citet{wang2000class}) and the Prelec transform
	(\citet{prelec1998probability}),  where $\Phi_{\mathrm N}$ denotes the
	standard normal distribution function.
	
	\subsection{Loss ranks and admissible retentions}
	\label{subsec:known_coupling}
	
	For any distribution function $F$, its quantile is the
	left-continuous generalised inverse
	\begin{equation}
		\label{quantile_definition}
		F^{-1}(p):=\inf\{x\in\mathbb R:F(x)\ge p\},
		\qquad 0<p<1.
	\end{equation}
	Write $Q_X:=F_X^{-1}$ and $Q_v:=F_Y^{-1}$, with endpoint
	values defined by one-sided limits.
	Unless stated otherwise, $Q_v(1)<\infty$; the case
	$Q_v(0)=-\infty$ is permitted.
	
	\begin{ass}[Loss distribution]
		\label{ass:quantile}
		The quantile $Q_X$ is absolutely continuous on $[0,1]$,
		with $Q_X(0)=0$ and
		$\bar x:=Q_X(1)=\operatorname{ess\,sup}X\in(0,\infty)$.
		Setting $m_0:=F_X(0)\in[0,1)$, the quantile density
		$q:=Q_X'$ vanishes a.e.\ on $[0,m_0]$ and is continuous
		and strictly positive on $(m_0,1)$.
	\end{ass}
	Under Assumption~\ref{ass:quantile}, we may use the
	representation $X=Q_X(U)$ with $U\sim\mathrm{Unif}(0,1)$. Every coupling of $(U,Y)$ with uniform first marginal
	and secondary marginal $F_Y$ induces a coupling of $(X,Y)$.
	Conversely, given a coupling of $(X,Y)$ and an independent
	uniform variable $V$, the choice
	\[
	U=m_0V\1_{\{X=0\}}+F_X(X)\1_{\{X>0\}}
	\]
	provides such a representation.
	When $m_0>0$, the lift to $(U,Y)$ is not unique.
	We fix an arbitrary lift of the reference law and continue
	to denote the resulting rank couplings by
	$\mathcal C,C_0$ and $\mathcal C_\epsilon$.
	It is easy to see that all contract values are independent of the chosen lift.

	For an admissible retention $R$, define
	\[
	K(p):=R(Q_X(p)),\qquad 0\le p\le1.
	\]
	Since $0\le R'\le1$ a.e., an increase in the primary loss
	cannot raise retention by more than the loss increment:
	\begin{equation}
		\label{eq:increment}
		0\le K(t)-K(s)\le Q_X(t)-Q_X(s),
		\qquad 0\le s<t\le1.
	\end{equation}
	Consequently, every admissible retention induces a quantile
	retention in
	\[
	\mathfrak R
	:=
	\bigl\{
	K\in\AC[0,1]:
	K(0)=0,\quad 0\le K'\le q\text{ a.e.}
	\bigr\}.
	\]
	And for any $K\in\mathfrak R$ , one may map it back to an admissible
	contract via
	\[
	R(x)=K(F_X(x)),
	\qquad
	I(x)=x-K(F_X(x)),
	\qquad 0\le x\le\bar x.
	\]
	The indemnity can be extended constantly as $I(x)=I(\bar{x})$ for $x>\bar x$.
	Indeed, $K\equiv0$ on $[0,m_0]$, and applying
	\eqref{eq:increment} at $s=F_X(x_1)$ and $t=F_X(x_2)$ gives
	\[
	0\le R(x_2)-R(x_1)\le x_2-x_1.
	\]
	The quantile formulation therefore entails no loss of
	generality.
	Define the distorted rank distribution function $W$ and
	the premium-saving functional $B$ by
	\begin{equation}
		\label{eq:W_def}
		W(p):=1-\g(1-p),
		\qquad
		B(K):=\int_0^1K(p)W'(p)\ddp,
		\qquad
		B_{\max}:=B(Q_X).
	\end{equation}
	
	\begin{lem}
		\label{lem:budget_reform}
		Let $I\in\mathfrak F$ have quantile retention
		$K\in\mathfrak R$. Its premium is
		\begin{equation}
			\label{eq:premiumK}
			\begin{aligned}
				\pi(K):=\Pi_{\g}(I)
				&=(1+\theta)\int_0^1
				[Q_X(p)-K(p)]W'(p)\ddp\\
				&=(1+\theta)[B_{\max}-B(K)].
			\end{aligned}
		\end{equation}
	\end{lem}
	
	\begin{proof}
		See Appendix~\ref{app:premium}.
	\end{proof}
	Full insurance has zero retention ($K\equiv0$) and costs
	$\bar\pi:=(1+\theta)B_{\max}$.
	Retaining $K$ rather than purchasing full insurance saves
	$(1+\theta)B(K)$ in premium, so
	$\pi(K)\in[0,\bar\pi]$.
	
	\subsection{Contract evaluation and least-favourable dependence}
	\label{subsec:wc_coupling}
	
	For a deterministic wealth deduction $\xi\in[0,\bar\pi]$
	and a joint law $C\in\mathcal C$, write
	\begin{equation}
		\label{eq:voi_expected_utility}
		F_\xi(K,C)
		:=
		\E_C\left[u(\varpi-\xi+Y-K(U))\right].
	\end{equation}
	For an actual purchase, the deduction equals its endogenous premium
	$\xi=\pi(K)$ and we further assume:
	\begin{ass}
		\label{ass:gint}
		Set $\bar t:=\bar x+\bar\pi$. Assume that
		\[
		\E\left[
		|u(\varpi+Y)|+u'(\varpi+Y-\bar t)
		\right]<\infty.
		\]
	\end{ass}
	For every $z\in[0,\bar t]$, monotonicity and concavity of
	$u$ yield
	\[
	\begin{aligned}
		|u(\varpi+Y-z)|
		\le |u(\varpi+Y)|+\bar t\,u'(\varpi+Y-\bar t), \qquad
		u'(\varpi+Y-z)
		\le u'(\varpi+Y-\bar t).
	\end{aligned}
	\]Assumption~\ref{ass:gint} therefore supplies integrable
	utility and marginal-utility envelopes across all admissible
	contracts and couplings. Let $\nu_C(p,\dd y)$ denote a regular conditional distribution
	of $Y$ given $U=p$ under $C$, and define
	\begin{equation}
		\label{eq:kernels}
		\begin{aligned}
			\widehat U_C(p,k)
			&:=\int_{\mathbb R}
			u(\varpi+y-k)\,\nu_C(p,\dd y),\\
			\mathfrak m_C(p,k)
			&:=\int_{\mathbb R}
			u'(\varpi+y-k)\,\nu_C(p,\dd y).
		\end{aligned}
	\end{equation}
	Then
	\begin{equation}
		\label{eq:quantile_obj}
		F_\xi(K,C)
		=
		\int_0^1
		\widehat U_C(p,\xi+K(p))\ddp.
	\end{equation}
	For a.e.\ $p$, due to the concavity of $u(\cdot)$, $\widehat U_C(p,\cdot)$ is strictly decreasing and
	strictly concave on $[0,\bar t]$, with
	$\partial_k\widehat U_C=-\mathfrak m_C$; in particular,
	$\mathfrak m_C(p,\cdot)$ is positive and strictly increasing. We now
	solve the inner minimisation in \eqref{eq:endogenous_premium_primal}.
	\begin{prop}
		\label{prop:wc_coupling}
		Let $C^-$ be the law of $(U,Q_v(1-U))$ and define
		\begin{equation}
			\label{eq:wc_coupling_result}
			C_\epsilon^*:=(1-\epsilon)C_0+\epsilon C^-.
		\end{equation}
		For every $K\in\mathfrak R$, $\xi\in[0,\bar\pi]$
		and $\epsilon\in[0,1]$,
		\begin{align}
			\inf_{D\in\mathcal C_\epsilon}F_\xi(K,D)
			&=F_\xi(K,C_\epsilon^*)\notag\\
			&=F_\xi(K,C_0)
			-\epsilon[F_\xi(K,C_0)-F_\xi(K,C^-)].
			\label{eq:adv_prob}
		\end{align}
		In particular, $C_\epsilon^*$ is uniformly least favourable
		across all admissible contracts when $\xi=\pi(K)$.
	\end{prop}
	
	\begin{proof}
		Fix $K$ and $\xi$, and put $Z=-K(U)$.
		The function
		\[
		(z,y)\longmapsto-u(\varpi-\xi+z+y)
		\]
		is supermodular because its cross-partial derivative is
		$-u''(\varpi-\xi+z+y)>0$.
	The fixed-marginal rearrangement inequality
	(\citet{hardy1952inequalities}; \citet{ruschendorf1980inequalities};
	\citet{muller1997stop}) therefore implies that expected utility
		is minimised by a comonotonic coupling of $Z$ and $Y$.
		Since $K$ is nondecreasing, this coupling is realised
		by $(U,Q_v(1-U))$.
		
		Finally, $F_\xi(K,\cdot)$ is affine in its law.
		Substitution of the contamination representation
		\eqref{eq:Ceps} gives \eqref{eq:adv_prob}.
		Because the premium
		is invariant to the choice of coupling, the argument applies directly to $\xi=\pi(K)$.
	\end{proof}
	
	We record a standard negative dependence notion used in several
	results below. Under a coupling $C\in\mathcal C$, we say that $Y$ is
	\emph{stochastically decreasing} in $U$ if a regular conditional
	distribution $\nu_C$ satisfies
	\begin{equation}
		\label{eq:reference_sd}
		\BP_C(Y>y\mid U=p_2)\le\BP_C(Y>y\mid U=p_1)
		\qquad\text{for all }y\in\mathbb R\text{ and }0<p_1<p_2<1
	\end{equation}
	(\citet[Definition~5.2.9]{nelsen2006copulas}); equivalently,
	$p\mapsto\E_C[f(Y)\mid U=p]$ is nonincreasing on $(0,1)$ for every
	nondecreasing function $f$ whose expectation exists
	(\citet[Definition~2.1(ii)]{dana2007optimal}). Because
	$y\mapsto u'(\varpi+y-k)$ is decreasing, \eqref{eq:reference_sd}
	ensures that $p\mapsto\mathfrak m_C(p,k)$ is nondecreasing on
	$(0,1)$ for every $k\in[0,\bar t]$ (via monotone truncation under
	Assumption~\ref{ass:gint} when $Y$ is unbounded below). Both the
	independence coupling and the adverse coupling $C^-$, as well as all
	their mixtures, satisfy \eqref{eq:reference_sd}.
	
	\subsection{The endogenous quantile problem}
	\label{subsec:quantile}
	
	Put $g(p):=\varpi+Q_v(1-p)$. Because $C_0$ and $C^-$
	share the same uniform first marginal,
	\begin{align}
		\widehat U_\epsilon(p,k)
		&=(1-\epsilon)\widehat U_{C_0}(p,k)
		+\epsilon u(g(p)-k),
		\label{eq:Ueps}\\
		\mathfrak m_\epsilon(p,k)
		&=(1-\epsilon)\mathfrak m_{C_0}(p,k)
		+\epsilon u'(g(p)-k).
		\label{eq:meps}
	\end{align}
	Define
	\[
	J_\epsilon(K;\xi)
	:=
	F_\xi(K,C_\epsilon^*)
	=
	\int_0^1\widehat U_\epsilon(p,\xi+K(p))\ddp.
	\]
	The total outflow of $K\in\mathfrak R$ is
	\[
	T_K(p):=\pi(K)+K(p).
	\]
	For any $C\in\mathcal C$, denote the endogenous-premium
	expected utility of $K$ under $C$ by
	\begin{equation}
		\label{eq:FKC}
		F(K,C)
		:=
		F_{\pi(K)}(K,C)
		=
		\E_C[u(\varpi+Y-T_K(U))].
	\end{equation}
	By Proposition~\ref{prop:wc_coupling}, the robust insurance-design
	problem \eqref{eq:endogenous_premium_primal} reduces to the
	endogenous quantile optimisation problem
	\begin{equation}
		\label{eq:master_obj}
		\sup_{K\in\mathfrak R} J_\epsilon\bigl(K;\pi(K)\bigr)
		=\sup_{K\in\mathfrak R} F(K,C_\epsilon^*).
	\end{equation}
	
\begin{lem}
	\label{thm:exist_unique_K}
	The feasible set $\mathfrak R$ is compact and convex in
	$C([0,1])$. For each $\epsilon\in[0,1]$,
	problem~\eqref{eq:master_obj} admits a unique maximiser
	$K_\epsilon$, and the map $\epsilon\mapsto K_\epsilon$ is
	continuous on $[0,1]$ in the uniform norm.
\end{lem}
	
	\begin{proof}
		See Appendix~\ref{app:proof_exist_unique_K}.
	\end{proof}
	
	By Lemma~\ref{thm:exist_unique_K}, we denote the unique optimal
	retention by
	\[
	K_\epsilon:=\argmax_{K\in\mathfrak R} F(K,C_\epsilon^*),
	\]
	the corresponding optimal indemnity by
	$I_\epsilon(x):=x-K_\epsilon(F_X(x))$, and the optimal expenditure
	by $\pi_\epsilon:=\pi(K_\epsilon)$. We also write $\Pi$ for the
	independence coupling.
	
	\section{Optimal Contracts}
	\label{sec:main}
	
	\subsection{The layerwise optimality rule}
	\label{subsec:vi_rule}
	
	By Lemma~\ref{thm:exist_unique_K}, problem~\eqref{eq:master_obj}
	admits a unique optimal retention $K_\epsilon$. Because the
	objective is concave over the convex set $\mathfrak R$ and the
	premium \eqref{eq:premiumK} is affine in $K$, first-order
	variational conditions are both necessary and sufficient for
	optimality. The next theorem expresses this optimality condition as
	a layerwise switching rule.
	
	\begin{thm}
		\label{lem:vi}
		\label{lem:pointwise}
		Let $\bar K\in\mathfrak R$, set
		\[
		m(p):=\mathfrak m_\epsilon(p,\pi(\bar K)+\bar K(p)),
		\]
		and define
		\begin{equation}
			\label{eq:endogenous_multiplier}
			\lambda:=(1+\theta)\int_0^1m(p)\ddp.
		\end{equation}
		Then $\bar K$ solves \eqref{eq:master_obj} if and only if
		\begin{equation}
			\label{eq:vi}
			\int_0^1[m(p)-\lambda W'(p)]
			[\bar K(p)-K(p)]\ddp\le0
			\qquad\text{for all }K\in\mathfrak R.
		\end{equation}
		Moreover, the switching function
		\begin{equation}
			\label{eq:Phi}
			\begin{aligned}
				\Phi(p)
				&:=-\int_p^1[m(t)-\lambda W'(t)]\dt\\
				&=\lambda\g(1-p)-\int_p^1m(t)\dt
			\end{aligned}
		\end{equation}
		is absolutely continuous on $[0,1]$ with $\Phi(1)=0$,
		and \eqref{eq:vi} is equivalent to
		\begin{equation}
			\label{eq:Kbar_cases}
			\bar K'(p)=
			\begin{cases}
				q(p),&\Phi(p)>0,\\
				\alpha(p)\in[0,q(p)],&\Phi(p)=0,\\
				0,&\Phi(p)<0,
			\end{cases}
			\qquad\text{for a.e.\ }p\in(0,1).
		\end{equation}
	\end{thm}
	
	\begin{proof}
		See Appendix~\ref{app:lem_pointwise}.
	\end{proof}
	
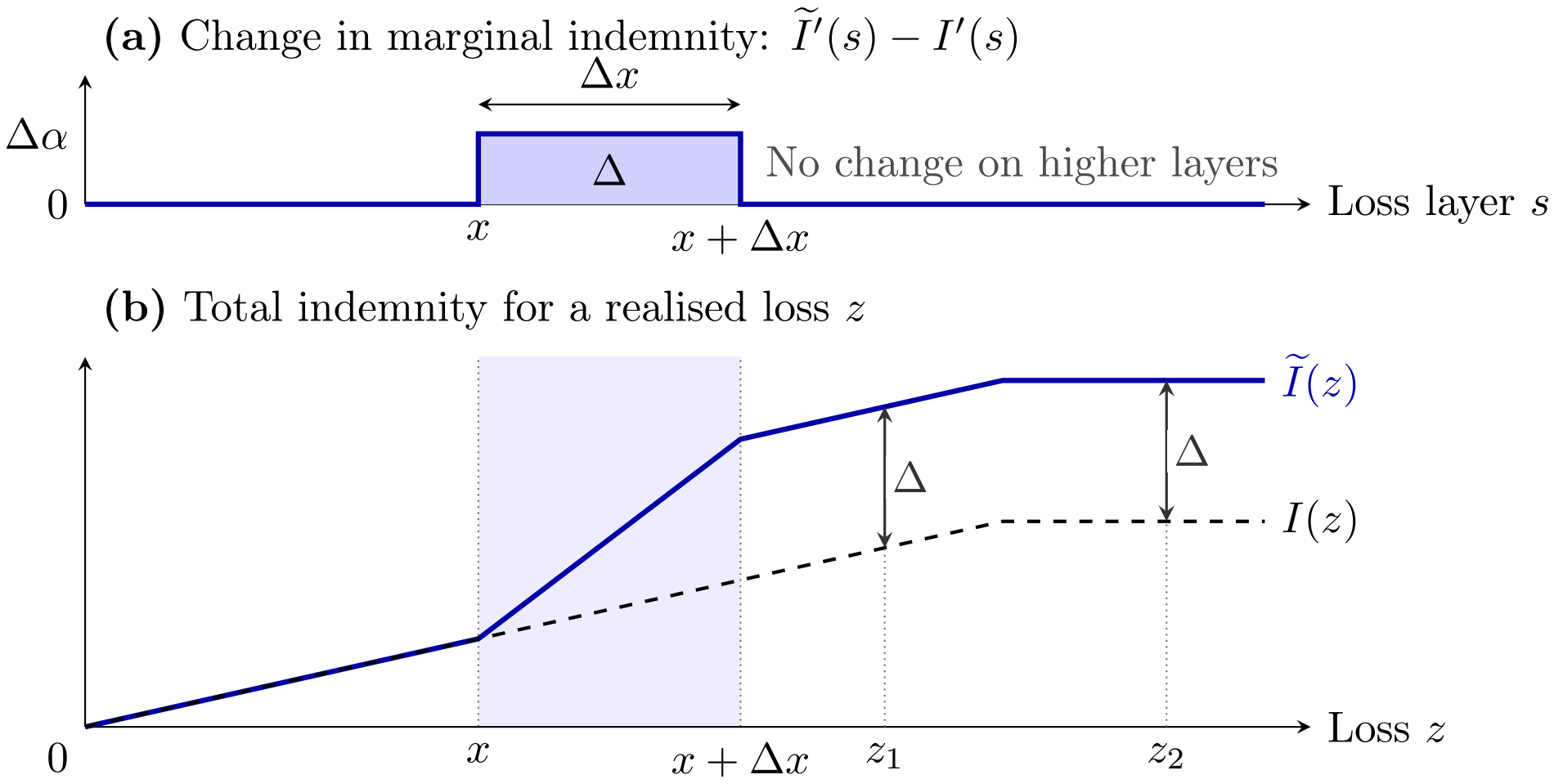
\begin{figure}[H]
		\centering
		\begin{tikzpicture}[
			x=1.06cm, y=0.95cm,
			>=stealth,
			font=\small,
			guide/.style={densely dotted,black!55},
			oldcurve/.style={black,dashed,thick},
			newcurve/.style={blue!65!black,very thick},
			gaparrow/.style={<->,black!80,semithick}
			]
			\begin{scope}[shift={(0,4.45)}]
				\node[anchor=west] at (0,1.45)
				{\textbf{(a)} Change in marginal indemnity:
					$\widetilde I'(s)-I'(s)$};
				\draw[->] (0,0) -- (9.35,0) node[right] {Loss layer $s$};
				\draw[->] (0,0) -- (0,1.10);
				\node[left] at (0,0) {$0$};
				\node[left] at (0,0.60) {$\Delta\alpha$};
				\fill[blue!18] (3,0) rectangle (5,0.60);
				\draw[newcurve] (0,0) -- (3,0) -- (3,0.60)
				-- (5,0.60) -- (5,0) -- (9,0);
				\node at (4,0.29) {$\Delta$};
				\draw[<->] (3,0.85) -- node[above] {$\Delta x$} (5,0.85);
				\node[below] at (3,0) {$x$};
				\node[below] at (5,0) {$x+\Delta x$};
				\node[black!70] at (7.15,0.33)
				{No change on higher layers};
			\end{scope}
			\node[anchor=west] at (0,3.55)
			{\textbf{(b)} Total indemnity for a realised loss $z$};
			\fill[blue!7] (3,0) rectangle (5,3.15);
			\draw[guide] (3,0) -- (3,3.15);
			\draw[guide] (5,0) -- (5,3.15);
			\draw[->] (0,0) -- (9.35,0) node[right] {Loss $z$};
			\draw[->] (0,0) -- (0,3.15);
			\node[below left] at (0,0) {$0$};
			\node[below] at (3,0) {$x$};
			\node[below] at (5,0) {$x+\Delta x$};
			\draw[newcurve]
			(0,0) -- (3,0.75) -- (5,2.45) -- (7,2.95) -- (9,2.95);
			\node[right,blue!65!black] at (9,2.95) {$\widetilde I(z)$};
			\draw[oldcurve] (0,0) -- (7,1.75) -- (9,1.75);
			\node[right] at (9,1.75) {$I(z)$};
			\foreach \xx/\yy/\zlab in {6.1/1.525/z_1,8.25/1.75/z_2}{
				\draw[guide] (\xx,0) -- (\xx,\yy);
				\draw[gaparrow] (\xx,\yy)
				-- node[midway,right,fill=white,inner sep=1.4pt] {$\Delta$}
				(\xx,{\yy+1.20});
				\node[below] at (\xx,0) {$\zlab$};
			}
		\end{tikzpicture}
		\caption{Cumulative impact of a local layer perturbation. Raising
			marginal coverage by $\Delta\alpha$ on $[x,x+\Delta x]$ (panel~a)
			lifts total indemnity by $\Delta=\Delta\alpha\,\Delta x$ at every
			loss above the layer (panel~b)---both where the schedule is
			increasing ($z_1$) and where it is flat ($z_2$).}
		\label{fig:loss_layer}
	\end{figure}

	Theorem~\ref{lem:vi} carries a transparent economic interpretation:
	$-\Phi(p)$ is the net marginal utility of purchasing an incremental
	unit of coverage on the loss layer at $x=Q_X(p)$ ($m_0<p<1$) and
	financing it out of wealth. To see this, raise the marginal
	indemnity rate by $\Delta\alpha>0$ on a narrow band
	$[x,x+\Delta x]$ while leaving all other layers unchanged, creating
	a maximum additional payout $\Delta=\Delta\alpha\,\Delta x$. As
	Figure~\ref{fig:loss_layer} illustrates, because indemnity
	accumulates across layers, this local adjustment delivers the full
	extra payment $\Delta$ in every state $\{X>x\}=\{U>p\}$---even at
	higher losses where the indemnity schedule is flat. Writing
	$\mathcal W:=\varpi+Y-T_{\bar K}(U)$ for terminal wealth under
	$\bar K$ and letting $\Delta x\downarrow0$, the gross marginal
	expected-utility benefit per unit of $\Delta$ is
	$\E_{C_\epsilon^*}[u'(\mathcal W)\1_{\{X>x\}}]=\int_p^1 m(t)\dt$.
	On the cost side, \eqref{eq:premiumK} implies that in the limit
	$\Delta x\downarrow0$, the premium rises by
	$(1+\theta)\int_p^1 W'(t)\dt=(1+\theta)\g(1-p)$ per unit of
	$\Delta$. Because this premium is paid out of wealth in every state,
	each premium dollar forfeits
	$\E_{C_\epsilon^*}[u'(\mathcal W)]=\int_0^1 m(t)\dt$ in expected
	utility. Subtracting the financing cost from the gross benefit
	yields
	\[
	\int_p^1 m(t)\dt-(1+\theta)\g(1-p)\int_0^1 m(t)\dt
	=\int_p^1 m(t)\dt-\lambda\g(1-p)
	=-\Phi(p),
	\]
	identifying $\lambda=(1+\theta)\int_0^1 m(t)\dt$ as the loaded
	shadow value of wealth.
	
	Equivalently, define the unloaded layer benefit--cost ratio
	\begin{equation}
		\label{eq:ell_def}
		\ell(p):=\frac{\displaystyle\int_p^1 m(t)\dt}{\g(1-p)},
		\qquad p<1,
	\end{equation}
	so that $\Phi(p)=\g(1-p)[\lambda-\ell(p)]$. Whenever
	$\ell(p)>\lambda$, insuring layer $p$ dominates holding cash and
	the policy provides full marginal coverage ($I'(x)=1$,
	$\bar K'(p)=0$); whenever $\ell(p)<\lambda$, no additional
	indemnity is purchased on layer $p$ ($I'(x)=0$, $\bar K'(p)=q(p)$);
	and coinsurance can arise only at exact indifference,
	$\ell(p)=\lambda$. Substituting \eqref{eq:endogenous_multiplier}
	into $\ell(p)>\lambda$ expresses this condition as
	\begin{equation}
		\label{eq:endogenous_layer}
		\frac{\E_{C_\epsilon^*}\!\left[u'(\mathcal W)\mid X>x\right]}
		{\E_{C_\epsilon^*}\!\left[u'(\mathcal W)\right]}
		>(1+\theta)\frac{\g(1-p)}{1-p}.
	\end{equation}
	The right-hand side is the insurer's price per dollar of expected
	payout on layer $p$, which stays fixed as dependence ambiguity
	varies, while the left-hand side weighs the hedging value of a
	dollar received in $\{X>x\}$ against the unconditional marginal
	value of wealth.
	
	This layerwise rule immediately identifies a region of losses that
	is never insured. Define the loaded layer price and loaded pricing
	density by
	\begin{equation}
		\label{eq:loaded_layer_price}
		c(p):=(1+\theta)\g(1-p),
		\qquad
		\rho(p):=(1+\theta)W'(p),
	\end{equation}
	so that $c(p)=\int_p^1\rho(t)\dt$. Whenever $c(p)>1$, a marginal
	layer paying at most one dollar costs strictly more than one dollar
	in premium, forcing
	$\Phi(p)=c(p)\int_0^1 m(t)\dt-\int_p^1 m(t)\dt>\int_0^p m(t)\dt\ge0$
	for every admissible contract. Every such layer is therefore
	retained under every dependence specification. Setting
	\begin{equation}
		\label{eq:insurable_threshold}
		s_\theta:=\min\left\{
		1-m_0,\,\g^{-1}\!\left(\frac1{1+\theta}\right)\right\},
		\qquad
		p_\theta:=1-s_\theta,
		\qquad
		d_\theta:=Q_X(p_\theta),
	\end{equation}
	every optimal retention satisfies
	\begin{equation}
		\label{eq:common_retention}
		K_\epsilon(p)=Q_X(p)
		\qquad(0\le p\le p_\theta).
	\end{equation}
	Moreover, although $\rho$ has total mass $1+\theta$ on $[0,1]$, its
	mass over the potentially insurable region $[p_\theta,1]$ satisfies
	\begin{equation}
		\label{eq:price_mass}
		\int_{p_\theta}^1\rho(p)\ddp=c(p_\theta)\le1,
	\end{equation}
	a property that plays a key role in the expenditure comparisons of
	Section~\ref{sec:expenditure}.
	\subsection{Local form and the shape of the optimal contract}
	\label{subsec:local_shape}
	
	Throughout this subsection, let $\bar K(p):=K_\epsilon(p)$,
	$b:=\pi(\bar K)$, $z(p):=b+\bar K(p)$,
	$m(p):=\mathfrak m_\epsilon(p,z(p))$,
	and $\lambda,\Phi$ be given by
	\eqref{eq:endogenous_multiplier} and \eqref{eq:Phi}.
	Define
	\begin{equation}
		\label{eq:G_def}
		G(p):=\frac{\int_0^pm(t)\dt}{\int_0^1m(t)\dt},
		\qquad
		\varphi(p):=\Phi(p)+\lambda W(p).
	\end{equation}
	
	\begin{lem}
		\label{lem:G}
		The function $\varphi$ is absolutely continuous and strictly
		increasing on $[0,1]$, with $\varphi'=m$ a.e.,
		$\varphi(0)=\frac{\theta}{1+\theta}\lambda$, and
		$\varphi(1)=\lambda$. Moreover,
		\begin{equation}
			\label{eq:two_cdf}
			\frac{\varphi(p)}{\lambda}
			=\frac{\theta+G(p)}{1+\theta},
			\qquad
			\Phi(p)=\frac{\lambda}{1+\theta}
			\Bigl[c(p)-\bigl(1-G(p)\bigr)\Bigr].
		\end{equation}
	\end{lem}
	
	\begin{proof}
		Using the definitions of $W$ in \eqref{eq:W_def}, $\Phi$ in
		\eqref{eq:Phi}, and $\varphi$ in \eqref{eq:G_def}, we obtain
		\[
		\varphi(p)
		=\Phi(p)+\lambda W(p)
		=\left[\lambda\g(1-p)-\int_p^1m(t)\dt\right]
		+\lambda\bigl[1-\g(1-p)\bigr]
		=\lambda-\int_p^1m(t)\dt
		\]
		for all $p\in[0,1]$. Because $0\le z(p)\le\bar t$, we have
		$0<m(p)\le\mathfrak m_\epsilon(p,\bar t)$ a.e.\ on $(0,1)$, and
		Assumption~\ref{ass:gint} ensures that
		$\int_0^1\mathfrak m_\epsilon(p,\bar t)\ddp
		=\E[u'(\varpi+Y-\bar t)]<\infty$. Hence $m\in L^1(0,1)$ with
		$m>0$ a.e., which implies that $\varphi$ is absolutely continuous
		on $[0,1]$ with $\varphi'=m$ a.e., and strictly increasing since
		$\varphi(p_2)-\varphi(p_1)=\int_{p_1}^{p_2}m(t)\dt>0$ whenever
		$0\le p_1<p_2\le1$.
		
		Evaluating at $p=1$ gives $\varphi(1)=\lambda$, while
		\eqref{eq:endogenous_multiplier} yields
		$\int_0^1m(t)\dt=\lambda/(1+\theta)>0$ and therefore
		\[
		\varphi(0)
		=\lambda-\int_0^1m(t)\dt
		=\lambda-\frac{\lambda}{1+\theta}
		=\frac{\theta}{1+\theta}\lambda .
		\]
		Moreover, by \eqref{eq:G_def} and \eqref{eq:endogenous_multiplier},
		\[
		\int_p^1m(t)\dt
		=\int_0^1m(t)\dt-\int_0^pm(t)\dt
		=\bigl[1-G(p)\bigr]\int_0^1m(t)\dt
		=\frac{\lambda}{1+\theta}\bigl[1-G(p)\bigr].
		\]
		Substituting this identity into $\varphi(p)=\lambda-\int_p^1m(t)\dt$
		and dividing by $\lambda>0$ gives
		\[
		\frac{\varphi(p)}{\lambda}
		=1-\frac{1-G(p)}{1+\theta}
		=\frac{\theta+G(p)}{1+\theta}.
		\]
		Finally, substituting the same tail integral together with
		$c(p)=(1+\theta)\g(1-p)$ from \eqref{eq:loaded_layer_price} into
		\eqref{eq:Phi} yields
		\[
		\Phi(p)
		=\lambda\g(1-p)-\frac{\lambda}{1+\theta}\bigl[1-G(p)\bigr]
		=\frac{\lambda}{1+\theta}
		\Bigl[c(p)-\bigl(1-G(p)\bigr)\Bigr],
		\]
		completing the proof of \eqref{eq:two_cdf}.
	\end{proof}
	
	Lemma~\ref{lem:G} gives the switching rule a direct probabilistic
	interpretation. Because
	\[
	G(p)
	=\frac{\int_0^p m(t)\dt}{\int_0^1 m(t)\dt}
	=\frac{\E_{C_\epsilon^*}\!\left[u'(\mathcal W)\1_{\{U\le p\}}\right]}
	{\E_{C_\epsilon^*}\!\left[u'(\mathcal W)\right]},
	\]
	$G$ is the distribution function of the loss rank $U$ under the
	buyer's marginal-utility-weighted probability measure (with density
	$u'(\mathcal W)/\E_{C_\epsilon^*}[u'(\mathcal W)]$ relative to
	$C_\epsilon^*$), so $1-G(p)$ is the buyer's weighted tail
	probability of $\{U>p\}$. Likewise, $W(p)=1-\g(1-p)$ is the
	distribution function of $U$ under the insurer's distorted pricing
	measure, so $c(p)=(1+\theta)[1-W(p)]$ is the insurer's loaded distorted
	tail probability. Since $\lambda>0$, the second identity in
	\eqref{eq:two_cdf} yields $\Phi(p)<0$ if and only if
	$1-G(p)>c(p)$: by Theorem~\ref{lem:vi}, layer $p$ receives full
	marginal coverage ($\bar K'(p)=0$) whenever the buyer's weighted
	tail probability exceeds the insurer's loaded distorted tail
	probability.
	
	Because \eqref{eq:Phi} and \eqref{eq:two_cdf} depend nonlocally on
	the unknown marginal utility $m$ and multiplier $\lambda$, we next
	pass to a pointwise differential form on any open interval
	$J\subseteq(m_0,1)$ avoiding breakpoints (taking $J=(m_0,1)$ for
	smooth continuous models, while keeping $J$ open accommodates
	blow-up as $p\uparrow1$).
	\begin{ass}[Local regularity]
		\label{ass:local}
		On an open interval $J\subseteq(m_0,1)$, the marginal-utility
		kernel $\mathfrak m_\epsilon$ belongs to
		$C^1(J\times[0,\bar t])$ with
		$\partial_k\mathfrak m_\epsilon>0$.
	\end{ass}
	
	On $J\times[0,\bar t]$, define the \emph{net hedging gradient}
	$\gamma_\epsilon$ and the \emph{kernel risk-aversion coefficient}
	$A_\epsilon$ by
	\begin{equation}
		\label{eq:gradients}
		\gamma_\epsilon(p,k)
		:=\frac{\partial_p\mathfrak m_\epsilon(p,k)}
		{\mathfrak m_\epsilon(p,k)}
		-\frac{W''(p)}{W'(p)},
		\qquad
		A_\epsilon(p,k)
		:=\frac{\partial_k\mathfrak m_\epsilon(p,k)}
		{\mathfrak m_\epsilon(p,k)}>0.
	\end{equation}
	Both quantities have direct economic interpretations. Rewriting
	$\gamma_\epsilon(p,k)=\partial_p\log\bigl(\mathfrak m_\epsilon(p,k)/W'(p)\bigr)$
	compares two proportional growth rates as the loss rank $p$ rises at
	a fixed wealth outflow $k$: the \emph{hedging gradient}
	$\partial_p\log\mathfrak m_\epsilon(p,k)$ measures how rapidly
	marginal utility rises solely because the uninsurable cash flow $Y$
	deteriorates (since $k$ is fixed), whereas the \emph{pricing gradient}
	$W''(p)/W'(p)=-\g''(1-p)/\g'(1-p)$ measures how rapidly the
	insurer's marginal layer price steepens (positive where $\g$ is
	concave). When $\gamma_\epsilon>0$, cross-hedging demand for $Y$
	outpaces the rise in layer price; when $\gamma_\epsilon<0$,
	steepening layer prices outpace that hedging demand.
	
	For the second quantity, let
	$w\mapsto\widehat U_\epsilon(p,\varpi-w)
	=\E_{C_\epsilon^*}[u(w+Y)\mid U=p]$ denote the policyholder's
	conditional utility of wealth $w$ at rank $p$. Since
	$\partial_k\widehat U_\epsilon=-\mathfrak m_\epsilon$, we have
	\[
	A_\epsilon(p,k)
	=-\frac{\partial_{ww}\widehat U_\epsilon(p,\varpi-w)}
	{\partial_w\widehat U_\epsilon(p,\varpi-w)}\bigg|_{w=\varpi-k},
	\]
	so $A_\epsilon(p,k)$ is precisely the Arrow--Pratt coefficient of
	absolute risk aversion of this conditional utility (reducing to
	$\eta$ under exponential utility and to $-u''/u'$ when $Y$ is
	deterministic). Along the optimal retention $\bar K$, increasing
	the loss rank $p$ lowers wealth $\varpi-b-\bar K(p)$ at rate
	$\bar K'(p)\in[0,q(p)]$, which raises marginal utility at the
	additional proportional rate $A_\epsilon(p,z(p))\bar K'(p)$. This
	retention effect ranges from $0$ under full marginal coverage
	($\bar K'=0$) to $q(p)A_\epsilon(p,z(p))$ under full retention
	($\bar K'=q$). Comparing the net hedging gradient $\gamma_\epsilon$
	against $0$ and $-qA_\epsilon$ therefore determines the local
	architecture of optimal contracts.
	
\begin{thm}
	\label{thm:shape}
	Let Assumption~\ref{ass:local} hold on $J=(\underline p,\overline p)$.
	\begin{enumerate}[label=\textup{(\roman*)}]
		\item If $\gamma_\epsilon(p,k)\ge0$ throughout
		$J\times[0,\bar t]$, then there exist
		$\underline p\le a\le b\le\overline p$ (with $b=1$ whenever
		$\overline p=1$) such that $\bar K'=0$ a.e.\ on $(a,b)$ and
		$\bar K'=q$ a.e.\ on $J\setminus(a,b)$.
		
		\item If $\gamma_\epsilon(p,k)\le-q(p)A_\epsilon(p,k)$
		throughout $J\times[0,\bar t]$, then there exist
		$\underline p\le a\le b\le\overline p$ (with $b=1$ whenever
		$\overline p=1$) such that $\bar K'=q$ a.e.\ on $(a,b)$ and
		$\bar K'=0$ a.e.\ on $J\setminus(a,b)$.
		
		\item For a.e.\ $p\in J$ with $\Phi(p)=0$,
		\begin{equation}
			\label{eq:arc}
			\bar K'(p)=-\frac{\gamma_\epsilon(p,z(p))}
			{A_\epsilon(p,z(p))},
			\qquad
			(I_\epsilon)'\bigl(Q_X(p)\bigr)
			=1+\frac{\gamma_\epsilon(p,z(p))}
			{q(p)A_\epsilon(p,z(p))}.
		\end{equation}
		In particular, coinsurance ($0<\bar K'<q$) can occur only
		where
		$-q(p)A_\epsilon(p,z(p))<\gamma_\epsilon(p,z(p))<0$.
	\end{enumerate}
\end{thm}
	
	\begin{proof}
		See Appendix~\ref{app:thm:shape}.
	\end{proof}
	
	Theorem~\ref{thm:shape} separates local restrictions on contract
	geometry from the global determination of the switching regions; in
	particular, the intermediate gradient window is necessary for
	coinsurance, while its actual occurrence depends globally on the
	contact set $\{\Phi=0\}$. Writing $H_\epsilon(p,\cdot)$ for the
	inverse of $k\mapsto\mathfrak m_\epsilon(p,k)$ on $[0,\bar t]$, the
	switching rule \eqref{eq:Kbar_cases} admits the following local
	double-obstacle form across all three regimes.
	\begin{prop}
		\label{prop:obstacle}
		Under Assumption~\ref{ass:local} on $J$,
		$\varphi\in W^{2,1}_{\mathrm{loc}}(J)$ and
		$\bar K=H_\epsilon(\cdot,\varphi')-b$ on $J$.
		With
		\[
		A:=\varphi''-\partial_p\mathfrak m_\epsilon(\cdot,z),
		\qquad
		D:=\partial_k\mathfrak m_\epsilon(\cdot,z),
		\]
		we have
		\begin{equation}
			\label{eq:local_obstacle}
			\min\bigl\{
			\max\{A-qD,\lambda W-\varphi\},A
			\bigr\}=0
			\qquad\text{a.e.\ on }J.
		\end{equation}
	\end{prop}
	
	\begin{proof}
		As shown in the proof of Theorem~\ref{thm:shape}
		(see \eqref{eq:m_chain}), $\varphi'=m$ is locally absolutely
		continuous on $J$ with
		$\varphi''=\partial_p\mathfrak m_\epsilon(\cdot,z)+D\bar K'$
		a.e.\ on $J$. Hence $\varphi\in W^{2,1}_{\mathrm{loc}}(J)$,
		inverting $\varphi'=\mathfrak m_\epsilon(\cdot,b+\bar K)$ on $J$
		yields $\bar K=H_\epsilon(\cdot,\varphi')-b$, and we have
		\[
		A=D\bar K',
		\qquad
		A-qD=D(\bar K'-q),
		\qquad
		\lambda W-\varphi=-\Phi
		\qquad\text{a.e.\ on }J.
		\]
		Since $D>0$ and $q>0$ on $J\subseteq(m_0,1)$, the three cases of
		\eqref{eq:Kbar_cases} verify \eqref{eq:local_obstacle} directly:
		where $\Phi>0$, we have $\bar K'=q$, so $A-qD=0>\lambda W-\varphi$
		and $A=qD>0$; where $\Phi<0$, we have $\bar K'=0$, so $A=0$ and
		$\lambda W-\varphi>0$; and where $\Phi=0$, we have
		$0\le\bar K'\le q$, so $A-qD\le0=\lambda W-\varphi$ and $A\ge0$.
		In every case, $\min\{\max\{A-qD,\lambda W-\varphi\},A\}=0$
		a.e.\ on $J$.
	\end{proof}
	
	Under global regularity on $[0,1]\times[0,\bar t]$,
	Theorem~\ref{thm:ODE} in Appendix~\ref{subsec:ODE} supplies the full
	converse: every solution of the obstacle boundary-value problem
	recovers the unique optimum $K_\epsilon$. This double-obstacle
	formulation builds on the obstacle ODE approach introduced by
	\citet{xu2025moral}, extending it here to endogenous distortion
	premiums and a rank-and-wealth-coupled marginal-utility kernel
	$\mathfrak m_\epsilon(p,k)$ induced by dependence ambiguity.
	
	\begin{rem}
		\label{rem:cara}
		Under exponential (CARA) utility $u(w)=-\eta^{-1}e^{-\eta w}$
		($\eta>0$), define the conditional exponential-moment kernels
		\begin{equation}
			\label{eq:effective_endowment}
			a_C(p):=\E_C[e^{-\eta Y}\mid U=p],
			\qquad
			a_-(p):=e^{-\eta Q_v(1-p)},
			\qquad
			a_\epsilon:=(1-\epsilon)a_{C_0}+\epsilon a_- .
		\end{equation}
		Then $\mathfrak m_\epsilon(p,k)=e^{-\eta(\varpi-k)}a_\epsilon(p)$,
		$A_\epsilon\equiv\eta$, and
		\[
		\gamma_\epsilon(p)
		=\frac{a_\epsilon'(p)}{a_\epsilon(p)}
		-\frac{W''(p)}{W'(p)}
		\]
		is independent of $k$, so the three regions of
		Theorem~\ref{thm:shape} are determined purely by primitives.
		Normalising by $\lambda$ via
		$\psi(p):=\varphi(p)/\lambda=(\theta+G(p))/(1+\theta)$
		eliminates both the endogenous premium and the shadow value of
		wealth, reducing \eqref{eq:local_obstacle} to
		\begin{equation}
			\label{eq:cara_psi_ode}
			\min\left\{
			\max\left\{
			\psi''-\left(\frac{a_\epsilon'}{a_\epsilon}
			+\eta q\right)\psi',\,W-\psi
			\right\},
			\psi''-\frac{a_\epsilon'}{a_\epsilon}\psi'
			\right\}=0 .
		\end{equation}
		Under the global regularity conditions of
		Corollary~\ref{cor:cara_ode_global}, the Dirichlet boundary
		values $\psi(0)=\frac{\theta}{1+\theta}$ and $\psi(1)=1$
		characterise the unique optimum without any unknown scalar
		parameter.
	\end{rem}
	
	Under CARA utility, for $0\le\epsilon_1<\epsilon_2\le1$,
	direct calculation gives
	\begin{equation}
		\label{eq:gamma_diff}
		\gamma_{\epsilon_2}(p)-\gamma_{\epsilon_1}(p)
		=
		\frac{
			(\epsilon_2-\epsilon_1)a_{C_0}(p)^2
		}{
			a_{\epsilon_1}(p)a_{\epsilon_2}(p)
		}
		\left(\frac{a_-}{a_{C_0}}\right)'(p).
	\end{equation}
	Hence, whenever $a_-/a_{C_0}$ is nondecreasing on $J$, raising
	$\epsilon$ lifts $\gamma_\epsilon$ pointwise, expanding the
	hedging-dominated region and shrinking the pricing-dominated region.
	On any shared coinsurance interval,
	\[
	(I_{\epsilon_2})'(Q_X(p))-(I_{\epsilon_1})'(Q_X(p))
	=\frac{\gamma_{\epsilon_2}(p)-\gamma_{\epsilon_1}(p)}{\eta q(p)}
	\ge0.
	\]
	The next example illustrates how these local regimes interact under
	inverse-$S$ catastrophe pricing.
	
	\begin{example}
		\label{ex:wang_alternating}
		
		Let $u(w)=-e^{-w}$,
		$X\sim\mathrm{Unif}[0,2.6]$,
		$\theta=0.062$, and take the Gaussian distortion
		\[
		\g_{\mathrm W}(s)
		=
		\Phi_{\mathrm N}
		\bigl(a_{\g}+b_{\g}\Phi_{\mathrm N}^{-1}(s)\bigr),
		\qquad
		(a_{\g},b_{\g})=(0.65,0.60),
		\]
		where $\Phi_{\mathrm N}$ is the standard normal distribution
		function.
		Let $C_0=\Pi$ and define a bounded secondary cash-flow
		quantile by
		\[
		Q_v(1-p)
		=
		-\frac{b_Y}{k_s}
		\log\left(1+e^{k_s(p-p_*)}\right),
		\qquad
		(b_Y,p_*,k_s)=(18.2,0.88,120).
		\]

			Under the adverse coupling, this specification associates
			a rapid deterioration in secondary cash flow with high
			primary-loss ranks.
			Figure~\ref{fig:wang_alternating} illustrates the resulting
			contracts. At $\epsilon=1$, the numerical solution exhibits
			a deductible, full marginal coverage, interior coinsurance,
			an intermediate retention interval, renewed full marginal
			coverage, and a terminal payout cap. The example illustrates why a comparison of optimal
			contracts based only on their deductibles or policy limits
			would omit economically relevant changes on intermediate
			loss layers.
		
	\end{example}
	
	\paperfig{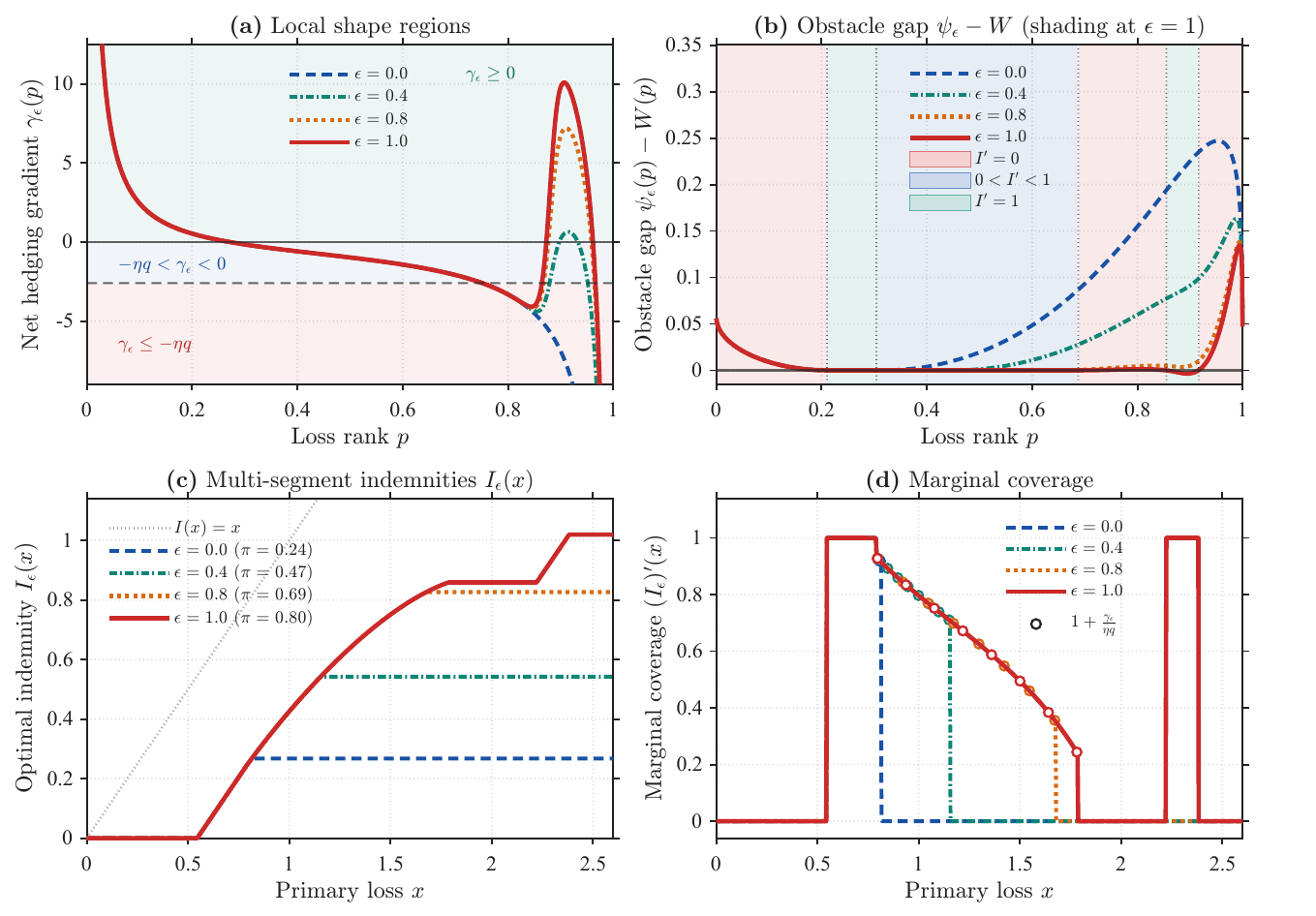}
	{fig:wang_alternating}{
			Optimal insurance under an inverse-$S$ Gaussian distortion
			in Example~\ref{ex:wang_alternating}.
			\textbf{(a)} Net hedging gradients and the local regions
			of Theorem~\ref{thm:shape}.
			\textbf{(b)} Normalised obstacle gaps.
			\textbf{(c)} Optimal indemnities across ambiguity radii.
			\textbf{(d)} Marginal indemnity rates, with the analytical
			coinsurance expression in \eqref{eq:arc} shown for comparison.
		}

\section{Boundaries of Coverage and Extreme-Tail Asymptotics}
\label{sec:tail}
\label{subsubsec:tail}

Section~\ref{sec:main} showed how local hedging and pricing
gradients shape coverage across intermediate loss layers. We now
examine the two boundaries of the contract---the first dollar (full
insurance) and the last dollar (extreme-tail coverage)---where the
intractable claim $Y$ alters contract architecture most sharply.
Without $Y$, pricing tightly constrains both endpoints: positive
proportional or concave distortion loadings preclude full insurance
at the bottom, while catastrophe distortions with infinite tail
slope ($\g'(0^+)=\infty$) price extreme layers out of reach and
force an endogenous policy cap at the top.

Introducing $Y$ under dependence ambiguity overturns both
prescriptions. At the lower boundary, full insurance ($K\equiv0$)
immunises terminal wealth completely against dependence uncertainty
and uses the onset of primary loss $\{X>0\}$ to cross-hedge $Y$
(Section~\ref{sec:full_insurance}). At the upper boundary, the
adverse coupling $C^-$ pairs the severest secondary losses with the
largest primary losses, directly confronting extreme tail pricing
with the lower tail of $Y$. This race uncovers a fundamental
qualitative divide between bounded and unbounded secondary risks:
bounded secondary losses preserve an endogenous cap at every
ambiguity radius, whereas a sufficiently heavy unbounded tail
dismantles the cap at any $\epsilon>0$ and flips the terminal
marginal slope discontinuously from zero to one
(Section~\ref{subsec:tail_comparison}). Furthermore, the exact
monetary width of this revived terminal layer governs a phase
transition in welfare sensitivity, breaking classical
$O(\epsilon^2)$ scaling as $\epsilon\downarrow0$
(Section~\ref{subsec:nonquadratic_welfare}).

\subsection{Full insurance}
\label{sec:full_insurance}

At full insurance ($K\equiv0$), retained primary loss vanishes and
terminal wealth $\varpi-\bar\pi+Y$ is invariant to the joint law of
$(X,Y)$. Its objective value $F(0,C_\epsilon^*)$ is therefore
constant in $\epsilon$, whereas every competing contract's
worst-case utility $F(K,C_\epsilon^*)$ is nonincreasing in
$\epsilon$ (Proposition~\ref{prop:wc_coupling}). Once full
insurance is optimal, it thus remains optimal at every larger
ambiguity radius.

\begin{thm}
	\label{thm:full}
	Set $Z:=u'(\varpi-\bar\pi+Y)$ and, for $p\in[m_0,1)$, define
	\[
	s_j(p):=\frac{\E_{C_j^*}[Z\1_{\{U>p\}}]}{\E[Z]},
	\qquad j\in\{0,1\}.
	\]
	Then $s_1(p)\ge s_0(p)$ for all $p\in[m_0,1)$, and full
	insurance solves \eqref{eq:master_obj} if and only if
	\begin{equation}
		\label{eq:full_test}
		s_\epsilon(p):=s_0(p)+\epsilon\bigl[s_1(p)-s_0(p)\bigr]
		\ge c(p)
		\qquad\text{for all }p\in[m_0,1),
	\end{equation}
where $c(p)$ is defined by \eqref{eq:loaded_layer_price}.	If $s_1(p)<c(p)$ for some $p\in[m_0,1)$, full insurance is never
	optimal. Otherwise, it is optimal precisely on
	$[\epsilon_{\mathrm{full}},1]$, where
	\begin{equation}
		\label{eq:full_radius}
		\epsilon_{\mathrm{full}}
		:=\sup_{\substack{p\in[m_0,1)\\s_1(p)>s_0(p)}}
		\frac{[c(p)-s_0(p)]^+}{s_1(p)-s_0(p)}
		\in[0,1]
		\qquad(\sup\varnothing:=0).
	\end{equation}
	Moreover, whenever
	$p\mapsto\mathfrak m_\epsilon(p,\bar\pi)/W'(p)$ is nondecreasing
	a.e.\ on $(m_0,1)$---or when $Y$ is stochastically decreasing in
	$U$ under $C_0$ and $s\mapsto\g(s)/s$ is nondecreasing on
	$(0,s_\theta]$---it suffices to check \eqref{eq:full_test} at
	the single rank $p=m_0$.
\end{thm}

\begin{proof}
	See Appendix~\ref{app:thm:full}.
\end{proof}

Because full insurance is optimal at some radius if and only if
\eqref{eq:full_test} holds at $\epsilon=1$, evaluating
Theorem~\ref{thm:full} under $C^-$ yields the following corollary
(with $Z=u'(\varpi-\bar\pi+Y)$). It provides an attainability
condition independent of the reference law $C_0$, together with
necessary conditions at both ends of the positive-loss range---for
covering the smallest positive losses ($s=1-m_0$) and the largest
losses ($s\downarrow0$).

\begin{cor}
	\label{cor:attain}
	Full insurance is optimal at some $\epsilon\in[0,1]$ if and only
	if
	\begin{equation}
		\label{eq:attain}
		\int_0^s u'\bigl(\varpi-\bar\pi+Q_v(v)\bigr)\dd v
		\ge(1+\theta)\,\g(s)\,\E[Z]
		\qquad\text{for all }s\in(0,1-m_0].
	\end{equation}
	Consequently:
	\begin{enumerate}[label=\textup{(\alph*)}]
		\item Full insurance requires $(1+\theta)\g(1-m_0)\le1$,
		with strict inequality when $m_0>0$. In particular, if
		$m_0=0$ and $\theta>0$, full insurance is never optimal.
		
		\item Full insurance requires
		\[
		\liminf_{s\downarrow0}
		\frac{\int_0^s u'(\varpi-\bar\pi+Q_v(v))\dd v}{\g(s)}
		\ge(1+\theta)\,\E[Z].
		\]
		In particular, if $Q_v(0)>-\infty$ and $\g'(0^+)=\infty$,
		full insurance is never optimal.
	\end{enumerate}
\end{cor}

\begin{proof}
	Under $C^-$, $\E_{C^-}[Z\1_{\{U>1-s\}}]
	=\int_0^s u'(\varpi-\bar\pi+Q_v(v))\dd v$, so Theorem~\ref{thm:full}
	yields \eqref{eq:attain}. Evaluating at $s=1-m_0$ proves~(a)
	because $Z>0$, and dividing by $\g(s)$ and letting $s\downarrow0$
	proves~(b); when $Q_v(0)>-\infty$, the integral is $O(s)$,
	whereas $s/\g(s)\to0$ whenever $\g'(0^+)=\infty$.
\end{proof}

Even when $\theta=0$, a strictly concave distortion satisfies
$\g(s)>s$ on $(0,1)$ and prices every nontrivial layer above its
expected payout; the next proposition shows when dependence
ambiguity still induces full coverage.

\begin{prop}
	\label{prop:fair}
	Let $\theta=0$.
	\begin{enumerate}[label=\textup{(\roman*)}]
		\item Suppose that
		$p\mapsto\mathfrak m_\epsilon(p,\bar\pi)/W'(p)$ is
		nondecreasing a.e.\ on $(m_0,1)$ and
		$s_\epsilon(m_0)\ge\g(1-m_0)$ (automatic when $m_0=0$).
		Then full insurance is optimal at radius $\epsilon$ and at
		every larger radius.
		
		\item If $\g$ is strictly concave and $C_0=\Pi$, then full
		insurance is not optimal at $\epsilon=0$.
	\end{enumerate}
\end{prop}

\begin{proof}
	\textit{Part~(i).}
	At $\bar K\equiv0$, we have
	$m(p)=\mathfrak m_\epsilon(p,\bar\pi)$ and
	$\lambda=\int_0^1 m(t)\dt=\E[Z]$ because $\theta=0$. Since
	$m/W'$ is nondecreasing a.e.\ on $(m_0,1)$, for any
	$m_0\le p_1<p_2<1$ multiplying $m(s)/W'(s)\le m(t)/W'(t)$ by
	$W'(s)W'(t)>0$ and integrating over $(p_1,p_2)\times(p_2,1)$
	gives
	\[
	\g(1-p_2)\int_{p_1}^{p_2}m(s)\ds
	\le\bigl[\g(1-p_1)-\g(1-p_2)\bigr]\int_{p_2}^1m(t)\dt .
	\]
	Adding $\g(1-p_2)\int_{p_2}^1m(t)\dt$ and dividing by
	$\g(1-p_1)\g(1-p_2)>0$ shows that
	$\ell(p)=\int_p^1 m(t)\dt/\g(1-p)$ is nondecreasing on
	$[m_0,1)$. Hence, for all $p\in[m_0,1)$,
	\[
	\ell(p)\ge\ell(m_0)
	=\lambda\frac{s_\epsilon(m_0)}{\g(1-m_0)}
	\ge\lambda ,
	\]
	so $\Phi(p)=\g(1-p)[\lambda-\ell(p)]\le0$ on $[m_0,1)$. Since
	$q=0$ a.e.\ on $[0,m_0]$, Theorem~\ref{lem:vi} gives optimality
	of $K\equiv0$ at $\epsilon$, and the opening observation of
	this subsection extends optimality to $[\epsilon,1]$.
	
	\medskip
	\noindent\textit{Part~(ii).}
	Under $C_0=\Pi$ at $\epsilon=0$, $s_0(p)=1-p<\g(1-p)=c(p)$ on
	$(m_0,1)$ by strict concavity of $\g$, violating
	\eqref{eq:full_test}.
\end{proof}

Under expected-value pricing with a positive proportional loading,
the classical theorem of \citet{mossin1968aspects} rules out full
insurance in the absence of correlated background risk, whereas
exceptions under correlated background losses have been established
by \citet{hong2011mossin} and \citet{chi2020optimal}. The preceding
results extend these characterisations to general distortion pricing
and partial dependence ambiguity, distinguishing two routes. First,
whenever $\theta>0$, a positive no-loss probability $m_0>0$ is
necessary for every distortion (extending the threshold
$\theta<m_0/(1-m_0)$ of \citet{xu2025moral}); under expected-value
pricing, the first-dollar condition becomes
\begin{equation}
	\label{eq:mossin_break}
	\frac{\E_{C_\epsilon^*}[u'(\varpi-\bar\pi+Y)\mid X>0]}
	{\E[u'(\varpi-\bar\pi+Y)]}
	\ge1+\theta,
\end{equation}
where $\{X>0\}$ acts as a cross-hedging trigger transferring wealth
from benign no-loss states into states with adverse secondary
outcomes. Second, under a strictly concave distortion with
$\theta=0$---where every nontrivial layer still exceeds its expected
payout---no zero-loss atom is required once conditional marginal
utility rises faster than the pricing density (see
Example~\ref{ex:signed} in Appendix~\ref{sec:numerics} for a
closed-form DARA transition from proportional coinsurance to full
insurance at $m_0=0$).

\begin{figure}[H]
	\centering
	\includegraphics[width=0.94\linewidth]{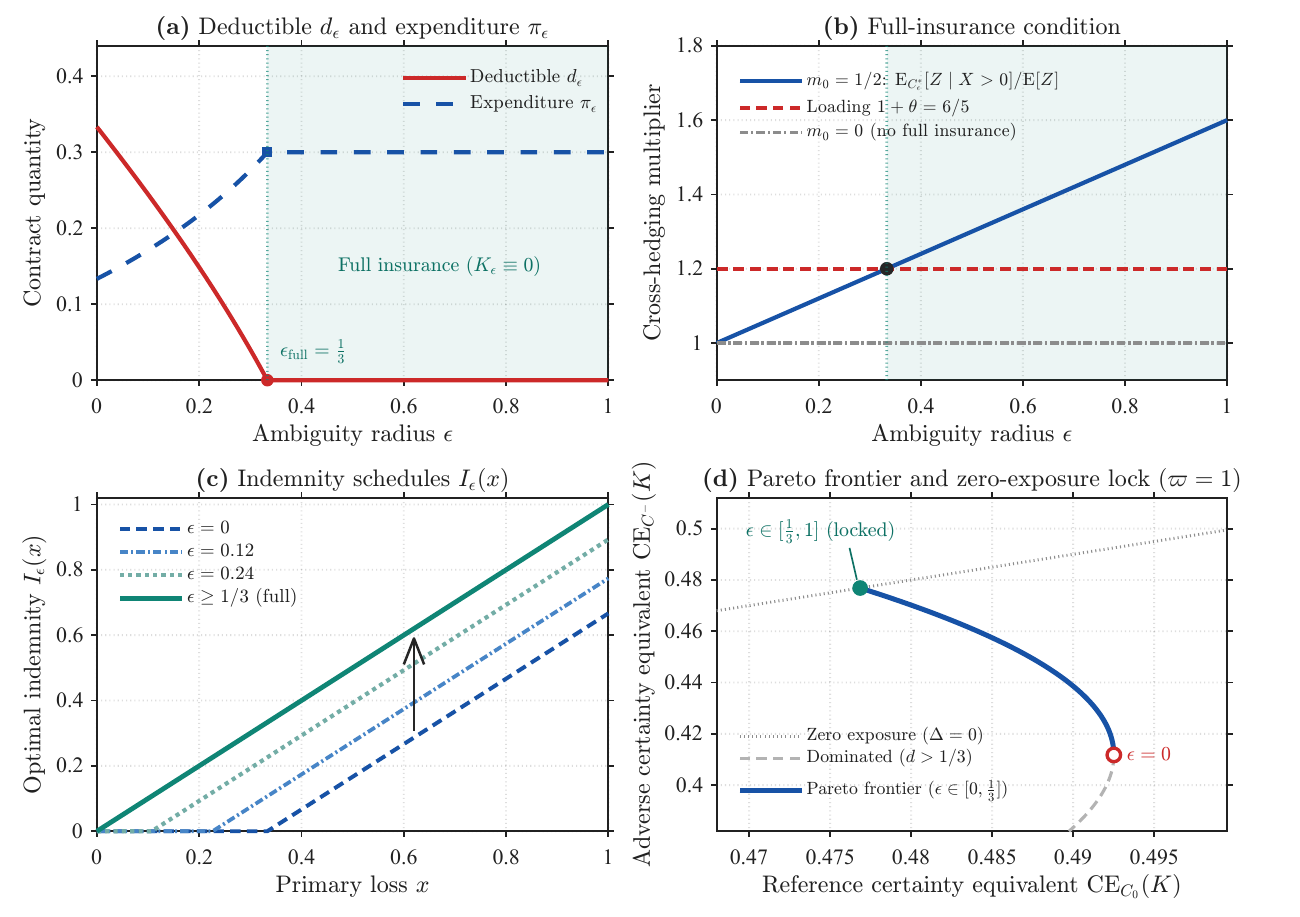}
	\caption{Full insurance under a positive loading in
		Example~\ref{ex:threshold}. \textbf{(a)}~Optimal deductible
		and expenditure. \textbf{(b)}~The first-dollar
		marginal-utility condition \eqref{eq:mossin_break}.
		\textbf{(c)}~Optimal indemnities. \textbf{(d)}~The
		reference-versus-adverse certainty-equivalent frontier at
		$\varpi=1$: the optimum reaches and locks onto zero
		dependence exposure at $\epsilon_{\mathrm{full}}=1/3$.}
	\label{fig:ex_threshold}
\end{figure}

\begin{example}[Full insurance with a positive loading]
	\label{ex:threshold}
	Let $\BP(X=0)=1/2$ ($m_0=1/2$),
	$X\mid X>0\sim\mathrm{Unif}[0,1]$, and let $Y$ take values
	$-\log2$ and $\log2$ with equal probabilities. Take $C_0=\Pi$,
	$u(w)=-e^{-w}$, $\g(s)=s$, and $1+\theta=6/5$. At full
	insurance, $e^{-Y}$ equals $2$ or $1/2$ with mean $5/4$, giving
	\[
	s_0(1/2)=\frac12,
	\qquad
	s_1(1/2)=\frac{\frac12\cdot2}{5/4}=\frac45,
	\]
	and conditional marginal-utility ratio
	$\E_{C_\epsilon^*}[Z\mid X>0]/\E[Z]=1+3\epsilon/5$. By
	Theorem~\ref{thm:full} (or \eqref{eq:mossin_break}), full
	insurance is optimal precisely when
	\[
	1+\frac35\epsilon\ge\frac65
	\qquad\Longleftrightarrow\qquad
	\epsilon\ge\epsilon_{\mathrm{full}}=\frac13.
	\]
	
	On $J=(1/2,1)$, the secondary quantile satisfies
	$Q_v(1-p)=-\log2$, so $a_\epsilon(p)=(5+3\epsilon)/4$ is
	constant while $W''\equiv0$; thus $\gamma_\epsilon\equiv0$ on
	$J$, and Theorem~\ref{thm:shape}(i) implies that $K_\epsilon$
	is a straight deductible $K^d(p):=\min\{Q_X(p),d\}$ for some
	$d\in[0,1]$, with attachment rank $p_d=(1+d)/2$ and premium
	$\pi(K^d)=\frac3{10}(1-d)^2$. On $(0,1/2)$,
	$a_\epsilon(p)=(5-3\epsilon)/4$. Direct integration of the
	switching condition $\Phi(p_d)=0$ in Theorem~\ref{lem:vi} shows
	that for $\epsilon\in[0,1/3)$, the unique optimal deductible
	$d_\epsilon\in(0,1)$ solves
	\[
	d+\frac{6\epsilon}{5+3\epsilon}e^{-d}=\frac13.
	\]
	At $\epsilon=0$, the buyer selects $d_0=1/3$ and spends $2/15$;
	expenditure increases to $\bar\pi=3/10$ at $\epsilon=1/3$ and
	locks at full insurance thereafter
	(Figure~\ref{fig:ex_threshold}).
\end{example}

\subsection{Endogenous policy limits and terminal-layer width}
\label{subsec:tail_comparison}
\label{subsec:tail_width}
\label{subsec:tail_examples}

At the upper end of the loss distribution, adverse secondary
dependence and nonlinear distortion pricing interact most sharply,
separating endogenous policy limits from full extreme-tail
coverage. 

Let $K^*:=K_\epsilon$, $b:=\pi(K^*)$, and
$\lambda:=(1+\theta)\int_0^1\mathfrak m_\epsilon(p,b+K^*(p))\ddp$.
Writing $s:=1-p\in(0,1-m_0]$, the layer benefit--cost ratio
\eqref{eq:ell_def} and switching function \eqref{eq:Phi} satisfy
\begin{equation}
	\label{eq:tail_ratio_switch}
	\ell_{K^*}(1-s)
	=\frac1{\g(s)}\int_0^s
	\mathfrak m_\epsilon\bigl(1-v,b+K^*(1-v)\bigr)\dd v,
	\qquad
	\Phi(1-s)=\g(s)\bigl[\lambda-\ell_{K^*}(1-s)\bigr].
\end{equation}
Because $0\le T_{K^*}\le\bar t$, $\lambda$ is bracketed by
two coupling-free constants:
\begin{equation}
	\label{eq:lambda_primitive_bounds}
	\underline\lambda:=(1+\theta)\E[u'(\varpi+Y)]
	\le\lambda
	\le(1+\theta)\E[u'(\varpi+Y-\bar t)]=:\overline\lambda,
\end{equation}
with $0<\underline\lambda\le\overline\lambda<\infty$ by
Assumption~\ref{ass:gint}. This yields a contract-independent
criterion for extreme-tail coverage.

\begin{prop}
	\label{prop:tail_race}
	Define the retention-free tail integrals
	\[
	M_-(s):=\int_0^s\mathfrak m_\epsilon(1-v,0)\dd v,
	\qquad
	M_+(s):=\int_0^s\mathfrak m_\epsilon(1-v,\bar t)\dd v.
	\]
	\begin{enumerate}[label=\textup{(\roman*)}]
		\item If $\limsup_{s\downarrow0}M_+(s)/\g(s)<\underline\lambda$,
		the optimal indemnity $I_\epsilon$ is constant on a
		terminal loss interval.
		
		\item If $\liminf_{s\downarrow0}M_-(s)/\g(s)>\overline\lambda$,
		$I_\epsilon$ has slope one a.e.\ on a terminal loss
		interval.
	\end{enumerate}
	In particular, whenever $Q_v(0)>-\infty$ and $\g'(0^+)=\infty$,
	an endogenous terminal payout cap arises at every
	$\epsilon\in[0,1]$. Conversely, if $\epsilon>0$ and
	\begin{equation}
		\label{eq:tail_derivative_coverage}
		\lim_{s\downarrow0}\frac{\g'(s)}{u'(\varpi+Q_v(s))}=0,
	\end{equation}
	then the extreme tail receives full marginal coverage for every
	reference law.
\end{prop}

\begin{proof}
	Monotonicity of $\mathfrak m_\epsilon(p,\cdot)$ gives
	$M_-(s)/\g(s)\le\ell_{K^*}(1-s)\le M_+(s)/\g(s)$; combining
	with \eqref{eq:lambda_primitive_bounds} and Theorem~\ref{lem:vi}
	proves~(i) and~(ii). When $Q_v(0)>-\infty$ and
	$\g'(0^+)=\infty$,
	$M_+(s)/\g(s)\le u'(\varpi-\bar t+Q_v(0))\,s/\g(s)\to0$,
	giving an endogenous cap. Conversely,
	\eqref{eq:tail_derivative_coverage} gives
	$u'(\varpi+Q_v(v))\ge L\g'(v)$ near $0$ for every $L>0$;
	integrating yields $M_-(s)/\g(s)\ge\epsilon L$ near $0$, so
	$M_-(s)/\g(s)\to+\infty$.
\end{proof}

Unlike the externally imposed policy limits of
\citet{cummins2004demand}, this payout plateau is generated
endogenously by the marginal cost of extreme-loss coverage and can
be dismantled only by a sufficiently heavy unbounded secondary
lower tail. Under exponential utility, this tail race reduces to
comparing two logarithmic indices.

\begin{cor}
	\label{cor:tail_index}
	Let $u(w)=-\eta^{-1}e^{-\eta w}$ and suppose the limits
	\begin{equation}
		\label{eq:tail_indices}
		\kappa:=\lim_{s\downarrow0}\frac{\log\g'(s)}{\log(1/s)},
		\qquad
		\nu:=\lim_{s\downarrow0}\frac{-\eta Q_v(s)}{\log(1/s)}
	\end{equation}
	exist. Then $\kappa,\nu\in[0,1]$, and:
	\begin{enumerate}[label=\textup{(\roman*)}]
		\item if $\kappa>\nu$, $I_\epsilon$ has an endogenous
		terminal cap for every $\epsilon\in[0,1]$ and every
		reference law;
		\item if $\kappa<\nu$, $I_\epsilon$ has full marginal
		coverage on a terminal loss interval for every $\epsilon>0$
		and every reference law.
	\end{enumerate}
	When $\kappa=\nu$, lower-order tail terms determine the regime.
\end{cor}

\begin{proof}
	Monotonicity gives $\kappa,\nu\ge0$, while $\kappa>1$ would
	contradict $\int_0^1\g'(s)\ds=1$ and $\nu>1$ would contradict
	$\E[e^{-\eta Y}]<\infty$ (Assumption~\ref{ass:gint}). Setting
	$H_Y(s):=\int_0^s e^{-\eta Q_v(v)}\dd v$, we have
	$M_+(s)\le e^{-\eta(\varpi-\bar t)}H_Y(s)$ and
	$M_-(s)\ge\epsilon e^{-\eta\varpi}H_Y(s)$, while
	$\log[\g'(s)e^{\eta Q_v(s)}]/\log(1/s)\to\kappa-\nu$. If
	$\kappa>\nu$, then $e^{-\eta Q_v(v)}\le v^{(\kappa-\nu)/2}\g'(v)$
	near $0$, so integrating gives $H_Y(s)/\g(s)\to0$ and
	Proposition~\ref{prop:tail_race}(i) applies; if $\kappa<\nu$,
	then $\g'(s)e^{\eta Q_v(s)}\to0$ and
	Proposition~\ref{prop:tail_race}(ii) applies.
\end{proof}

Under reference independence $C_0=\Pi$ and $\g'(0^+)=\infty$, the
reference optimum $K_0$ always hits a terminal payout cap, yet when
$\kappa<\nu$ every $\epsilon>0$ flips the terminal marginal slope
from zero to one despite uniform convergence $K_\epsilon\to K_0$
(Lemma~\ref{thm:exist_unique_K}). To quantify how much of the loss
distribution is affected, define the reference terminal wealth level
$z_0:=\varpi-T_{K_0}(1)$, the reference loaded cash value
$\lambda_0:=(1+\theta)\int_0^1\mathfrak m_0(p,T_{K_0}(p))\ddp$, the
adverse upper-tail marginal-utility integral
\[
\mathcal H_0(s):=\int_0^s u'\bigl(z_0+Q_v(v)\bigr)\dd v,
\]
and the monetary width of the top $s$-tail of the primary loss,
$L(s):=\bar x-Q_X(1-s)$. For $\epsilon>0$, define the maximal
terminal full-coverage width in probability ranks by
\begin{equation}
	\label{eq:terminal_width}
	s_\epsilon
	:=\sup\bigl\{s\in[0,1-m_0]:K_\epsilon(1-s)=K_\epsilon(1)\bigr\}.
\end{equation}
Since $K_\epsilon$ is nondecreasing, it is constant on
$[1-s_\epsilon,1]$, and the associated monetary width is
$L(s_\epsilon)$.

\begin{thm}
	\label{thm:tail_width}
	Suppose that $C_0=\Pi$, $\g'(0^+)=\infty$, and absolute risk
	aversion $A_u(w):=-u''(w)/u'(w)$ is bounded above on
	$(-\infty,\varpi+Q_v(1)]$. Assume that
	\begin{equation}
		\label{eq:tail_dominance_integral}
		\frac{\mathcal H_0(s)}{\g(s)}\longrightarrow\infty
		\qquad\text{as }s\downarrow0.
	\end{equation}
	Then $s_\epsilon>0$ for every $\epsilon>0$, $s_\epsilon\to0$ as
	$\epsilon\downarrow0$, and
	\begin{equation}
		\label{eq:tail_width_balance}
		\epsilon\,\frac{\mathcal H_0(s_\epsilon)}{\g(s_\epsilon)}
		\longrightarrow\lambda_0.
	\end{equation}
	In particular, if
	\begin{equation}
		\label{eq:tail_power_asymptotics}
		\g(s)\sim c_ws^\beta,
		\qquad
		\mathcal H_0(s)\sim c_Ys^\alpha,
		\qquad
		L(s)\sim c_Xs^\gamma,
	\end{equation}
	where $c_w,c_Y,c_X>0$, $0<\alpha<\beta<1$, and $\gamma>0$, then
	\begin{align}
		s_\epsilon
		&\sim\left(\frac{c_Y}{\lambda_0c_w}\epsilon\right)^{1/(\beta-\alpha)},
		\label{eq:tail_probability_rate}\\
		L(s_\epsilon)
		&\sim c_X\left(\frac{c_Y}{\lambda_0c_w}\epsilon\right)^{\gamma/(\beta-\alpha)}.
		\label{eq:tail_dollar_rate}
	\end{align}
\end{thm}

\begin{proof}
	See Appendix~\ref{app:tail_width}.
\end{proof}

Theorem~\ref{thm:tail_width} separates the probability width of the
revived terminal layer (governed by the tail indices $\alpha,\beta$
of secondary marginal utility and pricing) from its monetary width
(which additionally depends on the primary-loss tail exponent
$\gamma$). For the two-parameter Gaussian distortion of Wang type
(\citet{wang2000class}) and the Prelec distortion
(\citet{prelec1998probability}),
\begin{align}
	\g_{\mathrm W}(s)
	&=\Phi_{\mathrm N}\bigl(a_{\g}+b_{\g}\Phi_{\mathrm N}^{-1}(s)\bigr),
	&a_{\g}\in\mathbb R,\quad 0<b_{\g}<1,
	\label{eq:tail_wang_distortion}\\
	\g_{\mathrm P}(s)
	&=\exp\bigl[-\beta_{\mathrm P}(-\log s)^{\alpha_{\mathrm P}}\bigr],
	&0<\alpha_{\mathrm P}<1,\quad\beta_{\mathrm P}>0,
	\label{eq:tail_prelec_distortion}
\end{align}
direct differentiation yields $\kappa_{\mathrm W}=1-b_{\g}^2$ and
$\kappa_{\mathrm P}=1$, respectively.

\begin{figure}[H]
	\centering
	\includegraphics[width=0.96\linewidth]{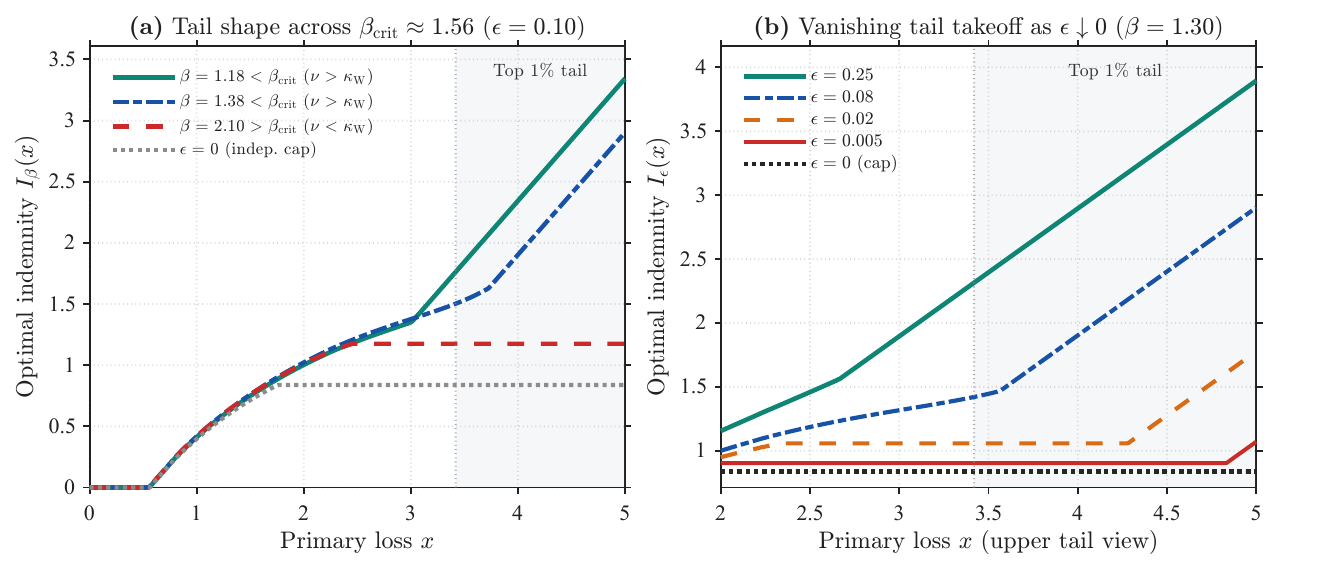}
	\caption{Tail coverage in Example~\ref{ex:wang_window}
		($(a_{\g},b_{\g})=(0.15,0.60)$, $\eta=1$, $C_0=\Pi$,
		$\theta=0.25$, $Q_X(p)=5[1-(1-p)^{1/4}]$,
		$\beta_{\mathrm{crit}}\approx1.563$; the parameter labelled
		$\beta$ in the figure denotes $\beta_Y$). \textbf{(a)}~Phase
		transition across $\beta_{\mathrm{crit}}$ at $\epsilon=0.10$.
		\textbf{(b)}~Contraction of the terminal full-coverage
		region as $\epsilon\downarrow0$ at $\beta_Y=1.30$.}
	\label{fig:ex_wang_tail}
\end{figure}

\begin{example}[Exponential secondary tail under Gaussian pricing]
	\label{ex:wang_window}
	Let $Q_v(s)=M+\beta_Y^{-1}\log s$ with $\beta_Y>\eta$. Setting
	$H_Y(s):=\int_0^s e^{-\eta Q_v(v)}\dd v$ gives
	\[
	H_Y(s)=\frac{e^{-\eta M}}{1-\eta/\beta_Y}s^{1-\eta/\beta_Y},
	\qquad
	\nu=\frac{\eta}{\beta_Y}.
	\]
	Under Gaussian pricing \eqref{eq:tail_wang_distortion} and any
	$\epsilon>0$, Corollary~\ref{cor:tail_index} yields an exact
	phase boundary at $\beta_{\mathrm{crit}}:=\eta/(1-b_{\g}^2)$:
	full marginal tail coverage holds for
	$\eta<\beta_Y<\beta_{\mathrm{crit}}$, whereas an endogenous cap
	arises for $\beta_Y>\beta_{\mathrm{crit}}$
	(Figure~\ref{fig:ex_wang_tail}). At the boundary
	$\beta_Y=\beta_{\mathrm{crit}}$, putting
	$v=-\Phi_{\mathrm N}^{-1}(s)$ and using
	$s\sim(2\pi)^{-1/2}v^{-1}e^{-v^2/2}$ gives
	$\g_{\mathrm W}'(s)e^{\eta Q_v(s)}
	\sim Cv^{-(1-b_{\g}^2)}e^{a_{\g}b_{\g}v}$ for a constant $C>0$,
	so $a_{\g}>0$ yields a terminal cap whereas $a_{\g}\le0$ yields
	full marginal tail coverage at every $\epsilon>0$. (See
	Example~\ref{ex:prelec_critical} in Appendix~\ref{sec:numerics}
	for an analogous boundary flip at $\kappa_{\mathrm P}=\nu=1$
	under Prelec pricing.)
\end{example}

\subsection{Quadratic versus nonquadratic welfare sensitivity}
\label{subsec:nonquadratic_welfare}

Define the certainty equivalent $\CE_{C_0}(K):=u^{-1}(F(K,C_0))$,
and measure the reference-law welfare cost of designing at radius
$\epsilon>0$ by the utility regret and certainty-equivalent loss
\[
\mathcal R_{C_0}(K_\epsilon):=F(K_0,C_0)-F(K_\epsilon,C_0)\ge0,
\qquad
\mathcal P_\epsilon(C_0):=\CE_{C_0}(K_0)-\CE_{C_0}(K_\epsilon)\ge0.
\]
Uniform convergence $K_\epsilon\to K_0$
(Lemma~\ref{thm:exist_unique_K}) guarantees that both vanish as
$\epsilon\downarrow0$. When the secondary claim is bounded
($Y\in[y_-,y_+]$ a.s.), setting $\underline w:=\varpi+y_--\bar t$,
$\overline w:=\varpi+y_+$, and
$\mu:=\min_{w\in[\underline w,\overline w]}(-u''(w))>0$, strong
concavity of $u$ enforces classical second-order sensitivity:
\begin{equation}
	\label{eq:bounded_quad_bound}
	\mathcal P_\epsilon(C_0)
	\le\frac{[u'(\underline w)-u'(\overline w)]^2}
	{2\mu\,u'(\overline w)}\,\epsilon^2
	=O(\epsilon^2)
	\qquad\text{as }\epsilon\downarrow0
\end{equation}
(proved in Appendix~\ref{app:tail_welfare}).

Bound~\eqref{eq:bounded_quad_bound} reflects the classical envelope
and perturbation-analysis principle that small deviations from a
reference model incur only a second-order $O(\epsilon^2)$ welfare
penalty when the reference law holds---making mild conservatism
nearly costless at first order (\citet{akerlof1985small};
\citet{bonnans2000perturbation}; \citet{milgrom2002envelope};
\citet{gotoh2018robust,gotoh2021calibration}). When $Y$ is unbounded below under
$C_0=\Pi$, however, this classical $O(\epsilon^2)$ scaling can break
down. Because the reference optimum $K_0$ hits a binding endogenous
cap in the extreme tail, purchasing coverage there carries a
strictly positive first-order marginal cost under $C_0$, measured by
the switching function $\Phi_0^{K_0}(1-s)\sim\lambda_0 c_w s^\beta>0$.
Even an infinitesimal $\epsilon>0$ forces the buyer off this cap
onto full marginal coverage over the revived terminal layer of
Theorem~\ref{thm:tail_width}; when the primary loss spreads widely
near $\bar x$ (small $\gamma$), this vanishing-probability layer
spans a disproportionately wide monetary band $L(s_\epsilon)$, and
its first-order cost can dominate the bulk quadratic perturbation.
To retain a uniform strong-concavity lower bound despite wealth
being unbounded below, we assume that $u'$ is convex (prudence;
\citet{kimball1990precautionary}), which ensures
$-u''(w)\ge-u''(\varpi+Q_v(1))>0$ across all terminal wealth levels
(prudence plays a separate precautionary role in
Section~\ref{sec:expenditure}).
\begin{thm}[Tail-induced welfare sensitivity]
	\label{thm:tail_welfare}
	Suppose that the assumptions of Theorem~\ref{thm:tail_width}
	and the power asymptotics \eqref{eq:tail_power_asymptotics}
	hold, and assume that $u'$ is convex. Define
	\begin{equation}
		\label{eq:welfare_tail_parameters}
		r_*:=\frac{\beta+\gamma}{\beta-\alpha}>1,
		\qquad
		b_\epsilon
		:=\left(\frac{c_Y}{\lambda_0c_w}\epsilon\right)^{1/(\beta-\alpha)},
		\qquad
		A_\epsilon^{\mathrm{tail}}
		:=\frac{\gamma c_X\lambda_0c_w}{\beta+\gamma}
		b_\epsilon^{\beta+\gamma}.
	\end{equation}
	Then
	\begin{equation}
		\label{eq:tail_regret_lower}
		\liminf_{\epsilon\downarrow0}
		\frac{\mathcal R_{C_0}(K_\epsilon)}
		{A_\epsilon^{\mathrm{tail}}}\ge1.
	\end{equation}
	Moreover:
	\begin{enumerate}[label=\textup{(\roman*)}]
		\item If $1<r_*<2$, then
		\begin{equation}
			\label{eq:tail_regret_exact}
			\mathcal P_\epsilon(C_0)
			\sim\frac{A_\epsilon^{\mathrm{tail}}}{u'(\CE_{C_0}(K_0))}.
		\end{equation}
		
		\item If $r_*\ge2$, then $\mathcal P_\epsilon(C_0)=O(\epsilon^2)$,
		and at $r_*=2$ the welfare loss has exact quadratic order.
	\end{enumerate}
	In particular, whenever $\beta>2\alpha+\gamma$,
	\begin{equation}
		\label{eq:nonquadratic_divergence}
		\lim_{\epsilon\downarrow0}
		\frac{\mathcal P_\epsilon(C_0)}{\epsilon^2}=\infty.
	\end{equation}
\end{thm}

\begin{proof}
	See Appendix~\ref{app:tail_welfareb}.
\end{proof}

\begin{figure}[H]
	\centering
	\includegraphics[width=0.96\linewidth]{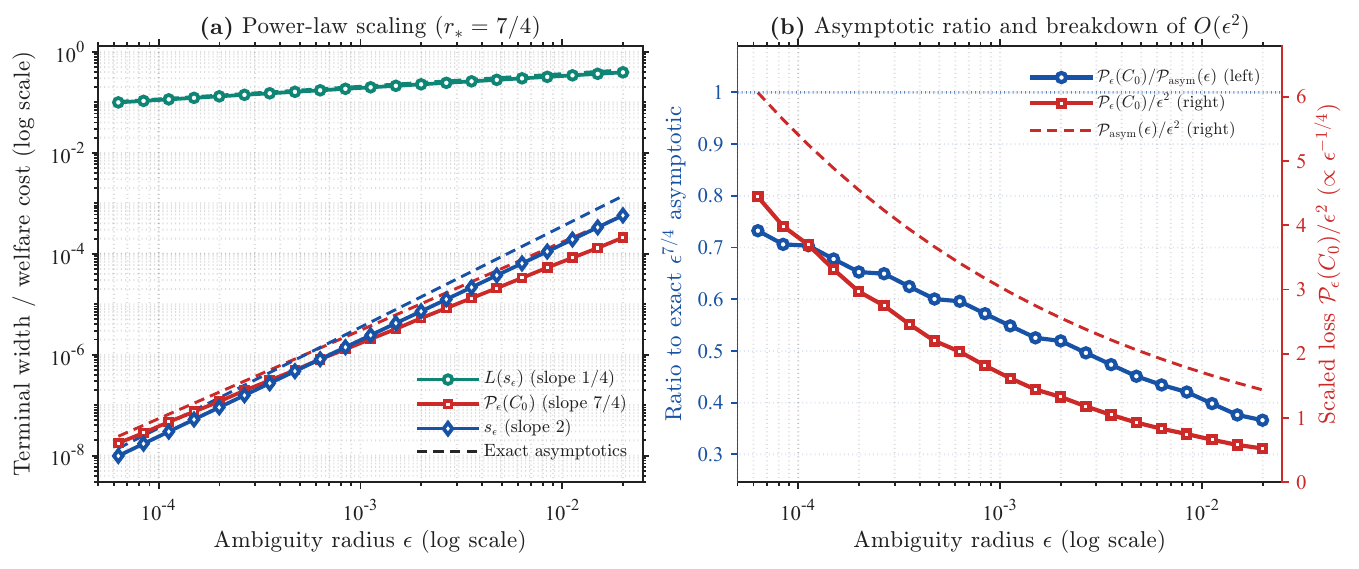}
	\caption{Tail-induced nonquadratic welfare sensitivity in
		Example~\ref{ex:nonquadratic} ($\varpi=1.5$, $\theta=0.20$,
		$r_*=7/4$). \textbf{(a)}~Log--log scaling of $L(s_\epsilon)$
		(slope $1/4$), $\mathcal P_\epsilon(C_0)$ (slope $7/4$), and
		$s_\epsilon$ (slope $2$) against the exact leading
		asymptotics of Theorems~\ref{thm:tail_width}
		and~\ref{thm:tail_welfare} (dashed). \textbf{(b)}~Ratio
		$\mathcal P_\epsilon(C_0)/\mathcal P_{\mathrm{asym}}(\epsilon)$
		approaching unity (left axis) alongside the divergence of
		$\mathcal P_\epsilon(C_0)/\epsilon^2\propto\epsilon^{-1/4}$
		(right axis).}
	\label{fig:nonquadratic_welfare}
\end{figure}

\begin{example}[A nonquadratic welfare cost under DARA]
	\label{ex:nonquadratic}
	Let $C_0=\Pi$, $u(w)=-e^{-w}-\frac12e^{-2w}$ (strictly DARA
	with $1<A_u<2$), $Q_X(p)=1-(1-p)^{1/8}$,
	$Q_v(s)=\frac38\log s$, and $\g(s)=s^{3/4}$, for any
	$\varpi>0$ and $\theta\ge0$. Assumption~\ref{ass:gint} holds
	since $\E[e^{-2Y}]=\int_0^1s^{-3/4}\ds=4$. Putting
	$z_0=\varpi-T_{K_0}(1)$ gives
	\[
	\mathcal H_0(s)
	=\frac85e^{-z_0}s^{5/8}+4e^{-2z_0}s^{1/4},
	\]
	so $\alpha=1/4$, $\beta=3/4$, $\gamma=1/8$, and $r_*=7/4$.
	Theorems~\ref{thm:tail_width} and~\ref{thm:tail_welfare} yield
	$s_\epsilon\asymp\epsilon^2$, $L(s_\epsilon)\asymp\epsilon^{1/4}$,
	and
	\[
	\mathcal P_\epsilon(C_0)
	\sim\frac{\lambda_0}{7u'(\CE_{C_0}(K_0))}
	\left(\frac{4e^{-2z_0}}{\lambda_0}\right)^{7/4}\epsilon^{7/4}.
	\]
	Although the terminal layer has probability width $O(\epsilon^2)$,
	its monetary width vanishes only at rate $\epsilon^{1/4}$,
	driving the welfare cost strictly above quadratic order.
	Figure~\ref{fig:nonquadratic_welfare} verifies these exact
	scaling laws and the divergence of
	$\mathcal P_\epsilon(C_0)/\epsilon^2$ numerically at
	$\varpi=1.5$ and $\theta=0.20$.
\end{example}

\section{Comparative Statics: Expenditure, Payments, and Smooth
	Reversals}
\label{sec:expenditure}

Sections~\ref{sec:main} and~\ref{sec:tail} characterised the local
architecture and the coverage boundaries of the optimal contract. We
now study how partial coverage responds as the ambiguity radius
$\epsilon$ increases across $[0,1]$. Whereas raising $\epsilon$
always narrows the utility gap between the reference and adverse
dependence laws, total insurance expenditure can move in either
direction. We first decompose the two competing marginal forces
(Section~\ref{subsec:exposure}), next derive an interval comparison
principle and primitive criterion for falling expenditure
(Section~\ref{subsec:interval_comparison}), then establish a
level-crossing principle ordering gross indemnities, net payments,
and rising expenditure (Section~\ref{subsec:level_crossing}), and
finally combine our downward and upward criteria to prove the
coexistence of opposite expenditure responses on open classes of
smooth reference densities (Section~\ref{subsec:smooth_reversals}).
	\subsection{Dependence exposure and the two marginal forces}
	\label{subsec:exposure}
	
	Define the \emph{dependence exposure} of a contract $K\in\mathfrak R$
	by
	\begin{equation}
		\label{eq:exposure}
		\Delta(K):=F(K,C_0)-F(K,C^-)\ge0.
	\end{equation}
	Nonnegativity follows from Proposition~\ref{prop:wc_coupling}, which
	rewrites the endogenous objective as
	$F(K,C_\epsilon^*)=F(K,C_0)-\epsilon\Delta(K)$.
	
	\begin{prop}
		\label{prop:exposure}
		Let $0\le\epsilon_1<\epsilon_2\le1$.
		\begin{enumerate}[label=\textup{(\roman*)}]
			\item $\Delta(K_{\epsilon_2})\le\Delta(K_{\epsilon_1})$,
			$F(K_{\epsilon_2},C_0)\le F(K_{\epsilon_1},C_0)$, and
			$F(K_{\epsilon_2},C^-)\ge F(K_{\epsilon_1},C^-)$. All three
			inequalities are strict whenever
			$K_{\epsilon_1}\ne K_{\epsilon_2}$.
			
			\item If $\Delta(K_{\epsilon_1})=0$, then
			$K_\epsilon=K_{\epsilon_1}$ for every
			$\epsilon\in[\epsilon_1,1]$.
		\end{enumerate}
	\end{prop}
	
	\begin{proof}
		Write $K_i:=K_{\epsilon_i}$ and $\Delta_i:=\Delta(K_i)$
		($i=1,2$). Optimality of $K_1$ at $\epsilon_1$ and of $K_2$ at
		$\epsilon_2$ gives
		\[
		\epsilon_1(\Delta_1-\Delta_2)
		\le F(K_1,C_0)-F(K_2,C_0)
		\le\epsilon_2(\Delta_1-\Delta_2),
		\]
		with strict inequalities whenever $K_1\ne K_2$ by uniqueness
		(Lemma~\ref{thm:exist_unique_K}); rearranging proves parts~(i)
		and~(ii).
	\end{proof}
	
Geometrically, maximising $(1-\epsilon)F(K,C_0)+\epsilon F(K,C^-)$
traces the Pareto-efficient frontier of reference- and adverse-law
utilities (as illustrated in Figure~\ref{fig:ex_threshold}(d)),
trading expected utility under $C_0$ for higher utility under $C^-$
and locking in place if the contract hits the zero-exposure diagonal
$\Delta(K)=0$. However,  Proposition~\ref{prop:exposure} does
not pin down how expenditure $\pi_\epsilon$ adjusts along this
frontier, to decompose the competing marginal forces, freeze any
contract $K\in\mathfrak R$ and weight $t\in[0,1]$, and write
	\begin{equation}
		\label{eq:frozen_marginal}
		m_t^K(p):=\mathfrak m_t\bigl(p,T_K(p)\bigr),
		\qquad
		D_t^K:=\int_0^1m_t^K(p)\ddp,
		\qquad
		H_t^K(p):=\int_p^1m_t^K(v)\dd v,
	\end{equation}
	with switching function $\Phi_t^K(p):=c(p)D_t^K-H_t^K(p)$. Here
	$D_t^K$ is the expected marginal utility of an unconditional dollar of wealth
	and $H_t^K(p)$ is the gross marginal utility of a dollar delivered
	above rank $p$ (before financing costs). Denote their shifts from
	$C_0$ to $C^-$ by
	\begin{equation}
		\label{eq:cash_hedge_changes}
		\delta m_K(p):=m_1^K(p)-m_0^K(p),
		\qquad
		\delta D_K:=D_1^K-D_0^K,
		\qquad
		\delta H_K(p):=H_1^K(p)-H_0^K(p).
	\end{equation}
	
	\begin{prop}
		\label{prop:two_marginal_effects}
		Suppose that $u'$ is convex.  Then for every
		$K\in\mathfrak R$, $\delta D_K\ge0$ and $\delta H_K(p)\ge0$ for
		all $p\in[0,1]$. Moreover, for $0\le e<f\le1$,
		\begin{equation}
			\label{eq:two_channel_decomposition}
			\Phi_f^K(p)-\Phi_e^K(p)
			=(f-e)\bigl[c(p)\delta D_K-\delta H_K(p)\bigr].
		\end{equation}
	\end{prop}
	
	\begin{proof}
		Fix $p\in[0,1]$ and put $h(z):=u'(\varpi-\pi(K)-z)$, which is
		increasing and convex. For any $l_2>l_1$,
		$v\mapsto\1_{\{v>p\}}[h(K(v)+l_2)-h(K(v)+l_1)]$ is nonnegative
		and nondecreasing, so $(v,l)\mapsto\1_{\{v>p\}}h(K(v)+l)$ is
		supermodular. Since $U$ and $-Y$ are comonotonic under $C^-$,
		the fixed-marginal rearrangement inequality (with monotone
		truncation under Assumption~\ref{ass:gint} if $Y$ is unbounded
		below) yields $H_1^K(p)\ge H_0^K(p)$. Setting $p=0$ gives
		$D_1^K\ge D_0^K$, and affinity in the contamination weight gives
		\eqref{eq:two_channel_decomposition}.
	\end{proof}
	
	In contrast to its curvature role in
	Section~\ref{subsec:nonquadratic_welfare}, prudence acts here
	through its precautionary channel: adverse dependence simultaneously
	lifts the gross hedging value of every insurance layer
	($\delta H_K(p)\ge0$) and the marginal value of the liquid wealth
	used to pay premiums ($\delta D_K\ge0$). Because reoptimisation
	allows the policyholder to reallocate coverage across layers while
	adjusting total expenditure, determining which force prevails
	globally requires comparing loss intervals.
	
\subsection{Interval comparisons and expenditure contraction}
\label{subsec:interval_comparison}
	
	At a fixed contract $K$, consider raising marginal coverage at rank
	$s$ and lowering it by the same amount at a higher rank $t>s$ (with
	$t=1$ representing an outright increase in coverage above $s$). To
	first order, this transfers payout into the intervening layer
	$(s,t)$ at net marginal utility gain
	\begin{equation}
		\label{eq:interval_gain}
		\mathcal B_j^K(s,t)
		:=\int_s^t m_j^K(p)\ddp-D_j^K\bigl[c(s)-c(t)\bigr]
		=\Phi_j^K(t)-\Phi_j^K(s),
		\qquad j\in[0,1].
	\end{equation}
	Within the potentially insurable region $[p_\theta,1]$ ($p_\theta$ is defined by \eqref{eq:insurable_threshold}), define the
	closed sets of ranks where marginal retention and marginal coverage
	are active\footnote{Equivalently, in measure-theoretic notation,
		$\mathcal A_K=\supp\bigl(\1_{\{p>p_\theta\}}K'(p)\ddp\bigr)$
		and
		$\mathcal B_K=\supp\bigl(\1_{\{p>p_\theta\}}[q(p)-K'(p)]\ddp\bigr)$
		are the (compact) supports of the corresponding Borel measures
		on $[0,1]$ (i.e.\ the Stieltjes measures $\dd K$ and
		$\dd(Q_X-K)$ restricted to $(p_\theta,1]$).}:
	\begin{equation}
		\label{eq:layer_supports}
		\begin{aligned}
			\mathcal A_K
			&:=\bigl\{p\in[p_\theta,1]:
			K\text{ is not constant on }
			(p-\delta,p+\delta)\cap[p_\theta,1]
			\text{ for any }\delta>0\bigr\},\\
			\mathcal B_K
			&:=\bigl\{p\in[p_\theta,1]:
			Q_X-K\text{ is not constant on }
			(p-\delta,p+\delta)\cap[p_\theta,1]
			\text{ for any }\delta>0\bigr\}.
		\end{aligned}
	\end{equation}
	Equivalently, $p\in\mathcal A_K$ (respectively, $p\in\mathcal B_K$)
	when every neighbourhood of $p$ in $(p_\theta,1)$ contains a set of
	positive measure on which $K'>0$ (respectively, $K'<q$); the two
	sets overlap on coinsurance intervals.
	
	\begin{thm}
		\label{prop:general_falling}
		Fix $e\in[0,1)$ and let $K:=K_e$.
		\begin{enumerate}[label=\textup{(\roman*)}]
			\item If
			\begin{equation}
				\label{eq:interval_decrease}
				\Phi_1^K(s)\ge\Phi_1^K(t)
			\end{equation}
			whenever $s\in\mathcal A_K$, $t\in\mathcal B_K\cup\{1\}$,
			and $s<t$, then $\pi_f\le\pi_e$ for every $f\in(e,1]$.
			
			\item If
			\begin{equation}
				\label{eq:interval_increase}
				\Phi_1^K(s)\le\Phi_1^K(t)
			\end{equation}
			whenever $s\in\mathcal B_K$, $t\in\mathcal A_K\cup\{1\}$,
			and $s<t$, then $\pi_f\ge\pi_e$ for every $f\in(e,1]$.
		\end{enumerate}
		In either case, the expenditure comparison is strict whenever
		$K_f\ne K_e$.
	\end{thm}
	
	\begin{proof}
		See Appendix~\ref{app:general_falling}.
	\end{proof}
	
	Theorem~\ref{prop:general_falling} orders global endogenous
	expenditure using only the initial optimum $K_e$ and the adverse law
	$C^-$, without restricting either contract to a parametric family or
	requiring prudence. Economically, because lower layers trigger more frequently and
	therefore cost more than higher layers ($c(s)>c(t)$ whenever $s<t$),
	shifting a marginal unit of coverage downward from an insured rank
	$t\in\mathcal B_K$ to a retained rank $s\in\mathcal A_K$---or simply
	adding coverage at $s$ when $t=1$---strictly raises total
	expenditure by $c(s)-c(t)>0$, with net marginal utility
	$\mathcal B_1^K(s,t)=\Phi_1^K(t)-\Phi_1^K(s)$ under $C^-$.
	Condition~\eqref{eq:interval_decrease} states that every such
	feasible expenditure-increasing move is unprofitable under $C^-$
	($\mathcal B_1^K(s,t)\le0$), so global reoptimisation across all
	layers can only reduce expenditure. Symmetrically,
	\eqref{eq:interval_increase} states that every feasible upward
	shift from $s\in\mathcal B_K$ to $t\in\mathcal A_K\cup\{1\}$ (which
	cuts expenditure by $c(s)-c(t)>0$ with net marginal utility
	$\Phi_1^K(s)-\Phi_1^K(t)$) is unprofitable under $C^-$, guaranteeing
	nondecreasing spending.
	
Combining Theorem~\ref{prop:general_falling}(i) with the mandatory
retention property \eqref{eq:common_retention} yields an
expenditure-contraction criterion stated purely in terms of model
primitives, without solving for any optimal contract. Recall from
\eqref{eq:insurable_threshold}--\eqref{eq:common_retention} that
$p_\theta$
is the rank threshold below which every loss is necessarily retained
(since $c(p)>1$ on $(m_0,p_\theta)$), with corresponding loss level
$d_\theta=Q_X(p_\theta)$. Because every optimal retention is
nondecreasing and equals $Q_X$ on $[0,p_\theta]$, it satisfies
$K_\epsilon(p)\ge L_\theta(p):=\min\{Q_X(p),d_\theta\}$ for all
$p\in[0,1]$. Define the cash-value lift associated with this minimum
retention $L_\theta$ by
	\begin{equation}
		\label{eq:primitive_cash_gap}
		\Gamma_\theta(b)
		:=\E_{C^-}\bigl[u'(\varpi-b+Y-L_\theta(U))\bigr]
		-\E_{C_0}\bigl[u'(\varpi-b+Y-L_\theta(U))\bigr],
		\qquad
		\underline\Gamma_\theta:=\min_{0\le b\le\bar\pi}\Gamma_\theta(b),
	\end{equation}
On the hedging side, delivering a marginal dollar of payout across
ranks $(s,t)\subseteq[p_\theta,1]$ costs $\int_s^t\rho(p)\ddp$ in
premium, so $\rho(p)$ is the marginal premium price per dollar of
payout at rank $p$. The ratio
$[\mathfrak m_1(p,k)-\mathfrak m_0(p,k)]/\rho(p)$ therefore measures
the extra marginal hedging utility gained \emph{per premium dollar}
at rank $p$ and outflow $k$ when dependence shifts from $C_0$ to
$C^-$. Taking its worst-case upper bound over all potentially
insurable ranks and feasible outflows defines
\begin{equation}
	\label{eq:primitive_hedging_gain}
	\overline H_\theta
	:=\esssup_{p\in(p_\theta,1)}\sup_{k\in[0,\bar t]}
	\frac{\mathfrak m_1(p,k)-\mathfrak m_0(p,k)}{\rho(p)}
	\in[0,\infty].
\end{equation}
Comparing this ceiling directly against the minimum opportunity cost
per premium dollar, $\underline\Gamma_\theta$, yields a
contract-independent criterion for expenditure contraction.
	
	\begin{prop}
		\label{prop:primitive_contraction}
		Suppose that $u'$ is convex and $p_\theta>m_0$. If
		\begin{equation}
			\label{eq:primitive_contraction}
			\overline H_\theta<\underline\Gamma_\theta,
		\end{equation}
		then optimal expenditure $\pi_\epsilon$ is nonincreasing on
		$[0,1]$; moreover, $\pi_{\epsilon_2}<\pi_{\epsilon_1}$ whenever
		$0\le\epsilon_1<\epsilon_2\le1$ and $\pi_{\epsilon_1}>0$. In
		particular, if $\pi_1>0$, then $\pi_\epsilon$ is strictly
		decreasing throughout $[0,1]$.
	\end{prop}
	
	\begin{proof}
		Fix $e\in[0,1)$, set $K:=K_e$ and $b:=\pi(K)$, and put
		$h(z):=u'(\varpi-b-z)$. By \eqref{eq:common_retention},
		$K=L_\theta$ on $[0,p_\theta]$, while above $p_\theta$ we have
		$L_\theta\equiv d_\theta$ and $K\ge d_\theta$ nondecreasing.
		Convexity of $h$ makes $f(p,l):=h(K(p)+l)-h(L_\theta(p)+l)$
		supermodular, so the fixed-marginal rearrangement inequality on
		$(U,-Y)$ gives
		\begin{equation}
			\label{eq:minimum_cash_bound}
			\delta D_K\ge\Gamma_\theta(b)\ge\underline\Gamma_\theta.
		\end{equation}
		Combining \eqref{eq:primitive_contraction} with
		\eqref{eq:minimum_cash_bound} implies that
		$\delta m_K(t)\le\rho(t)\overline H_\theta<\rho(t)\delta D_K$
		for a.e.\ $t\in(p_\theta,1)$. Consequently,
		\[
		L_K(p):=\Phi_1^K(p)-\Phi_e^K(p)
		=(1-e)\int_p^1\bigl[\rho(t)\delta D_K-\delta m_K(t)\bigr]\dt
		\]
		is strictly decreasing on $[p_\theta,1]$ with $L_K(1)=0$, hence
		strictly positive on $[p_\theta,1)$.
		
		Take any $s\in\mathcal A_K$ and $t\in\mathcal B_K\cup\{1\}$
		with $s<t$. Since $\mathcal A_K,\mathcal B_K\subseteq[p_\theta,1]$,
		optimality of $K$ at $e$ gives $\Phi_e^K(s)\ge0$ and
		$\Phi_e^K(t)\le0$, whence
		\[
		\Phi_1^K(s)=\Phi_e^K(s)+L_K(s)
		\ge L_K(s)>L_K(t)
		\ge\Phi_e^K(t)+L_K(t)=\Phi_1^K(t).
		\]
		Theorem~\ref{prop:general_falling}(i) therefore yields
		$\pi_f\le\pi_e$ for every $f\in(e,1]$. Finally, suppose
		$\pi_e>0$ and let $b_K:=\sup\{p\in[0,1]:K(p)=Q_X(p)\}<1$.
		Because $p_\theta>m_0$ implies $c(p_\theta)=1$, we have
		$\Phi_e^K(p_\theta)=\int_0^{p_\theta}m_e^K(t)\dt>0$, so
		continuity of $\Phi_e^K$ forces $b_K>p_\theta$ and
		$\Phi_e^K(b_K)=0$. At any $f\in(e,1]$,
		$\Phi_f^K(b_K)=\frac{f-e}{1-e}L_K(b_K)>0$, which violates
		\eqref{eq:Kbar_cases} on a right neighbourhood of $b_K$ where
		$K'<q$ on a set of positive measure. Thus $K_f\ne K_e$, and
		Theorem~\ref{prop:general_falling} yields $\pi_f<\pi_e$. If
		$\pi_1>0$, then $\pi_e\ge\pi_1>0$ for every $e\in[0,1)$, making
		$\pi_\epsilon$ strictly decreasing on $[0,1]$.
	\end{proof}
	
	In economic terms, \eqref{eq:primitive_contraction} ensures that on
	every potentially insurable layer, the extra hedging utility gained
	per premium dollar ($\overline H_\theta$) remains strictly below the
	minimum rise in the opportunity cost of cash generated by the
	minimum retention $L_\theta$ ($\underline\Gamma_\theta$).
	Section~\ref{subsec:smooth_reversals} uses this bound to construct
	an open class of smooth, strictly positive reference copula
	densities with strictly falling expenditure (see also
	Example~\ref{ex:concave_falling} in Appendix~\ref{sec:numerics} for
	a closed-form illustration with coinsurance).

\subsection{Payment comparisons and upward demand}
\label{subsec:level_crossing}

Section~\ref{subsec:interval_comparison} established a contract-free
criterion for falling expenditure, yet total spending alone leaves
open how coverage shifts across loss levels, while comparing gross
indemnities $I(x)$ overlooks the uniform wealth drain of the
premium. We now establish a level-crossing principle that jointly
orders gross indemnities, net payments, and rising expenditure, and
extract a primitive upward-demand criterion complementary to
Proposition~\ref{prop:primitive_contraction}.
	
	Fix $0\le e<f\le1$, write $T_j:=T_{K_j}$ ($j\in\{e,f\}$), and denote
	the \emph{net insurance payment} (indemnity less premium) by
	$N_j(x):=I_j(x)-\pi_j$. Setting $\beta:=\pi_f-\pi_e$, total outflows
	and net payments satisfy
	\begin{equation}
		\label{eq:net_outflow_identity}
		T_f(p)-T_e(p)
		=\beta+K_f(p)-K_e(p)
		=N_e\bigl(Q_X(p)\bigr)-N_f\bigl(Q_X(p)\bigr).
	\end{equation}
	For any deterministic outflow shift $h\in[-\pi_e,\bar\pi-\pi_e]$,
	define the marginal-utility ratio along the initial optimal outflow
	$T_e$ by
	\begin{equation}
		\label{eq:shifted_ratio}
		R_h(p)
		:=\frac{\mathfrak m_f(p,T_e(p)+h)}{\mathfrak m_e(p,T_e(p))}.
	\end{equation}
	Here and below, a function is called nondecreasing a.e.\ if it
	agrees a.e.\ with a nondecreasing function.
	
	\begin{prop}
		\label{prop:global_Y_reallocation}
		If $R_h$ is nondecreasing a.e.\ on $(0,1)$, then $T_f-T_e$
		cannot cross $h$ from below: there do not exist $p_1<p_2$ such that 
		$T_f(p_1)-T_e(p_1)<h<T_f(p_2)-T_e(p_2)$. Consequently:
		\begin{enumerate}[label=\textup{(\roman*)}]
			\item \emph{Gross indemnities.} If $R_\beta$ is
			nondecreasing a.e.\ on $(m_0,1)$, then there exists
			$x_c\in[0,\bar x]$ such that
			\begin{equation}
				\label{eq:Y_single_crossing}
				I_f(x)\le I_e(x)\quad(0\le x<x_c),
				\qquad
				I_f(x)\ge I_e(x)\quad(x_c<x\le\bar x).
			\end{equation}
			
			\item \emph{Expenditure and net payments.} If $R_0$ is
			nondecreasing a.e.\ on $(0,1)$, then $\pi_f\ge\pi_e$ and
			there exists $x_n\in[0,\bar x]$ such that
			\begin{equation}
				\label{eq:net_single_crossing}
				N_f(x)\le N_e(x)\quad(0\le x<x_n),
				\qquad
				N_f(x)\ge N_e(x)\quad(x_n<x\le\bar x).
			\end{equation}
			Whenever $K_f\ne K_e$, both signs of $N_f(X)-N_e(X)$ occur
			with positive probability; if also $p_\theta>0$, then
			$\pi_f>\pi_e$.
			
			\item \emph{Pointwise indemnity dominance.} If $R_h$ is
			nondecreasing a.e.\ on $(0,1)$ for every
			$h\in[0,\bar\pi-\pi_e]$, then
			\begin{equation}
				\label{eq:pointwise_indemnity}
				I_f(x)\ge I_e(x)
				\qquad(0\le x\le\bar x),
			\end{equation}
			with $\pi_f>\pi_e$ whenever $K_f\ne K_e$.
		\end{enumerate}
	\end{prop}
	
	\begin{proof}
		See Appendix~\ref{app:global_Y_reallocation}.
	\end{proof}
	
	The three parts evaluate $T_f-T_e$ against three natural levels:
	setting $h=\beta$ yields single crossing of gross indemnities~(i);
	setting $h=0$ yields single crossing of net payments and rules out
	$\pi_f<\pi_e$ (since $T_f(0)-T_e(0)=\pi_f-\pi_e<0$ would force
	$T_f\le T_e$ everywhere, contradicting optimality of $K_e$) without
	solving for $K_f$~(ii); and enforcing the order across all
	$h\ge0$ lets $h\downarrow\beta$ to yield pointwise indemnity
	dominance~(iii).
	
	Proposition~\ref{prop:global_Y_reallocation} yields direct primitive criteria for smooth reference laws. Put 
	$$
	y(p):=Q_v(1-p) \quad \text{and} \quad A_u(w):=-\frac{u''(w)}{u'(w)},
	$$
	clearly $A_u$ is the Arrow--Pratt measure of absolute risk aversion. Assume that $y$ is locally absolutely continuous on $(0,1)$, and that $\mathfrak m_{C_0}\in C^1((0,1)\times[0,\bar t])$ with
	$$
	A_{C_0}(p,k):=\frac{\partial_k\mathfrak m_{C_0}(p,k)}{\mathfrak m_{C_0}(p,k)}>0
	$$
	notice that if $C_0=\Pi$, $\partial_p\mathfrak m_\Pi\equiv0$ and $A_\Pi(p,k)=\bar A_u(\varpi-k)$, where $	\bar A_u(z):=-\frac{\E[u''(z+Y)]}{\E[u'(z+Y)]}$. We say that the conditional laws of $Y$ given $U=p$ are \emph{nonincreasing in the likelihood-ratio order} if, for all $0<p_1<p_2<1$, their densities $f(\cdot\mid p_1)$ and $f(\cdot\mid p_2)$ (with respect to Lebesgue measure when $Y\mid U$ is continuous, or a common dominating measure in general) satisfy
	$$
	f(y_2\mid p_2)f(y_1\mid p_1)\le f(y_1\mid p_2)f(y_2\mid p_1) \quad \text{a.e.\ for } y_1<y_2
	$$
	---that is, the likelihood ratio $y\mapsto f(y\mid p_2)/f(y\mid p_1)$ is nonincreasing. This standard negative-dependence class covers independence $\Pi$, negatively correlated Gaussian copulas, and negative-dependence Farlie--Gumbel--Morgenstern copulas. Then we have the following corollary to specify  primitive criteria for upward insurance demand and pointwise indemnity dominance when increasing ambiguity radius $\epsilon$:

	\begin{cor}
		\label{cor:general_independence}
		Suppose that for every $k\in[0,\bar t]$ and a.e.\ $p\in(0,1)$,
		\begin{equation}
			\label{eq:primitive_test}
			-A_u\bigl(\varpi-k+y(p)\bigr)y'(p)
			-\frac{\partial_p\mathfrak m_{C_0}(p,k)}
			{\mathfrak m_{C_0}(p,k)}
			\ge
			q(p)\Bigl[A_{C_0}(p,k)
			-A_u\bigl(\varpi-k+y(p)\bigr)\Bigr]^+.
		\end{equation}
		\begin{enumerate}[label=\textup{(\roman*)}]
			\item For all $0\le e<f\le1$, $\pi_f\ge\pi_e$ and net
			payments satisfy \eqref{eq:net_single_crossing}.
			
			\item If, in addition, $u$ exhibits decreasing absolute
			risk aversion and $\{\nu_{C_0}(p,\cdot)\}$ is nonincreasing
			in the MLR order, then
			\begin{equation}
				\label{eq:dara_indemnity_order}
				I_\epsilon(x)\ge I_0(x)
				\qquad(0\le x\le\bar x,\;0\le\epsilon\le1).
			\end{equation}
		\end{enumerate}
	\end{cor}
	
	\begin{proof}
		See Appendix~\ref{app:general_independence}.
	\end{proof}
	
	Under $C_0=\Pi$, \eqref{eq:primitive_test} simplifies to
	$-A_u(z+y(p))y'(p)\ge q(p)[\bar A_u(z)-A_u(z+y(p))]^+$
	($z:=\varpi-k$), and by reparameterising $\epsilon$, part~(i)
	extends verbatim to every mixture $C_0=(1-\alpha)\Pi+\alpha C^-$.
	Under exponential utility, $A_u=A_{C_0}=\eta$ and
	$R_h(p)=e^{\eta h}a_f(p)/a_e(p)$, so whenever $a_-/a_{C_0}$ is
	nondecreasing a.e.\ on $(0,1)$ (in particular, for every mixture of
	$\Pi$ and $C^-$), Proposition~\ref{prop:global_Y_reallocation}(iii)
	delivers pointwise dominance $I_f\ge I_e$ for all $0\le e<f\le1$.
	
\subsection{Opposite expenditure responses under smooth dependence}
\label{subsec:smooth_reversals}

Combining the downward criterion of
Proposition~\ref{prop:primitive_contraction} with the upward
criterion of Corollary~\ref{cor:general_independence}, the following
theorem shows that strictly opposite expenditure responses arise on
open classes of smooth, strictly positive reference copula densities
with identical marginals, preferences, and layer prices.

\begin{thm}
	\label{thm:smooth_reversal}
	
	Suppose that $u'$ is strictly convex, $p_\theta>m_0$, $\pi_1>0$,
	and $Y$ is bounded with $Q_v\in C([0,1])$ nonconstant on
	$(1-p_\theta,1-m_0)$. Write $(X,Y)=(Q_X(U),Q_v(V))$ with uniform
	marginals on $[0,1]$.
	
	\begin{enumerate}[label=\textup{(\roman*)}]
	\item There exists a nonempty, relatively $C^0$-open class
	$\mathcal D_\downarrow$ of strictly positive continuous
 copula densities for $(U,V)$ such that, for every
	reference law $C_0$ with density in $\mathcal D_\downarrow$,
	optimal expenditure $\pi_\epsilon$ is strictly decreasing on
	$[0,1]$.
		
	\item Suppose in addition that $u\in C^3(\mathbb R)$,
	$Q_v\in C^1([0,1])$, $\bar q:=\sup_{(m_0,1)}q<\infty$, the
	optimal contract under independence $\Pi$ has positive
	expenditure, and
	\begin{equation}
		\label{eq:strict_primitive_margin}
		\bar q\bigl[Q_v(1)-Q_v(0)\bigr]\max_{[w_-,w_+]}|A_u'|
		<\min_{[w_-,w_+]}A_u\cdot\min_{[0,1]}Q_v',
	\end{equation}
	where $A_u:=-u''/u'$, $w_-:=\varpi+Q_v(0)-\bar t$, and
	$w_+:=\varpi+Q_v(1)$. Then there exists a relatively $C^1$-open
	class $\mathcal D_\uparrow$ of strictly positive $C^1$ reference
	copula densities, containing $c\equiv1$, such that, for every
	reference law $C_0$ with density in $\mathcal D_\uparrow$,
	$\pi_\epsilon$ is strictly increasing on $[0,1]$.
	\end{enumerate}
	
	Each constructed class contains $C^\infty$ densities under which
	$Y$ is stochastically decreasing in $U$, and every reference
	density in it satisfies
	\begin{equation}
		\label{eq:strict_gross_gain}
		H_f^K(p)>H_e^K(p)
	\end{equation}
	for all $K\in\mathfrak R$, $p\in(0,1)$, and $0\le e<f\le1$.
\end{thm}

	\begin{proof}
		See Appendix~\ref{app:smooth_reversal}.
	\end{proof}
	
Theorem~\ref{thm:smooth_reversal} shows that fixing both marginal
distributions, preferences, layer prices, negative reference
dependence, and even strictly rising gross hedging gains
\eqref{eq:strict_gross_gain} across all layers still leaves the
direction of insurance expenditure undetermined: strictly falling
and strictly rising expenditure paths each persist on open classes
of smooth, strictly positive reference densities. Part~(i) holds
across linear, concave, and inverse-$S$ distortions alike (when
$m_0=0$, $p_\theta>m_0$ reduces simply to $\theta>0$). In part~(ii),
condition~\eqref{eq:strict_primitive_margin} requires absolute risk
aversion to vary moderately relative to the slope of $Q_v$ (holding
automatically under CARA utility, where $A_u'\equiv0$), ensuring
that independence and its $C^1$-neighbours satisfy the
level-crossing principle of
Proposition~\ref{prop:global_Y_reallocation}(ii).

\begin{figure}[H]
		\centering
		\includegraphics[width=0.96\linewidth]{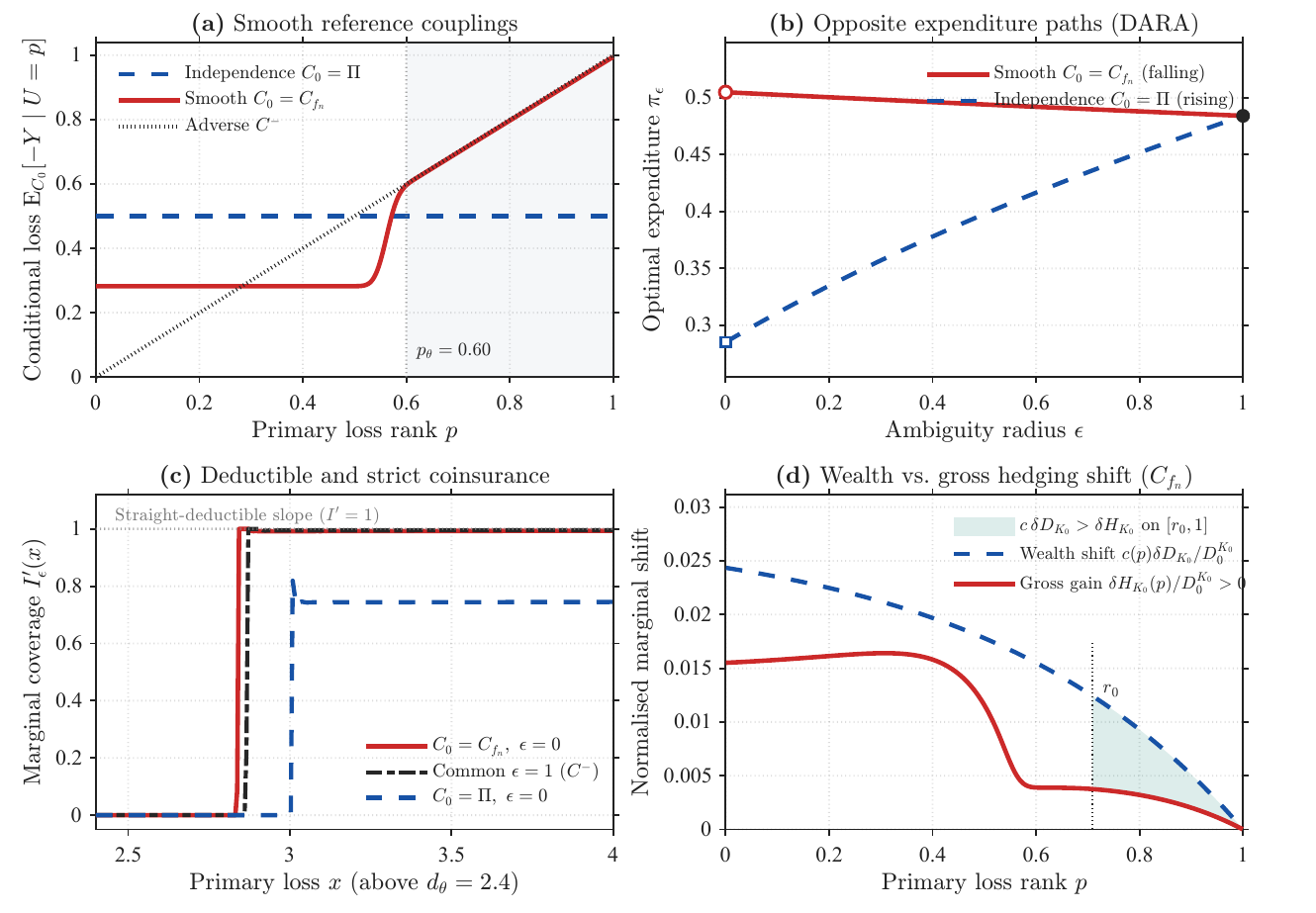}
		\caption{Opposite expenditure responses with DARA preferences
			and coinsurance in Example~\ref{ex:smooth_dara_reversal}
			($\varpi=1$, comparing $C_0=\Pi$ with a strictly positive
			Bernstein copula density $f_n$ of degree $800$, pooling threshold $d=0.56<p_\theta$, and uniform mixing weight $0.008$).
			\textbf{(a)}~Conditional secondary loss
			$\E_{C_0}[-Y\mid U=p]$ under $\Pi$, $f_n$, and $C^-$, with
			mandatory retention rank $p_\theta=0.60$.
			\textbf{(b)}~Optimal expenditure $\pi_\epsilon$ increases
			strictly under $\Pi$ and decreases strictly under $f_n$,
			meeting at $\epsilon=1$. \textbf{(c)}~Marginal coverage
			rates $I_\epsilon'(x)$ confirming strict coinsurance
			($0<I'<1$) above a positive deductible in both economies.
			\textbf{(d)}~At $K_0$ under $f_n$, the normalised gross
			hedging gain $\delta H_{K_0}(p)/D_0^{K_0}$ is strictly
			positive on $(0,1)$, yet stays strictly below the
			normalised wealth-value shift $c(p)\delta D_{K_0}/D_0^{K_0}$
			across the insured band $[r_0,1]$ (shaded).}
		\label{fig:smooth_reversal}
	\end{figure}

What separates the two classes is where dependence uncertainty sits
along the loss distribution. To construct a smooth density
$f_n\in\mathcal D_\downarrow$, the proof in
Appendix~\ref{app:smooth_reversal} builds a degree-$n$ Bernstein
copula (\citet{sancetta2004bernstein}) parameterised by a pooling
threshold $d<p_\theta$ and a small uniform mixing weight
$\delta_n>0$ (see \eqref{eq:bernstein_reference}). Conditionally on
$U=p$, the Bernstein kernel pools secondary outcomes nearly
uniformly on $\{U\le d\}$---leaving ample scope for adverse
rearrangement among necessarily retained losses and thus guaranteeing
$\underline\Gamma_\theta>0$---while tracking the adverse pairing
closely on $\{U\ge p_\theta\}$ so that $\overline H_\theta$ becomes
arbitrarily small for large $n$; mixing with weight $\delta_n>0$ on
independence renders the polynomial density strictly positive and
ensures \eqref{eq:strict_gross_gain}. The next example illustrates
both regimes under DARA preferences and strictly concave pricing,
where the optimal contracts exhibit strict coinsurance rather than
straight deductibles.
	\begin{example}\label{ex:smooth_dara_reversal}
		
		Let $X=4U$ and $Y=-V$ with uniform marginals on $[0,1]$, fix
		any initial wealth $\varpi>0$, and set
		\begin{equation}
			\label{eq:smooth_reversal_primitives}
			u(w)=-e^{-w}-\frac12e^{-2w},
			\qquad
			\g(s)=\frac{1-e^{-2s}}{1-e^{-2}},
			\qquad
			1+\theta=\frac{1-e^{-2}}{1-e^{-4/5}}.
		\end{equation}
		Here $u$ exhibits strictly decreasing absolute risk aversion
		($1<A_u<2$, $|A_u'|\le1/4$), $\g$ is strictly concave
		($W''/W'\equiv2$), and $p_\theta=3/5>0$ with
		$\rho(1^-)=2/(1-e^{-4/5})<4$. As verified in
		Appendix~\ref{app:smooth_reversal}, this economy satisfies
		Theorem~\ref{thm:smooth_reversal}(i)--(ii), and at every
		$\epsilon\in[0,1]$ the optimal contract in both classes
		consists of a positive deductible followed by strict
		coinsurance ($0<I_\epsilon'<1$).
		
		Figure~\ref{fig:smooth_reversal} illustrates these two smooth
		economies at $\varpi=1$. Comparing $C_0=\Pi$ with a strictly
		positive Bernstein copula density $f_n$ (panel~a), optimal
		expenditure rises strictly under $\Pi$ and falls strictly under
		$f_n$ towards their common optimum at $\epsilon=1$ (panel~b),
		with strict coinsurance above a positive deductible throughout
		(panel~c). Panel~(d) confirms that at $K_0$ under $f_n$, the
		gross hedging gain $\delta H_{K_0}(p)$ is strictly positive on
		all of $(0,1)$, yet stays strictly below the wealth-value shift
		$c(p)\delta D_{K_0}$ across the insured band $[r_0,1]$.
	\end{example}
	
\section{The Straight-Deductible Regime}
\label{sec:demand}

The straight deductible is the most common contract form in
insurance practice and classical theory. Because the local shape
analysis of Section~\ref{subsec:local_shape} relies on smoothness
assumptions, we now establish differentiability-free conditions
under which the global optimum reduces to a straight deductible, and
show that within this one-parameter family the direction of
expenditure is determined completely by the insured-state
marginal-utility share.

For $s\in(0,1]$, set $H_{\g}(s):=\g(s)/s$, which up to the factor
$1+\theta$ is the price per dollar of expected payout on the layer
with tail probability $s$. For $d\in[0,\bar x]$, denote the
straight-deductible schedule and its endogenous premium by
\[
I^d(x):=(x-d)^+,
\qquad
K^d(p):=\min\{Q_X(p),d\},
\qquad
\pi(d):=\pi(K^d).
\]
The following theorem identifies two sufficient routes---one purely
through pricing, the other through hedging dominance---under which
the global optimum is a straight deductible.

\begin{thm}
	\label{thm:ded}
	Recall $s_\theta,p_\theta$, and $d_\theta$ from
	\eqref{eq:insurable_threshold}. Fix $\theta\ge0$ and
	$\epsilon\in[0,1]$, and set
	$\psi_\epsilon(d):=J_\epsilon(K^d;\pi(d))$ for $d\in[0,\bar x]$.
	Suppose that either of the following holds:
\begin{enumerate}[label=\textup{(\Alph*)},start=16]
	\item $Y$ is stochastically decreasing in $U$ under $C_0$
	(see \eqref{eq:reference_sd}) and $H_{\g}$ is nondecreasing on
	$(0,s_\theta]$.
\end{enumerate}
	\begin{enumerate}[label=\textup{(\Alph*)},start=8]
		\item For every $k\in[0,\bar t]$, the map
		$p\mapsto\mathfrak m_\epsilon(p,k)/W'(p)$ is nondecreasing
		a.e.\ on $(p_\theta,1)$.
	\end{enumerate}
	Then the unique optimum is a straight deductible
	$K^{d_\epsilon}$ with $d_\epsilon\in[d_\theta,\bar x]$.
	Moreover, $\psi_\epsilon\in C^1(0,\bar x)$ and satisfies
	\begin{equation}
		\label{eq:ded_psi_sign}
		\psi_\epsilon'(d)>0\quad\bigl(d\in(0,d_\epsilon)\bigr),
		\qquad
		\psi_\epsilon'(d)<0\quad\bigl(d\in(d_\epsilon,\bar x)\bigr).
	\end{equation}
\end{thm}

\begin{proof}
	See Appendix~\ref{app:thm_ded}.
\end{proof}

Condition~\textup{(P)} extends the classical straight-deductible
results of \citet{arrow1974optimal} and \citet{raviv1979design} to
distortion pricing and ambiguous secondary risk, sharpening the
hazard-rate condition of \citet{chi2019deductible} to the insurable
range $(0,s_\theta]$. It includes expected-value pricing $\g(s)=s$
(as illustrated by Example~\ref{ex:threshold}) and every convex
distortion, while excluding strictly concave distortions and every
distortion with $\g'(0^+)=\infty$. Condition~\textup{(H)}, by
contrast, accommodates strictly concave distortions whenever
secondary losses deteriorate rapidly enough: under
Assumption~\ref{ass:local} on $(p_\theta,1)$ it is equivalent to
$\gamma_\epsilon\ge0$, and at $\epsilon=1$ with smooth $Q_v$ it
reads $A_u(\varpi+Q_v(s)-k)Q_v'(s)\ge-\g''(s)/\g'(s)$ on
$(0,s_\theta)\times[0,\bar t]$.

Let $\mathcal E\subseteq[0,1]$ denote the set of ambiguity radii at
which~\textup{(P)} or~\textup{(H)} holds. Under~\textup{(P)},
$\mathcal E=[0,1]$; otherwise $\mathcal E$ is a closed interval
(possibly empty), because $\mathfrak m_\epsilon(p,k)/W'(p)$ is
affine in $\epsilon$ and a.e.\ monotonicity is preserved under
convex combinations and pointwise limits. When $Q_v(0)>-\infty$ and
$\g'(0^+)=\infty$, neither condition can hold:
$H_{\g}(s)\to\infty$ as $s\downarrow0$ rules out~\textup{(P)}, while
boundedness of $\mathfrak m_\epsilon$ and $W'(1^-)=\infty$ force
$\mathfrak m_\epsilon(p,k)/W'(p)\to0$, ruling out~\textup{(H)}.
Whenever $a_-/W'$ is nondecreasing on $(p_\theta,1)$---that is,
whenever adverse secondary risk outweighs the pricing gradient
$W''/W'$ across potentially insurable ranks---exponential utility
yields an explicit threshold above which condition~\textup{(H)}
holds and straight deductibles are restored.

\begin{cor}
	\label{cor:cara_ded}
	Let $u(w)=-\eta^{-1}e^{-\eta w}$ and assume $a_{C_0},a_-$ in
	\eqref{eq:effective_endowment} are strictly positive and locally
	absolutely continuous on $(m_0,1)$. Condition~\textup{(H)} holds
	at radius $\epsilon$ if and only if $a_\epsilon/W'$ is
	nondecreasing on $(p_\theta,1)$. Whenever $a_-/W'$ is
	nondecreasing on $(p_\theta,1)$, define
	\begin{equation}
		\label{eq:eps_ded}
		\epsilon_{\mathrm{ded}}
		:=\esssup_{\substack{p\in(p_\theta,1)\\
				(a_{C_0}/W')'(p)<0}}
		\frac{-(a_{C_0}/W')'(p)}
		{(a_-/W')'(p)-(a_{C_0}/W')'(p)}
		\in[0,1]
		\qquad(\esssup\varnothing:=0).
	\end{equation}
	Then $[\epsilon_{\mathrm{ded}},1]\subseteq\mathcal E$: for every
	$\epsilon\in[\epsilon_{\mathrm{ded}},1]$, the unique optimum
	$K_\epsilon$ is a straight deductible.
\end{cor}

\begin{proof}
	Under exponential utility,
	$\mathfrak m_\epsilon(p,k)/W'(p)
	=e^{-\eta(\varpi-k)}a_\epsilon(p)/W'(p)$, so
	condition~\textup{(H)} is equivalent to
	$(a_\epsilon/W')'=(1-\epsilon)(a_{C_0}/W')'
	+\epsilon(a_-/W')'\ge0$ a.e.\ on $(p_\theta,1)$. Solving these
	pointwise linear inequalities in $\epsilon$ when
	$(a_-/W')'\ge0$ a.e.\ yields
	$[\epsilon_{\mathrm{ded}},1]\subseteq\mathcal E$, and
	Theorem~\ref{thm:ded} gives straight-deductible optimality.
\end{proof}

Within $\mathcal E$, contract shape stays fixed in the
one-parameter family $\{K^d\}$, yielding a complete characterisation
of expenditure monotonicity and its direction. For $d\in(0,\bar x)$
with $p_d:=F_X(d)$, define the marginal utility, total expected
marginal utility, and insured-state marginal-utility share under the
reference ($j=0$) and adverse ($j=1$) laws by
\begin{equation}
	\label{eq:shares}
	m_j^d(p):=\mathfrak m_j\bigl(p,\pi(d)+K^d(p)\bigr),
	\qquad
	D_j(d):=\int_0^1 m_j^d(p)\ddp,
	\qquad
	S_j(d):=\frac{\displaystyle\int_{p_d}^1 m_j^d(p)\ddp}{D_j(d)},
\end{equation}
with $D_\epsilon(d)$ and $S_\epsilon(d)$ defined analogously from
$\mathfrak m_\epsilon$. Rewriting the derivative of $\psi_\epsilon$
(derived in Appendix~\ref{app:thm_ded}) in terms of these shares
gives
\begin{equation}
	\label{eq:ded_foc}
	\psi_\epsilon'(d)
	=D_\epsilon(d)\bigl[c(p_d)-S_\epsilon(d)\bigr],
	\qquad d\in(0,\bar x).
\end{equation}

\begin{prop}[Expenditure in the deductible regime]
	\label{thm:demand}
	Let $\mathcal E=[e_1,e_2]\subseteq[0,1]$ be a nonempty closed
	interval on which \textup{(P)} or \textup{(H)} of
	Theorem~\ref{thm:ded} holds.
	\begin{enumerate}[label=\textup{(\roman*)}]
		\item Optimal expenditure $\pi_\epsilon$ moves monotonically
		on $\mathcal E$ between $\pi_{e_1}$ and $\pi_{e_2}$: it is
		nondecreasing if $\pi_{e_1}<\pi_{e_2}$, nonincreasing if
		$\pi_{e_1}>\pi_{e_2}$, and constant if $\pi_{e_1}=\pi_{e_2}$.
		Whenever $\pi_{e_1}\ne\pi_{e_2}$, distinct radii
		$\epsilon_1,\epsilon_2\in\mathcal E$ cannot yield the same
		partial expenditure $0<\pi_{\epsilon_1}<\bar\pi$.
		
		\item For any $e<f$ in $\mathcal E$ with $0<\pi_e<\bar\pi$
		and $d_*:=d_e\in(0,\bar x)$,
		\begin{equation}
			\label{eq:demand_direction}
			\sgn(\pi_f-\pi_e)=\sgn\bigl(S_1(d_*)-S_0(d_*)\bigr).
		\end{equation}
		
		\item If $p\mapsto m_1^d(p)/m_0^d(p)$ is nondecreasing a.e.\
		on $(0,1)$ for every $d\in(0,\bar x)$, then $\pi_\epsilon$
		is nondecreasing on $\mathcal E$ (and $\pi_f>\pi_e$ whenever
		$e<f$, $0<\pi_e<\bar\pi$, and this ratio is not a.e.\
		constant at $d_e$).
	\end{enumerate}
\end{prop}

\begin{proof}
	See Appendix~\ref{app:thm:demand}.
\end{proof}

Equation~\eqref{eq:demand_direction} isolates the exact quantity
that governs demand in the deductible regime: not the gross rise in
marginal utility above $d_*$, but whether the \emph{share} of total
marginal utility concentrated above $d_*$ is higher under $C^-$ than
under $C_0$. In particular, if $K_0=K^d$ ($d\in(0,\bar x)$) and
$C_0$ agrees with $C^-$ on $\{X\le d\}$, then $\Delta(K^d)=0$ and
$K_\epsilon=K^d$ stays invariant on $[0,1]$
(Proposition~\ref{prop:exposure}(ii)); conversely, if
$0\in\mathcal E$, $u'$ is convex, and $Y\mid X>d$ has the same
conditional law under $C_0$ and $C^-$, then the numerator of
$S_j(d)$ is unchanged while prudence yields $D_1(d)\ge D_0(d)$, so
$S_1(d)\le S_0(d)$ and expenditure is nonincreasing on $\mathcal E$.

\section{Rank-Dependent Duality under Exponential Utility}
\label{sec:rdu}

Under exponential utility $u(w)=-\eta^{-1}e^{-\eta w}$ ($\eta>0$),
the insurance-design formulation admits an exact structural
equivalence: changing variables to the pricing rank converts
distortion pricing into expected-value pricing while turning the
intractable claim into an induced probability weighting function.
This echoes the connection between exponential utility and
probability distortion identified by \citet{li2023robust} in robust
portfolio choice with intractable claims, and extends it to
endogenous distortion-premium insurance. Recall the conditional
exponential moments $a_C,a_-,a_\epsilon$ from
\eqref{eq:effective_endowment}, and put
$M_\eta:=\E[e^{-\eta Y}]\in(0,\infty)$, so that
$\int_0^1a_\epsilon(p)\ddp=M_\eta$ for every coupling.  Introducing
	the pricing rank $r:=W(p)$, define the transformed loss and
	retention quantiles
	\begin{equation}
		\label{eq:rdu_rank_change}
		\widetilde Q_X(r):=Q_X\bigl(W^{-1}(r)\bigr),
		\qquad
		\widetilde K(r):=K\bigl(W^{-1}(r)\bigr),
	\end{equation}
	and the induced probability weighting function
	\begin{equation}
		\label{eq:induced_weight}
		\omega_\epsilon(r)
		:=\frac1{M_\eta}\int_0^{W^{-1}(r)}a_\epsilon(p)\ddp,
		\qquad 0\le r\le1.
	\end{equation}
The following proposition formulates the induced rank-dependent
insurance problem.
	\begin{prop}
		\label{prop:induced_rdu}
		The map $K\mapsto\widetilde K$ is a bijection between
		$\mathfrak R$ and
		\[
		\widetilde{\mathfrak R}
		:=\bigl\{L\in\AC[0,1]:L(0)=0,\;
		0\le L'\le\widetilde Q_X'\text{ a.e.}\bigr\}.
		\]
		For every $K\in\mathfrak R$,
		\begin{align}
			\pi(K)
			&=(1+\theta)\int_0^1
			\bigl[\widetilde Q_X(r)-\widetilde K(r)\bigr]\dr,
			\label{eq:rdu_expected_price}\\
			\frac{F(K,C_\epsilon^*)}{M_\eta}
			&=\int_0^1 u\bigl(\varpi-\pi(K)-\widetilde K(r)\bigr)
			\,\dd\omega_\epsilon(r).
			\label{eq:rdu_equivalence}
		\end{align}
		Moreover, $\omega_\epsilon$ is an absolutely continuous,
		strictly increasing probability weighting function with
		\begin{equation}
			\label{eq:rdu_density}
			\omega_\epsilon'\bigl(W(p)\bigr)
			=\frac{a_\epsilon(p)}{M_\eta W'(p)}
			\qquad\text{for a.e.\ }p\in(0,1),
		\end{equation}
		and for all $0\le\epsilon_1<\epsilon_2\le1$,
		\begin{equation}
			\label{eq:rdu_order}
			\omega_{\epsilon_2}(r)\le\omega_{\epsilon_1}(r)
			\qquad(0\le r\le1).
		\end{equation}
	\end{prop}
	
	\begin{proof}
		Because $W$ is strictly increasing and absolutely continuous
		with positive derivative on $(0,1)$, its inverse is absolutely
		continuous and $r=W(p)$ preserves the increment bounds
		\eqref{eq:increment}, giving the stated bijection. Changing
		variables in \eqref{eq:premiumK} gives
		\eqref{eq:rdu_expected_price}, while substituting
		\eqref{eq:induced_weight} into
		$F(K,C_\epsilon^*)=\int_0^1a_\epsilon(p)u(\varpi-\pi(K)-K(p))\ddp$
		gives \eqref{eq:rdu_equivalence}; differentiation yields
		\eqref{eq:rdu_density}. Finally, setting $Z:=e^{-\eta Y}$,
		comonotonicity of $Z$ and $U$ under $C^-$ implies
		$\int_0^p a_-(t)\dt=\inf_{C\in\mathcal C}\E_C[Z\1_{\{U\le p\}}]
		\le\int_0^p a_{C_0}(t)\dt$, and affinity in $\epsilon$ yields
		\eqref{eq:rdu_order}.
	\end{proof}
	
	Writing $\widetilde{\mathcal W}_K:=\varpi-\pi(K)-\widetilde K(V)$
	with $V\sim\mathrm{Unif}(0,1)$, we have
	$F_{\widetilde{\mathcal W}_K}^{-1}(s)=\varpi-\pi(K)-\widetilde K(1-s)$
	a.e., so \eqref{eq:rdu_equivalence} recovers the rank-dependent
	utility (RDU) representation of \citet{quiggin1982anticipated} under
	expected-value pricing for $\widetilde Q_X$. This duality unifies
	three earlier CARA results geometrically:
	(a)~by \eqref{eq:rdu_density}, the net hedging gradient in
	Theorem~\ref{thm:shape} equals
	$\gamma_\epsilon(p)=\frac{\dd}{\dd p}\log\omega_\epsilon'(W(p))$;
	(b)~since $s_\epsilon(p)=1-\omega_\epsilon(W(p))$, the
	full-insurance condition \eqref{eq:full_test} reads
	$\omega_\epsilon(r)\le(1+\theta)r-\theta$ on $[W(m_0),1]$, so
	\eqref{eq:rdu_order} immediately explains the one-sided
	full-insurance threshold; and
	(c)~although raising $\epsilon$ always shifts $\omega_\epsilon$
	towards larger losses in first-order stochastic dominance
	\eqref{eq:rdu_order}, this order alone allows expenditure to fall
	(Example~\ref{ex:concave_falling}), whereas the stronger monotone
	likelihood ratio ordering of $\omega_f'/\omega_e'$ is equivalent to
	Proposition~\ref{prop:global_Y_reallocation}(iii) and guarantees
	pointwise dominance $I_f\ge I_e$.
	
	We next solve the converse problem: which probability weighting
	functions can be generated from a prescribed secondary marginal
	$F_Y$? Fix $\epsilon\in[0,1)$ and let $\omega:[0,1]\to[0,1]$ be
	absolutely continuous and nondecreasing with $\omega(0)=0$ and
	$\omega(1)=1$. Define its implied reference kernel
	\begin{equation}
		\label{eq:implied_reference_kernel}
		h_{\omega,\epsilon}(p)
		:=\frac{M_\eta\omega'\bigl(W(p)\bigr)W'(p)-\epsilon a_-(p)}
		{1-\epsilon}.
	\end{equation}
	Call $\omega$ \emph{attainable in contract value} if some reference
	coupling makes \eqref{eq:rdu_equivalence} hold with $\omega$ in
	place of $\omega_\epsilon$ for every $K\in\mathfrak R$, and
	\emph{exactly attainable} if $\omega$ coincides with
	\eqref{eq:induced_weight} for some reference rank coupling. Recall
	that $A\preceq_{\mathrm{cx}}B$ denotes convex order
	($\E[\phi(A)]\le\E[\phi(B)]$ for every convex $\phi$ with finite
	expectations). We present the following theorem to characterize the attainability of probability weighting functions:
	
	\begin{thm}
		\label{thm:rdu_attainability}
		Let $Z:=e^{-\eta Y}$ and $X:=Q_X(U)$.
		\begin{enumerate}[label=\textup{(\roman*)}]
			\item The weighting function $\omega$ is attainable in
			contract value if and only if
			\begin{equation}
				\label{eq:rdu_convex_order}
				\E\bigl[h_{\omega,\epsilon}(U)\mid X\bigr]
				\preceq_{\mathrm{cx}}Z.
			\end{equation}
			
			\item It is exactly attainable if and only if
			\begin{equation}
				\label{eq:rdu_convex_order_atomless}
				h_{\omega,\epsilon}(U)\preceq_{\mathrm{cx}}Z.
			\end{equation}
			
			\item If $m_0=0$, the two notions coincide; in this case,
			when $Y\in[y_-,y_+]$ a.s., attainability requires
			\begin{equation}
				\label{eq:rdu_density_bounds}
				(1-\epsilon)e^{-\eta y_+}+\epsilon a_-(p)
				\le M_\eta\omega'\bigl(W(p)\bigr)W'(p)
				\le(1-\epsilon)e^{-\eta y_-}+\epsilon a_-(p)
			\end{equation}
			for a.e.\ $p\in(0,1)$.
		\end{enumerate}
	\end{thm}
	
	\begin{proof}
		See Appendix~\ref{app:rdu_attainability}.
	\end{proof}
	
	Dependence can redistribute the exponential moment of $Y$ across
	primary-loss states, but convex order shows that it cannot generate
	more dispersion in conditional exponential moments than is inherent
	in $Y$ itself. When $m_0>0$, every admissible retention vanishes on
	$[0,m_0]$, so contract values identify only the aggregate weight
	assigned to the zero-loss atom rather than its internal allocation.

\section{Conclusion}
\label{sec:conclusion}

We have developed an endogenous-premium theory of optimal insurance
design when an observable primary loss coexists with an intractable
secondary cash flow under fixed-marginal dependence ambiguity.
Because distortion premiums depend solely on the primary-loss
marginal, a single anti-comonotonic mixture is uniformly least
favourable across all no-sabotage contracts, reducing the maxmin
problem to a strictly concave quantile programme. Locally, comparing
a net hedging gradient against a pricing gradient partitions loss
ranks into full marginal coverage, coinsurance, and retention via a
double-obstacle equation that collapses to a parameter-free
boundary-value problem under exponential utility.

At the boundaries of the loss distribution, dependence ambiguity
acts asymmetrically. Full insurance eliminates dependence exposure
completely and persists above an exact threshold, attained either
through a no-loss cross-hedging trigger under positive proportional
loading or through hedging dominance under concave distortion
loading. At the upper tail, pricing steepness races against adverse
secondary marginal utility to separate endogenous policy limits from
full tail coverage; when an unbounded secondary lower tail
dismantles an endogenous cap at small ambiguity radii, the exact
asymptotic width of the revived layer governs a sharp phase
transition in welfare sensitivity, breaking classical $O(\epsilon^2)$
scaling whenever $r_*=(\beta+\gamma)/(\beta-\alpha)\in(1,2)$ and
producing exact nonquadratic losses of order $\epsilon^{r_*}$.

Across partial coverage, disentangling dependence exposure from
insurance spending exposes a fundamental tension. Greater ambiguity
always reduces dependence exposure, yet under prudence raises both
the gross hedging benefit of every loss layer and the marginal value
of the wealth used to finance premiums. Our interval comparison
principle, primitive contraction criterion, and level-crossing
payment comparisons pin down when each force prevails, and our
Bernstein copula theorem establishes that smooth, strictly positive
reference densities with identical marginals, DARA preferences, and
concave pricing can generate strictly opposite expenditure
paths---even as every layer's gross hedging benefit increases
strictly at every fixed contract. In the straight-deductible regime identified by our pricing and
hedging routes, expenditure moves monotonically in the exact
direction determined by the insured-state marginal-utility share. Under exponential utility, these
findings admit an exact rank-dependent duality whose attainable
probability weighting functions are characterised by convex order.
Extending the analysis to ambiguity sets with correlation or
joint-tail constraints, where the least-favourable coupling depends
endogenously on the chosen indemnity, remains an open direction for
future research.
	
	\clearpage
\newpage
\section*{\Large{Appendix}}\label{append}

	\appendix
	\normalsize
	
	\section{Proofs}
	\label{app:proof}
	
	\subsection{Proof of Lemma~\ref{lem:budget_reform}}
	\label{app:premium}
	
	\begin{proof}
		
		Set $Z:=I(X)$ and let $F_Z$ denote its distribution
		function. Since $I(0)=0$ and $0\le I'\le1$ a.e.,
		$0\le Z\le X\le\bar x$.
		The probabilities $\BP(Z\ge z)$ and $\BP(Z>z)$
		differ only at the atoms of $Z$, an at most countable set.
		Thus
		\begin{equation}
			\label{eq:L25-a}
			\int_0^\infty\g(\BP(Z\ge z))\dz
			=
			\int_0^\infty[1-W(F_Z(z))]\dz.
		\end{equation}
		
		By continuity and monotonicity of $I$,
		\[
		F_Z^{-1}(p)=I(F_X^{-1}(p)).
		\]
		Indeed, for every $z\ge0$, the set
		$\{x\in[0,\bar x]:I(x)\le z\}$ is an interval
		$[0,y_z]$, and
		\begin{align*}
			I(F_X^{-1}(p))\le z
			&\Longleftrightarrow F_X^{-1}(p)\le y_z\\
			&\Longleftrightarrow p\le F_X(y_z)=F_Z(z)\\
			&\Longleftrightarrow F_Z^{-1}(p)\le z.
		\end{align*}
		
		In addition, Assumption~\ref{ass:dist} implies
		$W(p)=\int_0^pW'(t)\dt$, including at the endpoints.
		Tonelli's theorem gives
		\begin{align*}
			\int_0^1F_Z^{-1}(p)W'(p)\ddp
			&=
			\int_0^\infty\int_0^1
			\1_{\{p>F_Z(z)\}}W'(p)\ddp\dz\\
			&=
			\int_0^\infty[1-W(F_Z(z))]\dz.
		\end{align*}
		
		Since $F_Z^{-1}=Q_X-K$, substitution into
		\eqref{eq:L25-a} proves the claim.
		
	\end{proof}
	
	\subsection{Proof of Lemma~\ref{thm:exist_unique_K}}
	\label{app:proof_exist_unique_K}
	
	\begin{proof}
		
		Every $K\in\mathfrak R$ satisfies
		\[
		0\le K(p)\le Q_X(p)\le\bar x,
		\qquad
		0\le K(t)-K(s)\le\int_s^tq(r)\dr.
		\]
		Since $q\in L^1(0,1)$, the second inequality furnishes
		a common modulus of continuity.
		The Arzel\`a--Ascoli theorem gives relative compactness.
		
		If $K_n\to K$ uniformly, the increment inequalities
		pass to the limit. Absolute continuity of $Q_X$
		implies absolute continuity of $K$.
		Both $K$ and $Q_X-K$ are nondecreasing, so
		$0\le K'\le q$ a.e.
		Thus $\mathfrak R$ is closed and hence compact.
		Convexity follows immediately.
		
		Moreover,
		\[
		|B(K_n)-B(K)|
		\le\|K_n-K\|_\infty.
		\]
		Consequently, $K\mapsto T_K$ is affine and continuous
		in the uniform norm.
		If $T_K=T_L$ a.e., continuity gives equality everywhere.
		Evaluating at zero yields $\pi(K)=\pi(L)$ and hence
		$K=L$.
		
		Strict concavity of $u$ and injectivity of the map
		$K\mapsto T_K$ imply strict concavity of the objective.
		Continuity follows from Assumption~\ref{ass:gint}
		and dominated convergence.
		Existence and uniqueness follow.
		Finally, let $\epsilon_n\to\epsilon$ in $[0,1]$. By compactness
		of $\mathfrak R$, every subsequence of $\{K_{\epsilon_n}\}$
		admits a further subsequence converging uniformly to some
		$\tilde K\in\mathfrak R$. Since $F(\cdot,C_0)$ and $F(\cdot,C^-)$
		are continuous on $\mathfrak R$, passing to the limit in
		$F(K_{\epsilon_{n_k}},C_{\epsilon_{n_k}}^*)
		\ge F(K,C_{\epsilon_{n_k}}^*)$ shows that $\tilde K$ solves
		\eqref{eq:master_obj} at $\epsilon$. Uniqueness yields
		$\tilde K=K_\epsilon$, so $K_{\epsilon_n}\to K_\epsilon$
		uniformly.
		
	\end{proof}

	\subsection{Proof of Theorem~\ref{lem:pointwise}}
	\label{app:lem_pointwise}
	
	\begin{proof}
		
		Fix $K,\bar K\in\mathfrak R$ and set
		$K_s=\bar K+s(K-\bar K)$ for $s\in[0,1]$.
		By affinity of the premium,
		\[
		T_{K_s}=T_{\bar K}+s(T_K-T_{\bar K}),
		\]
		where
		\begin{equation}
			\label{eq:outflow_diff}
			T_K(p)-T_{\bar K}(p)
			=
			K(p)-\bar K(p)
			-(1+\theta)
			\int_0^1[K(t)-\bar K(t)]W'(t)\dt.
		\end{equation}

			The directional difference quotients are dominated
			in absolute value by
			\[
			\bar t\,\mathfrak m_\epsilon(p,\bar t),
			\]
			which is integrable by Assumption~\ref{ass:gint}.
			Dominated convergence yields
		
		\begin{align*}
			\left.\frac{\dd}{\ds}F(K_s,C_\epsilon^*)\right|_{s=0^+}
			&=
			-\int_0^1m(p)[T_K(p)-T_{\bar K}(p)]\ddp\\
			&=
			\int_0^1[m(p)-\lambda W'(p)]
			[\bar K(p)-K(p)]\ddp.
		\end{align*}
		
		The objective is concave and the feasible set is convex.
		The nonpositivity of this directional derivative for
		all $K$ is therefore necessary and sufficient for
		optimality.
		
		Since $\Phi'=m-\lambda W'$ a.e.\ and $\Phi(1)=0$,
		integration by parts gives
		\[
		\int_0^1[m-\lambda W'](\bar K-K)\ddp
		=
		-\int_0^1\Phi(\bar K'-K')\ddp.
		\]
		Thus \eqref{eq:vi} is equivalent to
		\begin{equation}
			\label{eq:maxKprime}
			\bar K\in
			\argmax_{K\in\mathfrak R}
			\int_0^1\Phi(p)K'(p)\ddp.
		\end{equation}
		The derivative bounds are pointwise,
		so \eqref{eq:maxKprime} is equivalent to
		\eqref{eq:Kbar_cases}.
		
	\end{proof}
	
	\subsection{Proof of Theorem~\ref{thm:shape}}
	\label{app:thm:shape}
	
	\begin{proof}
		
		Fix a compact interval $J_0\subset J$.
		The kernel is Lipschitz on $J_0\times[0,\bar t]$,
		so $m(p)=\mathfrak m_\epsilon(p,z(p))$ is absolutely
		continuous on $J_0$.
		The chain rule gives
		\begin{equation}
			\label{eq:m_chain}
			m'(p)
			=
			\partial_p\mathfrak m_\epsilon(p,z(p))
			+
			\partial_k\mathfrak m_\epsilon(p,z(p))\bar K'(p).
		\end{equation}
		
		Set $h=m/W'$.
		Local absolute continuity and positivity imply
		\begin{equation}
			\label{eq:motion}
			\begin{aligned}
				(\log h)'(p)
				&=\gamma_\epsilon(p,z(p))
				+A_\epsilon(p,z(p))\bar K'(p),\\
				\Phi'(p)&=W'(p)[h(p)-\lambda].
			\end{aligned}
		\end{equation}
		
		An absolutely continuous function has zero derivative
		a.e.\ on any level set.
		Applying this property first to $\Phi$ and then to $h$
		gives
		\begin{equation}
			\label{eq:level_set_arc}
			\gamma_\epsilon(p,z(p))
			+A_\epsilon(p,z(p))\bar K'(p)=0
		\end{equation}
		for a.e.\ $p\in J\cap\{\Phi=0\}$.
		
		\medskip
		\noindent\textit{Part~(i).}
		
		Under the first gradient condition, $h$ is nondecreasing.
		Therefore $\Phi'$ changes sign at most once from
		negative to positive, allowing zero intervals.
		The sublevel set $\{\Phi\le0\}\cap J$ is an interval.
		
		On the strict sign regions, the derivative of retention
		is given by Theorem~\ref{lem:vi}.
		On $\{\Phi=0\}$, equation~\eqref{eq:level_set_arc},
		together with $\gamma_\epsilon\ge0$,
		$A_\epsilon>0$ and $\bar K'\ge0$, forces
		$\bar K'=0$ a.e.
		
		If $\sup J=1$ and $\Phi$ were positive at a rank
		following a nonpositive value, the monotonicity of $h$
		would force $\Phi$ to remain positive and nondecreasing
		up to the terminal rank, contradicting $\Phi(1)=0$. Taking $(a,b)$ to be the interior of $\{p\in J:\Phi(p)\le0\}$
		when nonempty---and setting $a=b=\overline p$ otherwise---gives
		$\bar K'=0$ a.e.\ on $(a,b)$ and $\bar K'=q$ a.e.\ on
		$J\setminus(a,b)$ (with $b=1$ whenever $\overline p=1$), because
		the boundary of an interval in $\mathbb R$ has measure zero.
		
		\medskip
		\noindent\textit{Part~(ii).}
		
		Since $\bar K'\le q$, the second gradient condition gives
		\[
		(\log h)'\le\gamma_\epsilon+qA_\epsilon\le0.
		\]
		Thus $h$ is nonincreasing and $\Phi$ is quasi-concave.
		On $\{\Phi=0\}$, \eqref{eq:level_set_arc} forces
		$\bar K'=q$ a.e.
		The remaining assertions follow by reversing the
		inequalities in part~(i).
		
		\medskip
		\noindent\textit{Part~(iii).}
		
		Solving \eqref{eq:level_set_arc} for $\bar K'$
		and using
		\[
		(I_\epsilon)'(Q_X(p))=1-\frac{\bar K'(p)}{q(p)}
		\]
		gives \eqref{eq:arc}.
		The strict bounds on $\gamma_\epsilon$ follow whenever
		$0<\bar K'<q$.
		
	\end{proof}

		\subsection{Proof of Theorem~\ref{thm:full}}
	\label{app:thm:full}
	
	\begin{proof}
		
		For $p\in[m_0,1)$, define
		\[
		z_p=u'(\varpi-\bar\pi+Q_v(1-p)).
		\]
		Under $C^-$, $Z\ge z_p$ on $\{U>p\}$
		and $Z\le z_p$ on $\{U<p\}$.
		Thus
		\[
		(Z-z_p)\1_{\{U>p\}}=(Z-z_p)^+
		\qquad\text{a.s.\ under }C^-.
		\]
		For every other coupling,
		$(Z-z_p)\1_{\{U>p\}}\le(Z-z_p)^+$.
		Since $Z$ has the same marginal under both laws,
		\[
		\E_{C_0}[Z\1_{\{U>p\}}]
		\le
		\E_{C^-}[Z\1_{\{U>p\}}],
		\]
		proving $s_1(p)\ge s_0(p)$.
		
		At $K\equiv0$,
		$\lambda=(1+\theta)\E[Z]$ independently of $\epsilon$,
		while
		\[
		\int_p^1m(t)\dt
		=
		\E[Z]s_\epsilon(p).
		\]
		Consequently,
		\[
		\Phi(p)=\E[Z][c(p)-s_\epsilon(p)].
		\]
		Since $q>0$ on $(m_0,1)$, the switching rule
		characterises full insurance by $\Phi\le0$
		on $[m_0,1)$, using continuity.
		This proves \eqref{eq:full_test}.
		
		The endpoint ordering and affinity in $\epsilon$
		give the attainability dichotomy.
		Solving the remaining linear inequalities in
		$\epsilon$ gives \eqref{eq:full_radius}.
		
		Finally, suppose first that $m/W'$ is nondecreasing a.e.\ on
		$(m_0,1)$ at $\bar K\equiv0$. If $p_\theta>m_0$, then
		$c(m_0)>1\ge s_\epsilon(m_0)$, so \eqref{eq:full_test} already
		fails at $p=m_0$; if $p_\theta=m_0$, the rectangle-integration
		argument in the proof of Proposition~\ref{prop:fair}(i) shows
		that $\ell(p)=\E[Z]s_\epsilon(p)/\g(1-p)$ is nondecreasing on
		$[m_0,1)$, so $\ell(p)\ge\lambda=(1+\theta)\E[Z]$ on $[m_0,1)$
		holds if and only if $s_\epsilon(m_0)\ge c(m_0)$. Suppose
		instead that $Y$ is stochastically decreasing in $U$ under
		$C_0$ and $H_{\g}(s)=\g(s)/s$ is nondecreasing on
		$(0,s_\theta]$. Again $p_\theta>m_0$ makes \eqref{eq:full_test}
		fail at $m_0$, whereas for $p_\theta=m_0$, $m$ is nondecreasing
		a.e.\ on $(m_0,1)$, so its upper average
		$\bar m(p)=(1-p)^{-1}\int_p^1 m(t)\dt$ is nondecreasing and
		$H_{\g}(1-p)$ is nonincreasing on $[m_0,1)$; thus
		$\ell(p)=\bar m(p)/H_{\g}(1-p)$ is nondecreasing on $[m_0,1)$,
		again reducing \eqref{eq:full_test} to $p=m_0$.
		
	\end{proof}

		\subsection{Proof of Theorem~\ref{thm:tail_width}}
	\label{app:tail_width}

		\begin{proof}
			
			Let $\overline A$ be a finite upper bound on absolute
			risk aversion over the relevant wealth range.
			For any two wealth arguments in this range,
			\begin{equation}
				\label{eq:log_mu_stability}
				e^{-\overline A|z_1-z_2|}
				\le\frac{u'(z_1)}{u'(z_2)}
				\le e^{\overline A|z_1-z_2|}.
			\end{equation}
			
			Under reference independence, the conditional marginal
			utility at $\epsilon=0$ is bounded uniformly over
			loss ranks by Assumption~\ref{ass:gint}.
			Hence
			\[
			\Phi_0^{K_0}(1-s)
			=
			\lambda_0\g(s)+O(s)
			\sim\lambda_0\g(s),
			\]
			since $s/\g(s)\to0$.
			Thus the reference contract has a terminal payout cap.
			
			For every $\epsilon>0$,
			\eqref{eq:log_mu_stability} gives
			\[
			\frac1{\g(s)}
			\int_0^s\mathfrak m_\epsilon(1-v,0)\dd v
			\ge
			\epsilon e^{-\overline A\bar t}
			\frac{\mathcal H_0(s)}{\g(s)}
			\longrightarrow\infty.
			\]
			By Proposition~\ref{prop:tail_race}(ii),
			$s_\epsilon>0$.
			
		Lemma~\ref{thm:exist_unique_K} implies
			$K_\epsilon\to K_0$ uniformly.
			If $s_\epsilon$ did not converge to zero, a
			subsequence of optimal retentions would be constant
			on a common terminal interval of positive length.
			The limit would also be constant there, contradicting
			the terminal cap of the reference indemnity.
			
			For sufficiently small $\epsilon>0$,
			$0<s_\epsilon<1-m_0$.
			The maximality of $s_\epsilon$ and the switching rule
			imply
			\[
			\Phi_\epsilon^{K_\epsilon}(1-s_\epsilon)=0.
			\]
			Indeed, the switching function is nonpositive on
			the terminal constant-retention interval, whereas
			every left neighbourhood of its lower endpoint
			contains ranks with positive marginal retention.
			
		Set $z_\epsilon:=\varpi-T_{K_\epsilon}(1)$ and $\lambda_\epsilon:=(1+\theta)\int_0^1\mathfrak m_\epsilon(p,T_{K_\epsilon}(p))\ddp$, and write $\Phi_t^K$ for the switching function \eqref{eq:Phi} of $K$ under $C_t^*$.
			Because retention is constant on the terminal interval,
			the boundary condition becomes
			\begin{align*}
				\lambda_\epsilon\g(s_\epsilon)
				={}&(1-\epsilon)s_\epsilon
				\E[u'(z_\epsilon+Y)]\\
				&+\epsilon\int_0^{s_\epsilon}
				u'(z_\epsilon+Q_v(v))\dd v.
			\end{align*}
			
			Uniform convergence and dominated convergence yield
			\[
			z_\epsilon\to z_0,
			\qquad
			\lambda_\epsilon\to\lambda_0.
			\]
			By \eqref{eq:log_mu_stability},
			\[
			\frac{
				\int_0^{s_\epsilon}
				u'(z_\epsilon+Q_v(v))\dd v
			}{
				\mathcal H_0(s_\epsilon)
			}
			\longrightarrow1.
			\]
			Dividing the boundary condition by $\g(s_\epsilon)$
			and using $s_\epsilon/\g(s_\epsilon)\to0$ proves
			\eqref{eq:tail_width_balance}.
			
			Substitution of the power asymptotics yields
			\eqref{eq:tail_probability_rate}.
			Composition with $L$ gives \eqref{eq:tail_dollar_rate}.
			
		\end{proof}

\subsection{Proof of \eqref{eq:bounded_quad_bound}}
\label{app:tail_welfare}

\begin{proof}[Proof of \eqref{eq:bounded_quad_bound}]
	Put $\delta_\epsilon:=T_{K_\epsilon}-T_{K_0}$. Since
	$-u''\ge\mu$ on $[\underline w,\overline w]$, applying
	$u(w_2)-u(w_1)\le u'(w_1)(w_2-w_1)-\frac\mu2(w_2-w_1)^2$ with
	$w_1=\varpi+Y-T_{K_\epsilon}(U)$ and $w_2=\varpi+Y-T_{K_0}(U)$
	(so $w_2-w_1=\delta_\epsilon(U)$) and taking $\E_{C_0}[\cdot]$
	yields
	\[
	\mathcal R_{C_0}(K_\epsilon)
	\le\int_0^1\mathfrak m_0\bigl(p,T_{K_\epsilon}(p)\bigr)
	\delta_\epsilon(p)\ddp-\frac\mu2\|\delta_\epsilon\|_2^2.
	\]
	By Theorem~\ref{lem:vi} applied to $K_\epsilon$ under
	$C_\epsilon^*$, the first variation towards $K_0$ satisfies
	$\int_0^1\mathfrak m_\epsilon(p,T_{K_\epsilon}(p))
	\delta_\epsilon(p)\ddp\le0$. Subtracting this nonpositive
	integral, noting
	$|\mathfrak m_0-\mathfrak m_\epsilon|
	=\epsilon|\mathfrak m_0-\mathfrak m_1|
	\le\epsilon[u'(\underline w)-u'(\overline w)]$, and applying
	Cauchy--Schwarz gives
	\[
	\mathcal R_{C_0}(K_\epsilon)
	\le\epsilon\bigl[u'(\underline w)-u'(\overline w)\bigr]
	\|\delta_\epsilon\|_2-\frac\mu2\|\delta_\epsilon\|_2^2
	\le\frac{[u'(\underline w)-u'(\overline w)]^2}{2\mu}\epsilon^2.
	\]
	By the mean value theorem for $u^{-1}$,
	$\mathcal P_\epsilon(C_0)=\mathcal R_{C_0}(K_\epsilon)/u'(\xi)
	\le\mathcal R_{C_0}(K_\epsilon)/u'(\overline w)$, proving
	\eqref{eq:bounded_quad_bound}.
\end{proof}

\subsection{Proof of  	Theorem~\ref{thm:tail_welfare}}
\label{app:tail_welfareb}
\begin{proof}[Proof of Theorem~\ref{thm:tail_welfare}]
	Write $R(\epsilon):=\mathcal R_{C_0}(K_\epsilon)$,
	$\delta_\epsilon:=T_{K_\epsilon}-T_{K_0}$, and denote by
	$\Phi_0^{K_0}(p):=\lambda_0\g(1-p)
	-\int_p^1\mathfrak m_0(t,T_{K_0}(t))\dt$ the switching function
	\eqref{eq:Phi} of $K_0$ under $C_0$. Because $u'$ is convex,
	$u''$ is nondecreasing, and all terminal wealth levels are
	bounded above by $\varpi+Q_v(1)$; hence
	\[
	-u''(w)\ge-u''\bigl(\varpi+Q_v(1)\bigr)=:\mu_0>0
	\]
	throughout the relevant wealth range.
	
	\medskip
	Strong concavity of $u$ and integration by parts yield
	\begin{equation}
		\label{eq:tail_strong_lower}
		R(\epsilon)
		\ge\int_0^1\Phi_0^{K_0}(p)
		\bigl[K_0'(p)-K_\epsilon'(p)\bigr]\ddp
		+\frac{\mu_0}2\|\delta_\epsilon\|_2^2.
	\end{equation}
	The integrand in the first term is nonnegative a.e.\ by the
	switching rule \eqref{eq:Kbar_cases}. For all sufficiently
	small $\epsilon>0$, the reference contract is capped throughout
	the terminal interval of probability width $s_\epsilon$, whereas
	$K_\epsilon$ is constant there; thus
	\[
	R(\epsilon)
	\ge\int_0^{s_\epsilon}\Phi_0^{K_0}(1-s)\,\dd L(s).
	\]
	Under reference independence,
	$\Phi_0^{K_0}(1-s)\sim\lambda_0 c_w s^\beta$. For every $a>0$,
	integration by parts and the power asymptotics of $L$ give
	\begin{equation}
		\label{eq:tail_stieltjes_power}
		\int_0^s v^a\,\dd L(v)
		=s^a L(s)-a\int_0^s v^{a-1}L(v)\dd v
		\sim\frac{\gamma c_X}{a+\gamma}s^{a+\gamma}.
	\end{equation}
	Since $s_\epsilon\sim b_\epsilon$ by
	Theorem~\ref{thm:tail_width}, we obtain
	\eqref{eq:tail_regret_lower}.
	
	\medskip
	
	Define $V_{\mathrm r}(t):=F(K_t,C_t^*)$,
	$\Delta(K):=F(K,C_0)-F(K,C^-)$, and
	$J(\epsilon):=V_{\mathrm r}(\epsilon)-F(K_0,C_\epsilon^*)$.
	Optimality for $0\le t_1<t_2\le1$ gives
	$-\Delta(K_{t_1})\le[V_{\mathrm r}(t_2)-V_{\mathrm r}(t_1)]
	/(t_2-t_1)\le-\Delta(K_{t_2})$; uniform continuity of
	$t\mapsto K_t$ (Lemma~\ref{thm:exist_unique_K}) yields
	$V_{\mathrm r}'(\epsilon)=-\Delta(K_\epsilon)$, so $J$ is
	convex and continuously differentiable on $[0,1]$ with
	$J(0)=J'(0)=0$ and
	$J'(\epsilon)=\Delta(K_0)-\Delta(K_\epsilon)$. Consequently,
	\begin{equation}
		\label{eq:regret_gain_envelope}
		R(\epsilon)
		=F(K_0,C_0)-F(K_\epsilon,C_0)
		=\epsilon J'(\epsilon)-J(\epsilon).
	\end{equation}
	
	Let $m_-(p):=\mathfrak m_1(p,T_{K_0}(p))$. Concavity under the
	adverse law implies
	\[
	J(\epsilon)
	\le-(1-\epsilon)R(\epsilon)
	-\epsilon\int_0^1 m_-(p)\delta_\epsilon(p)\ddp.
	\]
	Choose $s_0>0$ sufficiently small that $K_0'=q$ a.e.\ and
	$\Phi_0^{K_0}>0$ on $(1-s_0,1)$, with $\Phi_0^{K_0}(1-s_0)>0$.
	There exists $p_\epsilon\in[1-s_0,1-s_0/2]$ such that
	$|\delta_\epsilon(p_\epsilon)|\le\sqrt{2/s_0}\,\|\delta_\epsilon\|_2$.
	For $p\ge p_\epsilon$,
	\[
	\delta_\epsilon(p)
	=\delta_\epsilon(p_\epsilon)
	-\int_{p_\epsilon}^p\bigl[q(v)-K_\epsilon'(v)\bigr]\dd v.
	\]
	The kernel $m_-$ is bounded on $[0,1-s_0/2]$ and integrable on
	$[0,1]$. Fubini's theorem and the preceding identity yield, for
	a constant $C$ independent of $\epsilon$,
	\[
	-\int_0^1 m_-(p)\delta_\epsilon(p)\ddp
	\le C\|\delta_\epsilon\|_2
	+\int_{p_\epsilon}^1\mathcal H_0(1-v)
	\bigl[q(v)-K_\epsilon'(v)\bigr]\dd v,
	\]
	where we used $T_{K_0}(p)\le T_{K_0}(1)$, which implies
	$\int_v^1 m_-(p)\ddp\le\mathcal H_0(1-v)$. Combining this
	estimate with \eqref{eq:tail_strong_lower}, retaining the first
	variation on $[p_\epsilon,1]$, completing the square in
	$\|\delta_\epsilon\|_2$, and using $0\le q-K_\epsilon'\le q$
	gives
	\begin{equation}
		\label{eq:gain_upper_tail}
		J(\epsilon)
		\le C_1\epsilon^2
		+\int_0^{s_0}
		\Bigl[\epsilon\mathcal H_0(s)
		-(1-\epsilon)\Phi_0^{K_0}(1-s)\Bigr]^+\dd L(s)
	\end{equation}
	for sufficiently small $\epsilon>0$.
	
	Denote the integral in \eqref{eq:gain_upper_tail} by
	$B_\epsilon$. Fix any $\delta\in(0,1)$. For all sufficiently
	small $s$, $\mathcal H_0(s)$ lies between
	$(1-\delta)c_Ys^\alpha$ and $(1+\delta)c_Ys^\alpha$, while
	$\Phi_0^{K_0}(1-s)$ lies between
	$(1-\delta)\lambda_0 c_w s^\beta$ and
	$(1+\delta)\lambda_0 c_w s^\beta$. The positive parts of the
	corresponding differences of powers bound the integrand from
	below and above, with positive regions having endpoints
	asymptotic to constant multiples of $b_\epsilon$, while the
	remaining compact interval contributes zero for all small
	$\epsilon$. Applying \eqref{eq:tail_stieltjes_power} to the
	bounding integrals and letting $\delta\downarrow0$ gives
	\begin{equation}
		\label{eq:gain_integral_asymptotic}
		B_\epsilon
		\sim\gamma c_X\lambda_0 c_w b_\epsilon^{\beta+\gamma}
		\left(\frac1{\alpha+\gamma}-\frac1{\beta+\gamma}\right)
		=\frac{A_\epsilon^{\mathrm{tail}}}{r_*-1}.
	\end{equation}
	
	\medskip
	Suppose first that $1<r_*<2$. Then
	$\epsilon^2=o(A_\epsilon^{\mathrm{tail}})$, so
	\eqref{eq:gain_upper_tail} and
	\eqref{eq:gain_integral_asymptotic} give
	\[
	\limsup_{\epsilon\downarrow0}
	\frac{J(\epsilon)}{A_\epsilon^{\mathrm{tail}}}
	\le\frac1{r_*-1}.
	\]
	On the other hand, \eqref{eq:regret_gain_envelope} gives
	$(J(\epsilon)/\epsilon)'=R(\epsilon)/\epsilon^2$; since
	$J'(0)=0$, integrating \eqref{eq:tail_regret_lower} yields
	\[
	\liminf_{\epsilon\downarrow0}
	\frac{J(\epsilon)}{A_\epsilon^{\mathrm{tail}}}
	\ge\frac1{r_*-1},
	\]
	and hence $J(\epsilon)\sim A_\epsilon^{\mathrm{tail}}/(r_*-1)$.
	By convexity of $J$, for any fixed $h\in(0,1)$,
	\[
	\frac{J(\epsilon)-J((1-h)\epsilon)}h
	\le\epsilon J'(\epsilon)
	\le\frac{J((1+h)\epsilon)-J(\epsilon)}h;
	\]
	dividing by $J(\epsilon)$, letting $\epsilon\downarrow0$, and
	then letting $h\downarrow0$ gives
	$\epsilon J'(\epsilon)\sim r_* J(\epsilon)$, and therefore
	$R(\epsilon)=\epsilon J'(\epsilon)-J(\epsilon)
	\sim A_\epsilon^{\mathrm{tail}}$. Since $K_\epsilon\to K_0$
	uniformly (Lemma~\ref{thm:exist_unique_K}), the mean value
	theorem for $u^{-1}$ proves \eqref{eq:tail_regret_exact}.
	
	Finally, if $r_*\ge2$, then \eqref{eq:gain_upper_tail} and
	\eqref{eq:gain_integral_asymptotic} imply
	$J(\epsilon)=O(\epsilon^2)$. Convexity yields
	\[
	0\le R(\epsilon)=\epsilon J'(\epsilon)-J(\epsilon)
	\le J(2\epsilon)-2J(\epsilon)=O(\epsilon^2),
	\]
	and the mean value theorem gives
	$\mathcal P_\epsilon(C_0)=O(\epsilon^2)$. At $r_*=2$, the previous argument
	supplies the matching quadratic lower bound.
\end{proof}

	\subsection{Proof of Theorem~\ref{prop:general_falling}}
	\label{app:general_falling}

		\begin{proof}
			
			We first prove part~(i).
			Fix $f\in(e,1]$ and write
			\[
			K:=K_e,\qquad L:=K_f,
			\qquad \beta:=\pi(L)-\pi(K).
			\]
			Suppose $K\ne L$ and, towards a contradiction,
			$\beta\ge0$.
			
			Define
			\[
			d(p):=T_L(p)-T_K(p)=\beta+L(p)-K(p),
			\]
			and
			\[
			A:=\{p\in(0,1):d(p)<0\},
			\qquad
			B:=\{p\in(0,1):d(p)>0\}.
			\]
			
			Both $A$ and $B$ have positive measure.
			Indeed, $d\ge0$ everywhere would imply that $K$
			dominates $L$ in terminal wealth under every coupling,
			with strict dominance on a set of positive probability.
			This contradicts optimality of $L$ at $f$.
			The case $d\le0$ contradicts optimality of $K$ at $e$.
			We use here the injectivity of $K\mapsto T_K$.
			
			By \eqref{eq:common_retention},
			$d=\beta\ge0$ on $[0,p_\theta]$.
			Consequently,
			\begin{equation}
				\label{eq:mass_A}
				0<\alpha_A:=\int_A\rho(p)\ddp
				\le\int_{p_\theta}^1\rho(p)\ddp\le1.
			\end{equation}
			
			\medskip

			Let $(s,t)$ be a connected component of $A$.
			We have $d(s)=0$ and $d(t)=0$ whenever $t<1$.
			Since $d<0$ immediately to the right of $s$,
			every sufficiently small right neighbourhood of $s$
			contains a set of positive measure on which
			$K'>L'$.
			Hence
			\[
			s\in\mathcal A_K\cap\mathcal B_L.
			\]
			Similarly, if $t<1$,
			\[
			t\in\mathcal B_K\cap\mathcal A_L.
			\]
			
			The switching rule and continuity imply
			\[
			\Phi_e^K(s)\ge0,\qquad
			\Phi_f^L(s)\le0,
			\]
			and
			\[
			\Phi_e^K(t)\le0,\qquad
			\Phi_f^L(t)\ge0,
			\]
			where the latter inequalities also hold when $t=1$.
			
			By assumption, $\Phi_1^K(s)\ge\Phi_1^K(t)$.
			Since
			\[
			\Phi_f^K
			=
			\frac{1-f}{1-e}\Phi_e^K+
			\frac{f-e}{1-e}\Phi_1^K,
			\]
			we obtain
			\[
			\Phi_f^K(t)-\Phi_f^K(s)
			\le0
			\le\Phi_f^L(t)-\Phi_f^L(s).
			\]
			Integrating the derivatives of the switching functions
			and summing over the countably many components of $A$
			gives
			\begin{equation}
				\label{eq:interval_contradiction}
				\int_A
				\left[
				m_f^K(p)-m_f^L(p)
				-\rho(p)(D_f^K-D_f^L)
				\right]\ddp\le0.
			\end{equation}
			
			\medskip
			Put
			\[
			a(p):=m_f^K(p)-m_f^L(p).
			\]
			Strict monotonicity of $\mathfrak m_f(p,\cdot)$ gives
			\[
			a>0\text{ a.e.\ on }A,\qquad
			a<0\text{ a.e.\ on }B,
			\]
			and $a=0$ a.e.\ elsewhere.
			Therefore
			\[
			D_f^K-D_f^L
			=
			\int_Aa(p)\ddp+\int_Ba(p)\ddp.
			\]
			The left-hand side of
			\eqref{eq:interval_contradiction} equals
			\[
			(1-\alpha_A)\int_Aa(p)\ddp
			-\alpha_A\int_Ba(p)\ddp.
			\]
			This expression is strictly positive by
			\eqref{eq:mass_A}, a contradiction.
			
			Thus $K_f\ne K_e$ implies $\pi_f<\pi_e$.
			
			\medskip
			Suppose instead that \eqref{eq:interval_increase}
			holds and $\beta\le0$ with $K\ne L$.
			Then $B\subseteq(p_\theta,1)$ and
			\[
			0<\alpha_B:=\int_B\rho(p)\ddp\le1.
			\]
			On each component $(s,t)$ of $B$, the preceding
			support argument gives
			\[
			s\in\mathcal B_K\cap\mathcal A_L,
			\qquad
			t\in\mathcal A_K\cap\mathcal B_L
			\quad\text{if }t<1.
			\]
			Reversing the switching inequalities yields
			\[
			\int_B[a(p)-\rho(p)(D_f^K-D_f^L)]\ddp\ge0.
			\]
			The left-hand side equals
			\[
			(1-\alpha_B)\int_Ba(p)\ddp
			-\alpha_B\int_Aa(p)\ddp<0,
			\]
			again a contradiction.
			
		\end{proof}

	\subsection{Proof of Proposition~\ref{prop:global_Y_reallocation}}
	\label{app:global_Y_reallocation}

		\begin{proof}
			
			For $j\in\{e,f\}$, define
			\[
			D_j:=\int_0^1\mathfrak m_j(p,T_j(p))\ddp,
			\qquad
			g_j(p):=\frac{\mathfrak m_j(p,T_j(p))}{D_j},
			\]
			and
			\[
			G_j(p):=\int_0^pg_j(t)\dt.
			\]
			Put
			\[
			d(p):=T_f(p)-T_e(p),
			\qquad
			H(p):=G_f(p)-G_e(p).
			\]
			
			\medskip

			The normalised switching functions satisfy
			\[
			\frac{\Phi_j(p)}{D_j}
			=c(p)-1+G_j(p).
			\]
			Therefore
			\[
			\frac{\Phi_f(p)}{D_f}
			-\frac{\Phi_e(p)}{D_e}
			=H(p).
			\]
			The switching rule gives
			\begin{equation}
				\label{eq:crossing_motion}
				\begin{aligned}
					H(p)>0&\Longrightarrow d'(p)\ge0,\\
					H(p)<0&\Longrightarrow d'(p)\le0
				\end{aligned}
				\qquad\text{for a.e.\ }p\in(0,1).
			\end{equation}
			Also, $H(0)=H(1)=0$.
			
			\medskip
			
			Fix $h\in[-\pi_e,\bar\pi-\pi_e]$ and put
			$\kappa_{ef}=D_f/D_e$.
			
			Let $(a,b)$ be a connected component of $\{d<h\}$
			in $(0,1)$.
			We claim that
			\[
			H(a)\le0,\qquad H(b)\ge0.
			\]
			For instance, if $a>0$ and $H(a)>0$,
			continuity of $H$ and \eqref{eq:crossing_motion}
			would make $d$ nondecreasing immediately to the right
			of $a$, contradicting $d(a)=h$ and $d<h$ on $(a,b)$.
			The argument at $b$ is analogous, and endpoint cases
			follow from $H(0)=H(1)=0$.
			
			Consequently,
			\[
			\int_a^b[g_f(p)-g_e(p)]\ddp
			=H(b)-H(a)\ge0.
			\]
			On this component $T_f<T_e+h$, so
			\[
			\frac{g_f(p)}{g_e(p)}
			<
			\frac{R_h(p)}{\kappa_{ef}}
			\qquad\text{a.e.\ on }(a,b).
			\]
			It follows that $R_h>\kappa_{ef}$ on a subset of
			$(a,b)$ of positive measure.
			
			Reversing the inequalities shows that every connected
			component of $\{d>h\}$ contains a subset of positive
			measure on which $R_h<\kappa_{ef}$.
			
			If a component of $\{d<h\}$ preceded a component of
			$\{d>h\}$, these two conclusions would contradict the
			assumed monotonicity of $R_h$.
			Continuity of $d$ proves the level-crossing assertion,
			including at the endpoints.
			
			\medskip
			
			For $h=\beta$,
			\[
			d(p)-\beta
			=K_f(p)-K_e(p)
			=I_e(Q_X(p))-I_f(Q_X(p)).
			\]
			Since $d=\beta$ on $[0,m_0]$, all strict components
			are contained in $(m_0,1)$ up to their endpoints.
			The preceding argument thus requires monotonicity of
			$R_\beta$ only on $(m_0,1)$.
			This yields \eqref{eq:Y_single_crossing}.
			
			For $h=0$, suppose that $\beta<0$.
			Then $d(0)=\beta<0$, so the absence of upward
			crossings forces $d\le0$ everywhere.
			The contract $K_f$ would therefore dominate $K_e$
			in terminal wealth under every coupling, with strict
			dominance on a set of positive probability, contradicting
			the optimality of $K_e$.
			
			Hence $\beta\ge0$, and
			\eqref{eq:net_outflow_identity} yields
			\eqref{eq:net_single_crossing}.
			If the two contracts differ, neither can dominate the
			other in terminal wealth under every coupling.
			Thus both signs of $d$ occur on sets of positive
			probability.
			
			\medskip
			Suppose $p_\theta>0$, $K_e\ne K_f$ and $\beta=0$.
			By \eqref{eq:common_retention},
			$d=0$ on $[0,p_\theta]$.
			Define
			\[
			a_*:=\inf\{p\in(0,1):d(p)>0\}\ge p_\theta>0.
			\]
			Since $d$ takes both signs, some component of
			$\{d>0\}$ contains a set of positive measure on
			which $R_0<\kappa_{ef}$.
			Monotonicity implies $R_0<\kappa_{ef}$ a.e.\
			on $(0,a_*)$.
			
			Since $d\le0$ on this interval, we obtain
			$g_f<g_e$ a.e.\ there.
			Hence $H(a_*)<0$.
			By continuity and \eqref{eq:crossing_motion},
			$d$ is nonincreasing in a neighbourhood of $a_*$,
			contradicting its definition.
			Thus $\beta>0$.
			
			\medskip
			Assume the hypothesis of part~(iii).
			By part~(ii), $\beta\ge0$.
			If $\pi_f=\bar\pi$, then $K_f=0$ and the claim
			is immediate.
			
			Otherwise choose any
			$\beta<h\le\bar\pi-\pi_e$.
			Since $d(0)=\beta<h$, the level-crossing property
			implies $d(p)\le h$ for all $p$.
			Letting $h\downarrow\beta$ gives
			\[
			K_f(p)-K_e(p)=d(p)-\beta\le0.
			\]
			This proves \eqref{eq:pointwise_indemnity}.
			Strict expenditure ordering follows from
			\eqref{eq:premiumK} and positivity of $W'$.
			
		\end{proof}

	\subsection{Proof of Corollary~\ref{cor:general_independence}}
	\label{app:general_independence}
	
	\begin{proof}
		Define $r_{C_0}(p,k):=u'(\varpi-k+y(p))/\mathfrak m_{C_0}(p,k)>0$
		on $(0,1)\times[0,\bar t]$. Intersecting the full-measure
		validity sets of \eqref{eq:primitive_test} over
		$k\in([0,\bar t]\cap\mathbb Q)\cup\{0,\bar t\}$ with the
		full-measure differentiability set of $y$ gives a single
		full-measure set $E\subseteq(0,1)$ on which
		\eqref{eq:primitive_test} holds for all $k\in[0,\bar t]$ by
		continuity in $k$. For any $K\in\mathfrak R$ and
		$b\in[0,\bar\pi]$, put $k(p):=b+K(p)\in[0,\bar t]$; then
		$p\mapsto\log r_{C_0}(p,k(p))$ is locally absolutely continuous
		on $(0,1)$, and at a.e.\ $p\in E$,
		\begin{align*}
			\frac{\dd}{\dd p}\log r_{C_0}\bigl(p,k(p)\bigr)
			={}&-A_u\bigl(\varpi-k(p)+y(p)\bigr)y'(p)
			-\frac{\partial_p\mathfrak m_{C_0}(p,k(p))}
			{\mathfrak m_{C_0}(p,k(p))}\\
			&+K'(p)\Bigl[A_u\bigl(\varpi-k(p)+y(p)\bigr)
			-A_{C_0}\bigl(p,k(p)\bigr)\Bigr]\ge0
		\end{align*}
		by \eqref{eq:primitive_test} and $0\le K'\le q$. Hence
		$p\mapsto r_{C_0}(p,k(p))$ is nondecreasing on $(0,1)$.
		
		\medskip
		\noindent\textit{Part~(i).}
		Setting $b=\pi_e$ and $K=K_e$ makes
		$R_0(p)=[1-f+f\,r_{C_0}(p,T_e(p))]/[1-e+e\,r_{C_0}(p,T_e(p))]$
		increasing in $r_{C_0}$ and hence nondecreasing on $(0,1)$;
		Proposition~\ref{prop:global_Y_reallocation}(ii) gives
		part~(i).
		
		\medskip
		\noindent\textit{Part~(ii).}
		Fix $e=0$, $f=\epsilon\in(0,1]$, and $h\in[0,\bar\pi-\pi_0]$,
		and factor
		\[
		R_h(p)
		=\Bigl[1-\epsilon+\epsilon\,r_{C_0}\bigl(p,T_0(p)+h\bigr)\Bigr]
		\cdot\frac{\mathfrak m_{C_0}(p,T_0(p)+h)}
		{\mathfrak m_{C_0}(p,T_0(p))}.
		\]
		The first factor is positive and nondecreasing on $(0,1)$ by
		the preceding argument applied to $b=\pi_0+h$ and $K=K_0$. For
		the second factor,
		$\log[\mathfrak m_{C_0}(p,T_0(p)+h)/\mathfrak m_{C_0}(p,T_0(p))]
		=\int_{T_0(p)}^{T_0(p)+h}A_{C_0}(p,s)\ds$. For each fixed $p$,
		DARA makes $s\mapsto u'(\varpi+y-s)$ log-convex for all $y$, so
		H\"older's inequality makes $s\mapsto\mathfrak m_{C_0}(p,s)$
		log-convex and $s\mapsto A_{C_0}(p,s)$ nondecreasing. For each
		fixed $s\in[0,\bar t]$ and $0<p_1<p_2<1$, let
		$\sigma:=\nu_{C_0}(p_1,\cdot)+\nu_{C_0}(p_2,\cdot)$ with
		densities $g_i:=\dd\nu_{C_0}(p_i,\cdot)/\dd\sigma$, and define
		$\tilde g_i(y):=\mathfrak m_{C_0}(p_i,s)^{-1}u'(\varpi+y-s)g_i(y)$.
		Setting $a(y):=A_u(\varpi+y-s)$, symmetrisation yields
		\[
		A_{C_0}(p_2,s)-A_{C_0}(p_1,s)
		=\iint_{y_1<y_2}\bigl[a(y_1)-a(y_2)\bigr]
		\bigl[\tilde g_2(y_1)\tilde g_1(y_2)
		-\tilde g_2(y_2)\tilde g_1(y_1)\bigr]
		\dd\sigma(y_1)\dd\sigma(y_2)\ge0,
		\]
		since $a(y_1)\ge a(y_2)$ by DARA and multiplying by
		$u'(\varpi+y_1-s)u'(\varpi+y_2-s)>0$ preserves the MLR
		inequality. Combining both monotonicities with
		$T_0(p_1)\le T_0(p_2)$ shows that the second factor is also
		nondecreasing on $(0,1)$. Hence $R_h$ is nondecreasing for
		every $h\in[0,\bar\pi-\pi_0]$, and
		Proposition~\ref{prop:global_Y_reallocation}(iii) proves
		\eqref{eq:dara_indemnity_order}.
	\end{proof}
	
	\subsection{Proof of Theorem~\ref{thm:smooth_reversal} and
		verification of Example~\ref{ex:smooth_dara_reversal}}
	\label{app:smooth_reversal}
	
\begin{proof}[Proof of Theorem~\ref{thm:smooth_reversal}]
	Let $\tilde V:=1-V\sim\mathrm{Unif}(0,1)$, so that
	$Y=Q_v(1-\tilde V)$ and the adverse coupling $C^-$ corresponds
	to the comonotonic pairing $\tilde V=U$. Put
	$\ell(u):=-Q_v(1-u)$ for $u\in[0,1]$, which is continuous and
	nondecreasing. Every copula density $f(p,\tilde v)$ for
	$(U,\tilde V)$ corresponds bijectively to the copula density
	$c(p,v):=f(p,1-v)$ for $(U,V)$, preserving positivity,
	smoothness, and $C^0$/$C^1$ norms; moreover, $\tilde V$ is
	stochastically increasing in $U$ if and only if $Y$ is
	stochastically decreasing in $U$. Write
	$w_-:=\varpi+Q_v(0)-\bar t$ and $w_+:=\varpi+Q_v(1)$, so that
	all terminal wealth arguments below lie in $[w_-,w_+]$ and
	$K_\phi:=u'(w_-)<\infty$ bounds $u'$ on $[w_-,w_+]$.
	
	We first verify \eqref{eq:strict_gross_gain} for every strictly
	positive continuous copula density $c\in C([0,1]^2)$ for
	$(U,V)$. Setting $\delta:=\frac12\min_{[0,1]^2}c\in(0,1/2]$,
	the function $\tilde c:=(c-\delta)/(1-\delta)$ is a valid copula
	density satisfying $C_c=\delta\Pi+(1-\delta)C_{\tilde c}$. For
	any $K\in\mathfrak R$ and $p\in(0,1)$,
	Proposition~\ref{prop:two_marginal_effects} yields
	$H_1^K(p)\ge H_{C_{\tilde c}}^K(p)$ and hence
	\[
	H_1^K(p)-H_{C_c}^K(p)
	\ge\delta\bigl[H_1^K(p)-H_\Pi^K(p)\bigr].
	\]
	Put $h_K(z):=u'(\varpi-\pi(K)-z)$, which is strictly increasing
	and strictly convex, and let $U_1,U_2\sim\mathrm{Unif}(0,1)$ be
	independent. Writing $G(u,l):=\1_{\{u>p\}}h_K(K(u)+l)$ and
	symmetrising in $(U_1,U_2)$ gives
	\[
	H_1^K(p)-H_\Pi^K(p)
	=\frac12\E\bigl[
	G(U_1,\ell(U_1))+G(U_2,\ell(U_2))
	-G(U_1,\ell(U_2))-G(U_2,\ell(U_1))
	\bigr].
	\]
	By supermodularity of $G$
	(Proposition~\ref{prop:two_marginal_effects}), the integrand is
	nonnegative everywhere, and on $\{U_1\le p<U_2\}$ it reduces to
	$h_K(K(U_2)+\ell(U_2))-h_K(K(U_2)+\ell(U_1))$. Because $\ell$
	is continuous, nondecreasing, and nonconstant on $[0,1]$, it
	cannot satisfy $\ell(u_1)=\ell(u_2)$ for all $u_1<p<u_2$, so
	$\ell(u_1)<\ell(u_2)$ on a nonempty open subset of
	$(0,p)\times(p,1)$. Strict monotonicity of $h_K$ yields
	$H_1^K(p)>H_\Pi^K(p)$, and affinity in the contamination weight
	gives \eqref{eq:strict_gross_gain} for all $0\le e<f\le1$.
	
	To prove part~(i), we construct a sequence of smooth Bernstein
	copula densities. Since $Q_v$ is continuous, nondecreasing, and
	nonconstant on $(1-p_\theta,1-m_0)$, there exist $a_1<a_2$ in
	$(1-p_\theta,1-m_0)$ with $Q_v(a_1)<Q_v(a_2)$. Fix any
	$d\in(1-a_1,p_\theta)$; then $m_0<1-a_2<1-a_1<d<p_\theta$, so
	$\ell(1-a_2)<\ell(1-a_1)$ and $\ell$ is nonconstant on
	$(m_0,d)$. For $n\ge2$, let
	$b_{n,i}(p):=\binom{n}{i}p^i(1-p)^{n-i}$ ($i=0,\ldots,n$),
	$k_n:=\lfloor nd\rfloor$, and
	$B_n(p):=\sum_{i=0}^{k_n}b_{n,i}(p)$. Using the Bernstein
	polynomial construction of \citet{sancetta2004bernstein},
	define the copula density of $(U,\tilde V)$ by
	\begin{equation}
		\label{eq:bernstein_reference}
		\widehat f_n(p,\tilde v)
		:=(n+1)\left[
		\frac{B_n(p)B_n(\tilde v)}{k_n+1}
		+\sum_{i=k_n+1}^n b_{n,i}(p)b_{n,i}(\tilde v)
		\right],
	\end{equation}
	and set $\delta_n:=n^{-1/2}$ and
	$f_n(p,\tilde v):=\delta_n+(1-\delta_n)\widehat f_n(p,\tilde v)$.
	Since $\int_0^1b_{n,i}(u)\dd u=1/(n+1)$, both marginals of
	$f_n$ are uniform, and $f_n$ is a $C^\infty$ polynomial density
	bounded below by $\delta_n>0$. Probabilistically, $\widehat f_n$
	is generated conditionally on $U=p$ by drawing
	$J\sim\mathrm{Binomial}(n,p)$, setting $L$ uniform on
	$\{0,\ldots,k_n\}$ if $J\le k_n$ and $L=J$ otherwise, and
	drawing $\tilde V\mid L\sim\mathrm{Beta}(L+1,n-L+1)$. Each
	transition preserves stochastic monotonicity, and mixing with
	independent uniform noise retains it, so $Y=Q_v(1-\tilde V)$ is
	stochastically decreasing in $U$ under the law $C_n$ induced by
	$f_n$.
	
	We next show that $\overline H_{\theta,n}\to0$ as $n\to\infty$.
	Because $p_\theta>m_0\ge0$, we have $s_\theta=1-p_\theta\in(0,1)$,
	and Assumption~\ref{ass:dist} ensures
	\[
	\underline\rho_\theta
	:=\inf_{p\in(p_\theta,1)}\rho(p)
	=(1+\theta)\inf_{s\in(0,s_\theta)}\g'(s)>0.
	\]
	Let $\phi(k,\tilde v):=u'(\varpi+Q_v(1-\tilde v)-k)$, which is
	uniformly continuous on the compact rectangle
	$[0,\bar t]\times[0,1]$. Given any $\varepsilon>0$, pick
	$\eta>0$ such that $|\phi(k,\tilde v)-\phi(k,p)|<\varepsilon$
	whenever $|\tilde v-p|<\eta$, and set $\Delta_d:=p_\theta-d>0$.
	Under $\widehat C_n$ given $U=p\in[p_\theta,1]$, Chebyshev's
	inequality yields
	\[
	\BP(J\le k_n)
	\le\BP\bigl(|J/n-p|\ge\Delta_d\bigr)
	\le\frac{1}{4n\Delta_d^2},
	\qquad
	\BP\bigl(|J/n-p|\ge\eta/3\bigr)
	\le\frac{9}{4\eta^2 n},
	\]
	while for $B_{n,i}\sim\mathrm{Beta}(i+1,n-i+1)$, its mean
	$(i+1)/(n+2)$ lies within $1/(n+2)$ of $i/n$ and its variance
	is at most $1/[4(n+3)]$; hence for $n+2>3/\eta$,
	$\sup_i\BP(|B_{n,i}-i/n|\ge2\eta/3)\le9/[4\eta^2(n+3)]$. Thus
	$\sup_{p\in[p_\theta,1]}\BP_{\widehat C_n}(|\tilde V-p|\ge\eta
	\mid U=p)\to0$, whence
	$\sup_{[p_\theta,1]\times[0,\bar t]}|\mathfrak m_{\widehat C_n}
	-\mathfrak m_1|\to0$. Since $\delta_n\to0$, it follows that
	\[
	\overline H_{\theta,n}
	\le\frac1{\underline\rho_\theta}
	\sup_{(p,k)\in[p_\theta,1]\times[0,\bar t]}
	|\mathfrak m_1(p,k)-\mathfrak m_{C_n}(p,k)|
	\longrightarrow0
	\qquad\text{as }n\to\infty.
	\]
	
	On the other hand, let $C^\circ$ denote the limit law of
	$(U,\tilde V)$ under which $\tilde V\sim\mathrm{Unif}(0,d)$
	independently of $U$ on $\{U\le d\}$ and $\tilde V=U$ on
	$\{U>d\}$. For every $\varphi\in C([0,1]^2)$,
	$\E_{\widehat C_n}[\varphi(p,\tilde V)\mid U=p]$ converges to
	$d^{-1}\int_0^d\varphi(p,\tilde v)\dd\tilde v$ for $p<d$ and to
	$\varphi(p,p)$ for $p>d$; by dominated convergence and
	$\delta_n\to0$, $C_n\to C^\circ$ weakly. For each
	$b\in[0,\bar\pi]$, set $h_b(z):=u'(\varpi-b-z)$. Because $u'$
	is strictly convex on $\mathbb R$, $(x,l)\mapsto h_b(x+l)$ is
	strictly supermodular: $h_b(x_2+l_2)+h_b(x_1+l_1)>
	h_b(x_1+l_2)+h_b(x_2+l_1)$ whenever $x_1<x_2$ and $l_1<l_2$.
	Since $C^-$ and $C^\circ$ agree on $\{U>d\}$ and $L_\theta=Q_X$
	on $[0,d]$, symmetrising over independent
	$U_1,U_2\sim\mathrm{Unif}(0,d)$ yields
	\[
	\Gamma_\theta^\circ(b)
	=\frac d2\,\E\Bigl[
	h_b\bigl(Q_X(U_1)+\ell(U_1)\bigr)
	+h_b\bigl(Q_X(U_2)+\ell(U_2)\bigr)
	-h_b\bigl(Q_X(U_1)+\ell(U_2)\bigr)
	-h_b\bigl(Q_X(U_2)+\ell(U_1)\bigr)
	\Bigr].
	\]
	The integrand is nonnegative everywhere; because $Q_X$ is
	strictly increasing on $(m_0,d)$ and $\ell$ is continuous with
	$\ell(1-a_2)<\ell(1-a_1)$ inside $(m_0,d)$, it is strictly
	positive on a nonempty open product
	$I_1\times I_2\subset(m_0,d)^2$. Hence $\Gamma_\theta^\circ(b)>0$
	for every $b\in[0,\bar\pi]$, and continuity gives
	$\underline\Gamma_\theta^\circ:=\min_{b\in[0,\bar\pi]}
	\Gamma_\theta^\circ(b)>0$. By uniform continuity of $u'$ on
	$[w_-,w_+]$, the family $\{\Gamma_{\theta,n}(\cdot)\}$ is
	equicontinuous on $[0,\bar\pi]$, so
	$\Gamma_{\theta,n}\to\Gamma_\theta^\circ$ uniformly and
	$\underline\Gamma_{\theta,n}\to\underline\Gamma_\theta^\circ>0$.
	
	Fixing $n$ large enough that
	$\overline H_{\theta,n}<\underline\Gamma_{\theta,n}$ and putting
	$c_n(p,v):=f_n(p,1-v)$, any continuous copula density $c$ on
	$[0,1]^2$ satisfies
	$|\mathfrak m_{C_c}(p,k)-\mathfrak m_{C_n}(p,k)|
	\le K_\phi\|c-c_n\|_\infty$ for all
	$(p,k)\in[0,1]\times[0,\bar t]$, whence
	$|\overline H_\theta(c)-\overline H_\theta(c_n)|\le
	(K_\phi/\underline\rho_\theta)\|c-c_n\|_\infty$ and
	$|\underline\Gamma_\theta(c)-\underline\Gamma_\theta(c_n)|\le
	K_\phi\|c-c_n\|_\infty$. Choosing $\varepsilon_0\in(0,\delta_n)$
	small enough that $\|c-c_n\|_\infty<\varepsilon_0$ implies
	$c>0$ and $\overline H_\theta(c)<\underline\Gamma_\theta(c)$
	defines a nonempty, relatively $C^0$-open class
	$\mathcal D_\downarrow$ containing $c_n$. Since $\pi_1>0$
	depends only on $C^-$,
	Proposition~\ref{prop:primitive_contraction} together with the
	strict gross-hedging bound established above proves part~(i).
	
Turning to part~(ii), note that $Q_v(1)>Q_v(0)$, $\bar q>0$, and
$\min_{[w_-,w_+]}A_u>0$, so \eqref{eq:strict_primitive_margin}
forces $\min_{[0,1]}Q_v'>0$ and
$\delta_1:=\min_{[w_-,w_+]}A_u\cdot\min_{[0,1]}Q_v'
-\bar q[Q_v(1)-Q_v(0)]\max_{[w_-,w_+]}|A_u'|>0$. Writing
$y(p):=Q_v(1-p)$ and
$\bar A_u(z):=-\E[u''(z+Y)]/\E[u'(z+Y)]
=\E[A_u(z+Y)u'(z+Y)]/\E[u'(z+Y)]$, for every
$z\in[\varpi-\bar t,\varpi]$ we have
$\bar A_u(z)\le\max_{y\in[Q_v(0),Q_v(1)]}A_u(z+y)$, so the mean
value theorem yields
$[\bar A_u(z)-A_u(z+y(p))]^+\le[Q_v(1)-Q_v(0)]\max_{[w_-,w_+]}|A_u'|$,
and therefore
$-A_u(z+y(p))y'(p)-q(p)[\bar A_u(z)-A_u(z+y(p))]^+\ge\delta_1$ on
$(0,1)\setminus\{m_0\}$. For any copula density
	$c\in C^1([0,1]^2)$ with
	$\|c-1\|_{C^1}:=\|c-1\|_\infty+\|\partial_p c\|_\infty
	<\varepsilon<1/2$, we have $c>1/2$ and
	$\mathfrak m_{C_c}\in C^1([0,1]\times[0,\bar t])$ with
	$|\partial_p\log\mathfrak m_{C_c}(p,k)|\le C_1\varepsilon$ and
	$|A_{C_c}(p,k)-\bar A_u(\varpi-k)|\le C_2\varepsilon$
	uniformly on $[0,1]\times[0,\bar t]$ for constants $C_1,C_2$
	determined by $u',u''$ on $[w_-,w_+]$. Along any admissible
	path $k(p)=b+K(p)$ ($K\in\mathfrak R$, $b\in[0,\bar\pi]$) with
	$z(p):=\varpi-k(p)$, we have $0\le K'(p)\le q(p)\le\bar q$
	(with $q=0$ on $(0,m_0)$) and
	\begin{align*}
		\frac{\dd}{\dd p}
		\log\frac{\mathfrak m_1(p,k(p))}{\mathfrak m_{C_c}(p,k(p))}
		={}&-A_u\bigl(z(p)+y(p)\bigr)y'(p)
		-\partial_p\log\mathfrak m_{C_c}\bigl(p,k(p)\bigr)\\
		&+K'(p)\bigl[A_u\bigl(z(p)+y(p)\bigr)
		-A_{C_c}\bigl(p,k(p)\bigr)\bigr]\\
		\ge{}&\delta_1-(C_1+\bar q C_2)\varepsilon
	\end{align*}
	for a.e.\ $p\in(0,1)$. Moreover, $\pi_0(\Pi)>0$ provides some
	$K^*\in\mathfrak R$ with $F(K^*,\Pi)>F(Q_X,\Pi)$; by uniform
	continuity of $c\mapsto F(K,C_c)$, this strict inequality---and
	hence $\pi_0(c)>0$---persists for sufficiently small
	$\|c-1\|_\infty<\varepsilon$.
	
	Fix $\varepsilon\in(0,1/2)$ small enough that both
	$\delta_1>(C_1+\bar q C_2)\varepsilon$ and $\pi_0(c)>0$ hold
	for every $c\in\mathcal D_\uparrow:=\{c\in C^1([0,1]^2):
	\|c-1\|_{C^1}<\varepsilon\}$. Note that $\mathcal D_\uparrow$
	contains $\Pi$ ($c\equiv1$) as well as smooth
	Farlie--Gumbel--Morgenstern densities
	$c_\alpha(p,v):=1-\alpha(2p-1)(2v-1)$ for small $\alpha>0$,
	under which $\BP(V>y\mid U=p)=(1-y)[1-\alpha(2p-1)y]$ is
	strictly decreasing in $p$ for every $y\in(0,1)$ (so $Y$ is
	strictly stochastically decreasing in $U$). For any
	$c\in\mathcal D_\uparrow$ and $0\le e<f\le1$, the derivative
	bound makes
	$p\mapsto\mathfrak m_1(p,T_{K_e}(p))/\mathfrak m_{C_c}(p,T_{K_e}(p))$%
	---and hence
	$R_0(p)=\mathfrak m_f(p,T_{K_e}(p))/\mathfrak m_e(p,T_{K_e}(p))$%
	---strictly increasing on $[0,1]$, so
	Proposition~\ref{prop:global_Y_reallocation}(ii) yields
	$\pi_f\ge\pi_e\ge\pi_0>0$. Were $K_e=K_f=:K$, then
	$p_\theta>m_0$ would imply $c(p_\theta)=1$ and
	$\Phi_j^K(p_\theta)=\int_0^{p_\theta}m_j^K(t)\dt>0$
	($j\in\{e,f\}$); combined with \eqref{eq:common_retention} and
	$\pi(K)>0$, this would place
	$b_K:=\sup\{p\in[0,1]:K(p)=Q_X(p)\}$ in $(p_\theta,1)$ with
	$\Phi_e^K(b_K)=\Phi_f^K(b_K)=0$, forcing $G_f(b_K)=G_e(b_K)$ by
	\eqref{eq:two_cdf}. Yet strict monotonicity of $R_0$ makes
	$g_f/g_e$ strictly increasing on $[0,1]$, and putting
	$r_*:=g_f(b_K)/g_e(b_K)$ gives $G_f(b_K)<r_*G_e(b_K)$ and
	$1-G_f(b_K)>r_*(1-G_e(b_K))$, forcing $G_f(b_K)<G_e(b_K)$, a
	contradiction. Hence $K_e\ne K_f$, and since $p_\theta>0$,
	Proposition~\ref{prop:global_Y_reallocation}(ii) gives
	$\pi_f>\pi_e$. Together with \eqref{eq:strict_gross_gain}, this
	completes the proof of part~(ii).
\end{proof}
	
	\medskip
	\noindent\textit{Verification of
		Example~\ref{ex:smooth_dara_reversal}.}
	Under \eqref{eq:smooth_reversal_primitives}, $u'''(w)=e^{-w}+4e^{-2w}>0$,
	$A_u(w)=1+(1+e^w)^{-1}\in(1,2)$, $|A_u'(w)|\le1/4$, $q\equiv4$,
	$W''/W'\equiv2$, $p_\theta=3/5>0$, and
	$\rho(1^-)=2/(1-e^{-4/5})<4$. Because
	$e^a/\int_0^1e^{ap}\ddp=a/(1-e^{-a})>a$ for all $a>0$, at no
	insurance ($K=Q_X$, $\pi=0$) we have
	$m_1^{Q_X}(1)/\int_0^1 m_1^{Q_X}>5>\rho(1^-)$ and
	$m_0^{Q_X}(1)/\int_0^1 m_0^{Q_X}>4>\rho(1^-)$ under $C_0=\Pi$,
	forcing $\Phi<0$ near $p=1$ and hence $\pi_1>0$ and $\pi_0(\Pi)>0$. Moreover, $\bar q[Q_v(1)-Q_v(0)]\max_{[w_-,w_+]}|A_u'|
	\le4\cdot1\cdot\frac14=1<1+(1+e^\varpi)^{-1}
	=\min_{[w_-,w_+]}A_u\cdot\min_{[0,1]}Q_v'$, verifying
	\eqref{eq:strict_primitive_margin}; thus
	Theorem~\ref{thm:smooth_reversal}(i)--(ii) applies directly.
	
	To verify the coinsurance structure, note that for $C_0=\Pi$,
	$\partial_p\log\mathfrak m_\epsilon\in[0,2)$ and
	$A_\epsilon\in(1,2)$ give $-4A_\epsilon<\gamma_\epsilon<0$
	uniformly on $[p_\theta,1]\times[0,\bar t]\times[0,1]$. For the
	Bernstein densities $f_n$ (with $d<p_\theta$), the beta moments
	$\mu_{j,n,i}:=(n+1)\int_0^1b_{n,i}(u)e^{ju}\dd u$ ($j=1,2$)
	satisfy $\mu_{j,n,i}=e^{ji/n}+O(n^{-1})$ and (via integration by
	parts) $n(\mu_{j,n,i+1}-\mu_{j,n,i})=je^{ji/n}+O(n^{-1})$
	uniformly in $i$, while binomial tail probabilities for
	$J\le\lfloor nd\rfloor$ decay exponentially on $[p_\theta,1]$.
	Hence $\mathfrak m_{C_n}\to\mathfrak m_1$ in
	$C^1([p_\theta,1]\times[0,\bar t])$, where
	$\partial_p\log\mathfrak m_1=A_1\in(1,2)$, so
	$-4A_\epsilon<\gamma_\epsilon<0$ also holds uniformly on
	$[p_\theta,1]\times[0,\bar t]\times[0,1]$ for all large $n$ (and
	persists in $C^1$-subneighbourhoods of $\Pi$ and $f_n$). Along
	any optimal contract $K_\epsilon$, setting $h:=m/W'$, any
	component of $\{\Phi<0\}$ has $K_\epsilon'=0$ and
	$(\log h)'=\gamma_\epsilon<0$ (making $\Phi\circ W^{-1}$ strictly
	concave, ruling out two zero endpoints), while any component of
	$\{\Phi>0\}$ has $K_\epsilon'=4$ and
	$(\log h)'=\gamma_\epsilon+4A_\epsilon>0$ (making
	$\Phi\circ W^{-1}$ strictly convex, again ruling out two zero
	endpoints). Since $\Phi(p_\theta)>0$, $\Phi(1)=0$, and
	$\pi_\epsilon>0$, there exists $r_\epsilon\in(p_\theta,1)$ such
	that $\Phi>0$ on $[0,r_\epsilon)$ and $\Phi\equiv0$ on
	$[r_\epsilon,1]$, and \eqref{eq:arc} yields
	$0<(I_\epsilon)'<1$ a.e.\ on $(4r_\epsilon,4)$.

\subsection{Proof of Theorem~\ref{thm:ded}}
\label{app:thm_ded}

\begin{proof}
	For each $d\in[0,\bar x]$, put $p_d:=F_X(d)$,
	$m_d(p):=\mathfrak m_\epsilon(p,\pi(d)+K^d(p))$,
	$\lambda(d):=(1+\theta)\int_0^1 m_d(t)\dt$, and
	$\ell_d(p):=\int_p^1 m_d(t)\dt/\g(1-p)$ for $p\in[m_0,1)$. We
	first verify that $\ell_d$ is nondecreasing on $[p_\theta,1)$
	under either~\textup{(P)} or~\textup{(H)}.
	
	Under~\textup{(P)}, \eqref{eq:reference_sd} ensures that
	$\mathfrak m_{C_0}(p,k)$ is nondecreasing in $p$,
	as is $u'(g(p)-k)$. Since $\mathfrak m_\epsilon(p,\cdot)$ and
	$K^d$ are nondecreasing, $m_d$ is nondecreasing a.e.\ on
	$(0,1)$. For any $p_\theta\le p_1<p_2<1$, integrating
	$m_d(s)\le m_d(t)$ over $(p_1,p_2)\times(p_2,1)$, adding
	$(1-p_2)\int_{p_2}^1 m_d(t)\dt$, and dividing by
	$(1-p_1)(1-p_2)>0$ shows that
	$\bar m_d(p):=(1-p)^{-1}\int_p^1 m_d(t)\dt$ is nondecreasing on
	$[p_\theta,1)$. Since $H_{\g}(1-p)$ is nonincreasing on
	$[p_\theta,1)$, $\ell_d(p)=\bar m_d(p)/H_{\g}(1-p)$ is
	nondecreasing on $[p_\theta,1)$.
	
	Under~\textup{(H)}, let
	$D:=([0,\bar t]\cap\mathbb Q)\cup\{0,\bar t\}$. Intersecting
	the full-measure monotonicity sets of
	$p\mapsto\mathfrak m_\epsilon(p,k)/W'(p)$ over $k\in D$ with
	the full-measure set on which
	$\mathfrak m_\epsilon(p,\bar t)<\infty$ (so
	$k\mapsto\mathfrak m_\epsilon(p,k)$ is continuous on
	$[0,\bar t]$) produces a single full-measure set
	$E\subseteq(p_\theta,1)$ on which
	$p\mapsto\mathfrak m_\epsilon(p,k)/W'(p)$ is nondecreasing for
	every $k\in[0,\bar t]$ by continuity in $k$. For any
	$p_1<p_2$ in $E$, monotonicity of $K^d$ and
	$\mathfrak m_\epsilon(p_2,\cdot)$ yields
	\[
	\frac{m_d(p_1)}{W'(p_1)}
	=\frac{\mathfrak m_\epsilon\bigl(p_1,\pi(d)+K^d(p_1)\bigr)}{W'(p_1)}
	\le\frac{\mathfrak m_\epsilon\bigl(p_2,\pi(d)+K^d(p_1)\bigr)}{W'(p_2)}
	\le\frac{m_d(p_2)}{W'(p_2)}.
	\]
	For any $p_\theta\le p_1<p_2<1$, multiplying
	$m_d(s)/W'(s)\le m_d(t)/W'(t)$ by $W'(s)W'(t)>0$ and integrating
	over $(p_1,p_2)\times(p_2,1)$ gives
	$\g(1-p_2)\int_{p_1}^{p_2}m_d(s)\ds
	\le[\g(1-p_1)-\g(1-p_2)]\int_{p_2}^1 m_d(t)\dt$; adding
	$\g(1-p_2)\int_{p_2}^1 m_d(t)\dt$ and dividing by
	$\g(1-p_1)\g(1-p_2)>0$ again shows that $\ell_d$ is
	nondecreasing on $[p_\theta,1)$.
	
	Next, fix $d\in(0,\bar x)$ and small $h\ne0$ with
	$d+h\in(0,\bar x)$. Since $|[K^{d+h}(p)-K^d(p)]/h|\le1$ and
	$[K^{d+h}(p)-K^d(p)]/h\to\1_{\{p>p_d\}}$ for all $p\ne p_d$,
	\eqref{eq:premiumK} yields
	$|[\pi(d+h)-\pi(d)]/h|\le1+\theta$ and
	$\pi'(d)=-(1+\theta)\g(1-p_d)=-c(p_d)$ by dominated convergence.
	Applying the mean value theorem to
	$\widehat U_\epsilon(p,\cdot)$ bounds the difference quotient of
	$\widehat U_\epsilon(p,\pi(d)+K^d(p))$ in absolute value by
	$(2+\theta)\mathfrak m_\epsilon(p,\bar t)$, which is integrable
	by Assumption~\ref{ass:gint}. Letting $h\to0$ via dominated
	convergence gives
	\begin{equation}
		\label{eq:ded_psi_raw}
		\psi_\epsilon'(d)
		=-\int_0^1 m_d(p)\bigl[\pi'(d)+\1_{\{p>p_d\}}\bigr]\ddp
		=\g(1-p_d)\bigl[\lambda(d)-\ell_d(p_d)\bigr]
		=\Phi_d(p_d),
	\end{equation}
	where $\Phi_d(p):=\g(1-p)[\lambda(d)-\ell_d(p)]$ is the
	switching function \eqref{eq:Phi} of $K^d$; dominated
	convergence also gives $\psi_\epsilon\in C^1(0,\bar x)$.
	Whenever $d_\theta>0$ and $d\in(0,d_\theta]$, we have
	$c(p_d)\ge1$ and hence
	\begin{equation}
		\label{eq:below_dtheta}
		\psi_\epsilon'(d)=\Phi_d(p_d)\ge\int_0^{p_d}m_d(t)\dt>0,
	\end{equation}
	so every maximiser of $\psi_\epsilon$ on $[0,\bar x]$ belongs
	to $[d_\theta,\bar x]$.
	
	Let $d^*\in\argmax_{d\in[0,\bar x]}\psi_\epsilon(d)$. On
	$[m_0,p_\theta)$, $c(p)>1$ automatically forces
	$\Phi_{d^*}(p)>0$. If $d^*\in(0,\bar x)$, then
	$p_{d^*}>p_\theta$ and $\psi_\epsilon'(d^*)=0$, so
	$\ell_{d^*}(p_{d^*})=\lambda(d^*)$; monotonicity of $\ell_{d^*}$
	on $[p_\theta,1)$ yields $\Phi_{d^*}\ge0$ on $[p_\theta,p_{d^*}]$
	and $\Phi_{d^*}\le0$ on $[p_{d^*},1)$. If $d^*=0$, then
	$p_\theta=m_0$ by \eqref{eq:below_dtheta}, and the mean value
	theorem gives $d_n\downarrow0$ with $\psi_\epsilon'(d_n)\le0$,
	i.e.\ $\lambda(d_n)\le\ell_{d_n}(p_{d_n})$; letting $n\to\infty$
	(with $p_{d_n}=F_X(d_n)\downarrow m_0$) gives
	$\lambda(0)\le\ell_0(m_0)$ and hence $\Phi_0\le0$ on $[m_0,1)$
	by monotonicity of $\ell_0$. If $d^*=\bar x$, there exists
	$d_n\uparrow\bar x$ with $\ell_{d_n}(p_{d_n})\le\lambda(d_n)$;
	for any fixed $p\in[p_\theta,1)$, eventually $p<p_{d_n}$, so
	$\ell_{d_n}(p)\le\ell_{d_n}(p_{d_n})\le\lambda(d_n)$ and letting
	$n\to\infty$ yields $\Phi_{\bar x}(p)\ge0$ on $[p_\theta,1)$.
	In all three cases, Theorem~\ref{lem:vi} identifies $K^{d^*}$ as
	the unique global optimum $K_\epsilon$. Moreover, the interior
	case shows that any stationary point of $\psi_\epsilon$ on
	$(0,\bar x)$ must coincide with $d_\epsilon$, and continuity of
	$\psi_\epsilon'$ yields \eqref{eq:ded_psi_sign}.
\end{proof}

\subsection{Proof of Proposition~\ref{thm:demand}}
\label{app:thm:demand}

\begin{proof}
	For part~(i), assume $e_1<e_2$ (the case $e_1=e_2$ is trivial)
	and write $\epsilon=(1-t)e_1+te_2$ ($t\in[0,1]$). Because $K^d$
	and $\pi(d)$ do not depend on $\epsilon$,
	\begin{equation}
		\label{eq:affine_profile}
		\psi_\epsilon(d)=(1-t)\psi_{e_1}(d)+t\psi_{e_2}(d),
		\qquad d\in[0,\bar x].
	\end{equation}
	Suppose first that $\pi_{e_1}<\pi_{e_2}$ (equivalently
	$d_{e_1}>d_{e_2}$). By \eqref{eq:ded_psi_sign},
	$\psi_\epsilon'>0$ on $(0,d_{e_2})$ and $\psi_\epsilon'<0$ on
	$(d_{e_1},\bar x)$, so $d_\epsilon\in[d_{e_2},d_{e_1}]$ on
	$\mathcal E$. On $(d_{e_2},d_{e_1})$,
	$\psi_{e_2}'(d)<0<\psi_{e_1}'(d)$, so $\psi_\epsilon'(d)$ is
	strictly decreasing in $\epsilon$; were
	$d_{\epsilon_2}>d_{\epsilon_1}$ for some
	$e_1\le\epsilon_1<\epsilon_2\le e_2$, any
	$d\in(d_{\epsilon_1},d_{\epsilon_2})$ would satisfy
	$\psi_{\epsilon_1}'(d)<0<\psi_{\epsilon_2}'(d)$ by
	\eqref{eq:ded_psi_sign}, a contradiction. Hence $d_\epsilon$ is
	nonincreasing and $\pi_\epsilon$ is nondecreasing on
	$\mathcal E$; the cases $\pi_{e_1}>\pi_{e_2}$ and
	$\pi_{e_1}=\pi_{e_2}$ follow identically. Moreover, if
	$\pi_{e_1}\ne\pi_{e_2}$ and two distinct radii
	$\epsilon_1,\epsilon_2\in\mathcal E$ shared a partial deductible
	$d^*\in(0,\bar x)$, then
	$\psi_{\epsilon_1}'(d^*)=\psi_{\epsilon_2}'(d^*)=0$ together
	with \eqref{eq:affine_profile} would force
	$\psi_{e_1}'(d^*)=\psi_{e_2}'(d^*)=0$ and hence
	$d_{e_1}=d^*=d_{e_2}$, a contradiction.
	
	For part~(ii), substituting \eqref{eq:shares} into
	\eqref{eq:ded_psi_raw} gives \eqref{eq:ded_foc}, where
	\[
	S_\epsilon(d)
	=\frac{(1-\epsilon)D_0(d)S_0(d)+\epsilon D_1(d)S_1(d)}
	{(1-\epsilon)D_0(d)+\epsilon D_1(d)}
	\]
	moves strictly monotonically from $S_0(d)$ towards $S_1(d)$
	whenever $S_1(d)\ne S_0(d)$. At $d_*=d_e\in(0,\bar x)$,
	$S_e(d_*)=c(p_{d_*})$, so for every $f>e$ in $\mathcal E$,
	$\sgn(\psi_f'(d_*))=\sgn(S_e(d_*)-S_f(d_*))
	=\sgn(S_0(d_*)-S_1(d_*))$. By \eqref{eq:ded_psi_sign} and
	$\pi'(d)<0$, this yields \eqref{eq:demand_direction}.
	
	For part~(iii), fix $d\in(0,\bar x)$, put
	$\chi_d(p):=m_1^d(p)/m_0^d(p)$, and let $\mathbb M_d$ be the
	probability measure on $(0,1)$ with strictly positive density
	$\rho_d(p):=m_0^d(p)/D_0(d)$ and
	$\beta_d:=\mathbb M_d(U>p_d)\in(0,1)$. By \eqref{eq:shares},
	\begin{equation}
		\label{eq:share_cov_gap}
		S_1(d)-S_0(d)
		=\frac{\Cov_{\mathbb M_d}(\chi_d(U),\1_{\{U>p_d\}})}
		{\E_{\mathbb M_d}[\chi_d(U)]}
		=\frac{\beta_d(1-\beta_d)}{\E_{\mathbb M_d}[\chi_d(U)]}
		\Bigl(\E_{\mathbb M_d}[\chi_d(U)\mid U>p_d]
		-\E_{\mathbb M_d}[\chi_d(U)\mid U\le p_d]\Bigr).
	\end{equation}
	Setting $c_d:=\esssup_{p\in(0,p_d)}\chi_d(p)$, a.e.\
	monotonicity of $\chi_d$ gives
	$\E_{\mathbb M_d}[\chi_d(U)\mid U\le p_d]\le c_d
	\le\E_{\mathbb M_d}[\chi_d(U)\mid U>p_d]$, whence
	$S_1(d)\ge S_0(d)$ and $S_{e_2}(d)\ge S_{e_1}(d)$ for every
	$d\in(0,\bar x)$. Were $d_{e_1}<d_{e_2}$, any
	$d\in(d_{e_1},d_{e_2})$ would satisfy
	$\psi_{e_1}'(d)<0<\psi_{e_2}'(d)$ by \eqref{eq:ded_psi_sign},
	forcing $S_{e_2}(d)<c(p_d)<S_{e_1}(d)$ via \eqref{eq:ded_foc},
	a contradiction; thus $\pi_{e_1}\le\pi_{e_2}$, and part~(i)
	makes $\pi_\epsilon$ nondecreasing on $\mathcal E$. Finally, if
	$\chi_{d_*}$ is not a.e.\ constant at $d_*=d_e\in(0,\bar x)$,
	then $\chi_{d_*}=c_{d_*}$ cannot hold a.e.\ on both $(0,p_{d_*})$
	and $(p_{d_*},1)$, so at least one conditional-expectation
	inequality is strict because $\rho_{d_*}>0$ a.e., giving
	$S_1(d_*)>S_0(d_*)$ and $\pi_f>\pi_e$ by part~(ii).
\end{proof}

	\subsection{Proof of Theorem~\ref{thm:rdu_attainability}}
	\label{app:rdu_attainability}

		\begin{proof}
			
			Write $h=h_{\omega,\epsilon}$ and $Z=e^{-\eta Y}$.
			Both variables are integrable, and a change of variables
			in \eqref{eq:implied_reference_kernel} gives
			\[
			\E[h(U)]=\E[Z]=M_\eta.
			\]
			
			\medskip
			\noindent\textit{Step 1: Necessity for contract values.}
			
			Suppose that $\omega$ is attainable in contract value
			under a reference coupling $C_0$.
			Let
			\[
			a_{C_0}(p)=\E_{C_0}[Z\mid U=p].
			\]
			Exponential utility and the change of variables
			$r=W(p)$ imply
			\[
			\int_0^1e^{\eta K(p)}
			[h(p)-a_{C_0}(p)]\ddp=0
			\qquad\text{for all }K\in\mathfrak R.
			\]
			In particular, $K=tQ_X$ is admissible for all
			$t\in[0,1]$.
			Thus
			\[
			\E_{C_0}\left[
			e^{\eta tX}(h(U)-a_{C_0}(U))
			\right]=0.
			\]
			Since $X$ is bounded, differentiating at $t=0$
			gives
			\[
			\E_{C_0}[X^n(h(U)-a_{C_0}(U))]=0
			\qquad(n=0,1,\ldots).
			\]
			Polynomial approximation on $[0,\bar x]$ implies
			\[
			\E[h(U)\mid X]
			=
			\E_{C_0}[a_{C_0}(U)\mid X]
			=
			\E_{C_0}[Z\mid X].
			\]
			Conditional Jensen's inequality establishes
			\eqref{eq:rdu_convex_order}.
			
			\medskip
			\noindent\textit{Step 2: Sufficiency for contract values.}
			
			Suppose that \eqref{eq:rdu_convex_order} holds and define
			\[
			A:=\E[h(U)\mid X].
			\]
			By the martingale coupling theorem of
			\citet{strassen1965}, there exists a probability kernel
			$\mathcal K(a,\dd z)$ such that a random variable
			$\widehat Z$, drawn conditionally on $U$ according to
			$\mathcal K(A,\dd z)$, satisfies
			\[
			\widehat Z\stackrel{d}{=}Z,
			\qquad
			\E[\widehat Z\mid U]=A.
			\]
			The construction may be performed on an extension
			of the probability space.
			
			Since $\widehat Z>0$ a.s., put
			\[
			\widehat Y=-\eta^{-1}\log\widehat Z.
			\]
			The joint law of $(U,\widehat Y)$ preserves both
			prescribed marginals and provides a reference coupling.
			
			Every admissible retention $K(U)$ is
			$\sigma(X)$-measurable.
			Consequently,
			\[
			\E[e^{\eta K(U)}\widehat Z]
			=
			\E[e^{\eta K(U)}A]
			=
			\E[e^{\eta K(U)}h(U)].
			\]
			Substitution of \eqref{eq:implied_reference_kernel}
			proves the required representation for every contract.
			
			\medskip
			\noindent\textit{Step 3: Exact attainability.}
			
			If $\omega$ is exactly attainable, differentiating
			\eqref{eq:induced_weight} gives
			\[
			h(U)=\E_{C_0}[Z\mid U]
			\quad\text{a.s.}
			\]
			Conditional Jensen's inequality proves necessity of
			\eqref{eq:rdu_convex_order_atomless}.
			
			Conversely, if
			$h(U)\preceq_{\mathrm{cx}}Z$, repeat the martingale
			coupling construction in Step~2 with $A=h(U)$.
			Then the resulting reference law satisfies
			$a_{C_0}(p)=h(p)$ a.e.
			Equation~\eqref{eq:rdu_density} gives equality of the
			weighting densities a.e. and hence equality of the
			weighting functions.
			
			Finally, if $m_0=0$, then $U=F_X(X)$ a.s.,
			so $\E[h(U)\mid X]=h(U)$.
			The support bounds in \eqref{eq:rdu_density_bounds}
			follow from those of the conditional expectation of $Z$.
			
		\end{proof}

	
	\section{Global Obstacle Characterisation and CARA Reduction}
	\label{subsec:ODE}
	
	Proposition~\ref{prop:obstacle} gives a local obstacle
	equation on an open regularity interval.
	We now establish the global equivalence, including
	sufficiency and uniqueness.
	
	Recall that
	\begin{equation}
		\label{eq:varphi_integral}
		\varphi(p)
		=
		\lambda-\int_p^1
		\mathfrak m_\epsilon(t,b+\bar K(t))\dt,
		\qquad
		b=\pi(\bar K).
	\end{equation}
	
	\begin{ass}[Global regularity]
		\label{ass:ode_regular}
		
		On $[0,1]\times[0,\bar t]$,
		$\mathfrak m_\epsilon$ and
		$\partial_k\mathfrak m_\epsilon$ are continuous,
		with $\partial_k\mathfrak m_\epsilon>0$.
		
		Moreover, $p\mapsto\mathfrak m_\epsilon(p,k)$ is
		absolutely continuous for each $k$;
		there exists a full-measure set $E\subseteq(0,1)$,
		independent of $k$, on which
		$\partial_p\mathfrak m_\epsilon(p,k)$ exists for all
		$k\in[0,\bar t]$; and there is a nonnegative
		$r\in L^1(0,1)$ such that
		\[
		|\partial_p\mathfrak m_\epsilon(p,k)|
		\le r(p)
		\]
		for all $p\in E$ and $k\in[0,\bar t]$.
		
	\end{ass}
	
	Let $H_\epsilon(p,\cdot)$ denote the inverse of
	$\mathfrak m_\epsilon(p,\cdot)$ on $[0,\bar t]$.
	For a candidate $\varphi$, set
	\[
	z(p):=H_\epsilon(p,\varphi'(p)),
	\]
	\[
	A(p):=\varphi''(p)
	-\partial_p\mathfrak m_\epsilon(p,z(p)),
	\qquad
	D(p):=\partial_k\mathfrak m_\epsilon(p,z(p)).
	\]
	
	\begin{thm}[Global obstacle characterisation]
		\label{thm:ODE}
		
		Under Assumption~\ref{ass:ode_regular} and the standing
		assumptions, the optimal retention is recovered by
		\begin{equation}
			\label{eq:recovery_general}
			\bar K(p)
			=
			H_\epsilon(p,\varphi'(p))-b
		\end{equation}
		from the unique solution of
		\begin{equation}
			\label{eq:ODE_general}
			\min\bigl\{
			\max\{A-qD,\lambda W-\varphi\},A
			\bigr\}=0
			\qquad\text{a.e.\ on }(0,1),
		\end{equation}
		with boundary and financing conditions
		\begin{equation}
			\label{eq:ODE_endogenous}
			\begin{aligned}
				\varphi'(0)&=\mathfrak m_\epsilon(0,b),
				&
				\varphi(1)&=\lambda,\\
				\varphi(0)&=\frac{\theta}{1+\theta}\lambda,
				&
				b&=\pi(\bar K).
			\end{aligned}
		\end{equation}
		
		The solution class consists of
		$\varphi\in W^{2,1}(0,1)$, $\lambda>0$,
		$0\le b\le\bar\pi$, with
		\[
		\varphi'(p)
		\in
		[\mathfrak m_\epsilon(p,0),
		\mathfrak m_\epsilon(p,\bar t)]
		\]
		for all $p\in[0,1]$, using the $C^1$ representative.
	\end{thm}
	
	\begin{proof}
		
		Assumption~\ref{ass:ode_regular} implies
		\[
		|\mathfrak m_\epsilon(t,k)-\mathfrak m_\epsilon(s,k)|
		\le\int_s^tr(v)\dd v.
		\]
		Compactness gives constants $0<d_0\le d_1<\infty$
		such that
		\[
		d_0\le\partial_k\mathfrak m_\epsilon\le d_1.
		\]
		
		\medskip
		\noindent\textit{Necessity.}
		
		For the optimal retention, $z=b+\bar K\in\AC[0,1]$,
		and
		\begin{align*}
			&|\mathfrak m_\epsilon(t,z(t))
			-\mathfrak m_\epsilon(s,z(s))|\\
			&\qquad\le
			d_1|z(t)-z(s)|+\int_s^tr(v)\dd v.
		\end{align*}
		Thus $\varphi'=\mathfrak m_\epsilon(\cdot,z)$
		is absolutely continuous and
		$\varphi\in W^{2,1}(0,1)$.
		
		Splitting the relevant difference quotient in the two
		arguments of the kernel gives
		\[
		\varphi''
		=
		\partial_p\mathfrak m_\epsilon(\cdot,z)
		+\partial_k\mathfrak m_\epsilon(\cdot,z)\bar K'
		\quad\text{a.e.}
		\]
		Hence
		\[
		A=D\bar K',
		\qquad
		A-qD=D(\bar K'-q),
		\qquad
		\lambda W-\varphi=-\Phi.
		\]
		The switching rule proves \eqref{eq:ODE_general}.
		The boundary conditions follow from
		\eqref{eq:varphi_integral}, $\bar K(0)=0$ and
		\[
		\lambda=(1+\theta)\int_0^1\varphi'(p)\ddp
		=(1+\theta)[\lambda-\varphi(0)].
		\]
		
		\medskip
		\noindent\textit{Sufficiency.}
		
		Conversely, given a solution $(\varphi,\lambda,b)$,
		put $z=H_\epsilon(\cdot,\varphi')$ and $K=z-b$.
		For $s<t$,
		\begin{align*}
			d_0|z(t)-z(s)|
			&\le
			|\mathfrak m_\epsilon(t,z(t))
			-\mathfrak m_\epsilon(t,z(s))|\\
			&\le
			|\varphi'(t)-\varphi'(s)|
			+\int_s^tr(v)\dd v.
		\end{align*}
		Thus $K\in\AC[0,1]$ and $A=DK'$ a.e.
		
		Put $V=\lambda W-\varphi$.
		Since $A-qD\le A$, the obstacle equation implies
		$A\ge0$ and $A-qD\le0$.
		It follows that $0\le K'\le q$ a.e.
		
		Where $V<0$, the obstacle equation forces
		$A-qD=0$, and hence $K'=q$.
		Where $V>0$, it forces $A=0$, and hence $K'=0$.
		The left derivative boundary gives $K(0)=0$.
		
		Finally, inversion and $\varphi(1)=\lambda$
		show that $\varphi-\lambda W$ is the switching
		integral in \eqref{eq:Phi}.
		The financing condition and the remaining boundary
		condition verify \eqref{eq:endogenous_multiplier}.
		Theorem~\ref{lem:vi} proves optimality.
		
		Uniqueness of the optimal retention determines
		$b$, $\lambda$ and $\varphi$ uniquely.
		
	\end{proof}
	
	\begin{cor}[Scalar-endowment representation]
		\label{cor:scalarode}
		
		Suppose
		\[
		\mathfrak m_\epsilon(p,k)=u'(\widetilde g(p)-k)
		\]
		for some absolutely continuous $\widetilde g$.
		Define
		\[
		h(z):=u''((u')^{-1}(z)).
		\]
		Then \eqref{eq:ODE_general} becomes
		\begin{equation}
			\label{eq:ODE_varphi}
			\min\left\{
			\max\left\{
			\varphi''-(\widetilde g'-q)h(\varphi'),
			\lambda W-\varphi
			\right\},
			\varphi''-\widetilde g'h(\varphi')
			\right\}=0
		\end{equation}
		a.e., with recovery formula
		\begin{equation}
			\label{eq:recovery}
			\bar K=\widetilde g-b-(u')^{-1}(\varphi').
		\end{equation}
		The boundary and financing conditions are those of
		Theorem~\ref{thm:ODE}.
	\end{cor}
	
	\begin{proof}
		Differentiating
		$\varphi'=u'(\widetilde g-b-\bar K)$ gives
		\[
		\varphi''=h(\varphi')(\widetilde g'-\bar K').
		\]
		Therefore $D=-h(\varphi')>0$ and
		$A=\varphi''-\widetilde g'h(\varphi')$.
		Substitution proves the result.
	\end{proof}

		The representation applies at $\epsilon=1$ with
		$\widetilde g(p)=\varpi+Q_v(1-p)$ whenever this
		function is absolutely continuous on $[0,1]$.
		Under exponential utility it applies with
		$\widetilde g=\varpi-\eta^{-1}\log a_\epsilon$
		whenever $a_\epsilon$ has a strictly positive
		absolutely continuous representative on $[0,1]$.

	\begin{cor}[Global parameter-free obstacle equation under CARA]
		\label{cor:cara_ode_global}
		
		Let $u(w)=-\eta^{-1}e^{-\eta w}$ and suppose that
		$a_\epsilon$ admits a strictly positive, absolutely
		continuous representative on $[0,1]$.
		
		The unique optimal retention is recovered by
		\begin{equation}
			\label{eq:cara_psi_recovery}
			\bar K(p)
			=
			\frac1\eta\log\frac{\psi'(p)}{\psi'(0)}
			-\frac1\eta\log\frac{a_\epsilon(p)}{a_\epsilon(0)}
		\end{equation}
		from the unique solution $\psi\in W^{2,1}(0,1)$,
		with $\psi'>0$ on $[0,1]$, of
		\begin{equation}
			\label{eq:cara_psi_global}
			\min\left\{
			\max\left\{
			\psi''-\left(\frac{a_\epsilon'}{a_\epsilon}
			+\eta q\right)\psi',
			W-\psi
			\right\},
			\psi''-\frac{a_\epsilon'}{a_\epsilon}\psi'
			\right\}=0,~~a.e.,
		\end{equation}
		 subject to
		\begin{equation}
			\label{eq:cara_psi_bc}
			\psi(0)=\frac{\theta}{1+\theta},
			\qquad
			\psi(1)=1.
		\end{equation}
	\end{cor}
	
	\begin{proof}
		
		Under the stated assumptions,
		$\mathfrak m_\epsilon(p,k)
		=e^{-\eta(\varpi-k)}a_\epsilon(p)$
		satisfies Assumption~\ref{ass:ode_regular}.
		
		For the solution of Theorem~\ref{thm:ODE}, put
		$\psi=\varphi/\lambda$.
		Since
		\[
		\lambda\psi'(p)
		=e^{-\eta(\varpi-b-\bar K(p))}a_\epsilon(p),
		\]
		dividing by the identity at $p=0$ gives
		\eqref{eq:cara_psi_recovery}.
		Moreover,
		\[
		\partial_p\mathfrak m_\epsilon
		=\frac{a_\epsilon'}{a_\epsilon}\varphi',
		\qquad
		D=\eta\varphi'.
		\]
		Dividing the obstacle equation by $\lambda>0$
		gives \eqref{eq:cara_psi_global}.
		
		Conversely, let $\psi$ satisfy
		\eqref{eq:cara_psi_global} and \eqref{eq:cara_psi_bc},
		and define $K$ by \eqref{eq:cara_psi_recovery}.
		Then $K\in\AC[0,1]$, $K(0)=0$, and
		\[
		K'
		=\frac1\eta
		\left(\frac{\psi''}{\psi'}
		-\frac{a_\epsilon'}{a_\epsilon}\right).
		\]
		The two differential expressions in the obstacle equation
		are respectively
		\[
		\eta\psi'(K'-q),
		\qquad
		\eta\psi'K'.
		\]
		Positivity of $\psi'$ implies $0\le K'\le q$ a.e.
		
		Set $b=\pi(K)$ and define
		\[
		\lambda
		=
		\frac{a_\epsilon(0)e^{-\eta(\varpi-b)}}{\psi'(0)}.
		\]
		Then
		\[
		\lambda\psi'(p)=\mathfrak m_\epsilon(p,b+K(p)),
		\]
		and integration gives
		\[
		\int_0^1\mathfrak m_\epsilon(p,b+K(p))\ddp
		=\frac{\lambda}{1+\theta}.
		\]
		The switching function is
		$\Phi=\lambda(\psi-W)$.
		The obstacle equation therefore enforces
		\eqref{eq:Kbar_cases}.
		Theorem~\ref{lem:vi} proves optimality.
		
		Uniqueness of the retention determines the normalised
		marginal-utility density and hence $\psi$ uniquely.
		
	\end{proof}
	
	
	\section{Numerical Approximation and Consistency}
	\label{app:numerical-implementation}
	
	\subsection{Endogenous convex discretisation}
	\label{app:disc}
	
	Partition the positive-loss rank domain $[m_0,1]$
	into $n$ cells
	\[
	m_0=p_0<p_1<\cdots<p_n=1
	\]
	aligned with known conditional-law breakpoints.
	Set
	\[
	x_i:=Q_X(p_i),
	\qquad
	\Delta x_i:=x_i-x_{i-1}>0,
	\]
	\[
	\Delta W_i:=W(p_i)-W(p_{i-1})
	=\g(1-p_{i-1})-\g(1-p_i)>0.
	\]
	
Parameterise the piecewise-linear approximation in monetary loss space by cellwise retention slopes $s_i\in[0,1]$:
	\[
	K_0^h:=0,
	\qquad
	K_i^h:=\sum_{j=1}^i s_j\Delta x_j,
	\qquad
	K_{i-\frac12}^h
	:=K_i^h-\frac12s_i\Delta x_i.
	\]
	
	The endogenous premium is approximated by
	\begin{equation}
		\label{eq:discrete_premium}
		\pi_h(\boldsymbol s)
		=
		(1+\theta)\sum_{i=1}^n
		\Delta W_i
		(x_{i-\frac12}-K_{i-\frac12}^h),
		\qquad
		x_{i-\frac12}:=\frac{x_{i-1}+x_i}{2}.
	\end{equation}
	The indemnities $I(x_i)=x_i-K_i^h$ are reconstructed
	piecewise linearly so that $0\le I'\le1$ holds
	identically.
	
	\subsection{Conditional moments and convex optimisation}
	\label{app:solvers}
	
	The numerical illustrations employ exponential or
	exponential-mixture utilities of the form
	\[
	u(w)
	=
	-\sum_{\ell=1}^L
	\frac{b_\ell}{\eta_\ell}
	e^{-\eta_\ell(w-w_{\mathrm{ref}})},
	\qquad
	b_\ell,\eta_\ell>0.
	\]
	For each component, define
	\[
	a_{\ell,\epsilon}(p)
	=
	(1-\epsilon)\E_{C_0}[e^{-\eta_\ell Y}\mid U=p]
	+\epsilon e^{-\eta_\ell Q_v(1-p)}.
	\]
	The corresponding integrated cell weights are
	\[
	w_{\ell,0}:=\int_0^{m_0}a_{\ell,\epsilon}(p)\ddp,
	\qquad
	w_{\ell,i}:=
	\int_{p_{i-1}}^{p_i}a_{\ell,\epsilon}(p)\ddp.
	\]
	
	Retaining the zero-loss weight $w_{\ell,0}$ is essential
	whenever $m_0>0$, since the premium enters wealth
	even in no-loss states.
	
	For the unbounded secondary exposures in Section~\ref{sec:tail}, the
	adverse cell weights under exponential utility are computed
	analytically via $\Delta H_i=H_Y(1-p_{i-1})-H_Y(1-p_i)$ with
	$H_Y(s):=\int_0^s e^{-\eta Q_v(v)}\dd v$, avoiding evaluation of the
	utility kernel at an infinite endpoint.

	The negative discrete expected utility is
	\begin{equation}
		\label{eq:discrete_objective}
		\begin{aligned}
			\mathcal L_h(\boldsymbol s)
			:=
			\sum_{\ell=1}^L
			\frac{b_\ell}{\eta_\ell}
			&e^{-\eta_\ell(\varpi-w_{\mathrm{ref}}
				-\pi_h(\boldsymbol s))}
			\left[
			w_{\ell,0}
			+\sum_{i=1}^n
			w_{\ell,i}e^{\eta_\ell K_{i-\frac12}^h}
			\right].
		\end{aligned}
	\end{equation}
	Minimising $\log\mathcal L_h$ over
		$\boldsymbol s\in[0,1]^n$ gives a smooth convex
		optimisation problem. The logarithm is used for
		numerical stability.
		
		Strict convexity of the continuous problem does not
		automatically carry over to this midpoint discretisation.
		For instance, under CARA utility and $m_0=0$,
		the objective, up to a positive rescaling and an
		additive constant, is
		\[
		\frac1\eta
		\log\left(\sum_{i=1}^n
		w_i e^{\eta K_{i-\frac12}^h}\right)
		-(1+\theta)\sum_{i=1}^n\Delta W_iK_{i-\frac12}^h.
		\]
		An admissible simultaneous shift of all midpoint
		retentions by $c$ changes this objective by $-\theta c$.
		In particular, at $\theta=0$, this is a flat direction.
		
		The consistency result below does not require uniqueness
		of the discrete optimiser.

	\paragraph{Structure of the numerical problem.}
	In endpoint-retention coordinates
		$\boldsymbol k=(K_1^h,\ldots,K_n^h)^\top$,
		write
		\[
		K_{i-\frac12}^h=\boldsymbol a_i^\top\boldsymbol k,
		\qquad
		\pi_h=C_h-\boldsymbol b^\top\boldsymbol k,
		\]
		where $\boldsymbol a_i$ has at most two consecutive
		nonzero entries. Put $\boldsymbol a_0=0$.
		
		The log-sum-exp objective then has Hessian
		\[
		\operatorname{Cov}_{P_h}
		\left(
		\eta_\ell(\boldsymbol a_i-\boldsymbol b)
		\right),
		\]
		where $P_h$ is the probability distribution obtained by
		normalising the exponential terms in
		\eqref{eq:discrete_objective}.
		Expanding this covariance gives a tridiagonal matrix
		plus a correction of rank at most three, and of rank
		at most one in the single-exponential case.
		A logarithmic barrier for the adjacent endpoint
		constraints contributes another tridiagonal matrix.
		
		This structure permits linear-complexity Newton steps
		using tridiagonal factorisation and a fixed-dimensional
		low-rank correction. Alternatively, projected-gradient
		methods can be implemented directly in slope coordinates
		using cumulative sums and reverse cumulative sums.

	\subsection{Consistency of the discretisation}
	\label{app:discrete_consistency}

		Let $h:=\max_i\Delta x_i$ denote the maximal mesh width
		in monetary loss space.
		Write $F_{\epsilon,h}=-\mathcal L_h$ for the discrete
		expected utility before the logarithmic transformation,
		using exact integrated cell moments.

		\begin{prop}[Uniform objective approximation and convergence]
			\label{prop:discrete_convergence}
			
			For $K\in\mathfrak R$, let $\boldsymbol s(K)$ denote
			its vector of cellwise average retention slopes.
			For all sufficiently small $h$, uniformly over
			$K\in\mathfrak R$ and $\epsilon\in[0,1]$,
			\begin{equation}
				\label{eq:discrete_uniform_error}
				\left|
				F_{\epsilon,h}(\boldsymbol s(K))
				-F(K,C_\epsilon^*)
				\right|\le Ch,
			\end{equation}
			where
			\[
			C=\frac{2+\theta}{2}
			\E[u'(\varpi+Y-\bar t)].
			\]
			
			Consequently, the optimal discrete value differs from
			the continuous optimal value by at most $Ch$.
			For every fixed $\epsilon$, any sequence of
			piecewise-linear reconstructions of discrete optimisers
			converges uniformly to $K_\epsilon$ as $h\to0$.
			
		\end{prop}
		
		\begin{proof}
			
			For each $K\in\mathfrak R$, set
			\[
			s_i(K):=
			\frac{K(p_i)-K(p_{i-1})}{\Delta x_i}
			\in[0,1].
			\]
			Both retention and indemnity are nondecreasing and
			vary by at most $\Delta x_i$ within the $i$th cell.
			Their deviations from the averages of their endpoint
			values are therefore bounded by $h/2$.
			
			It follows that
			\[
			|\pi_h(\boldsymbol s(K))-\pi(K)|
			\le\frac{1+\theta}{2}h.
			\]
			The difference between the exact and discretised total
			outflows is thus bounded by
			\[
			\frac{2+\theta}{2}h
			\]
			uniformly over all cells, including the zero-loss
			region.
			
			To justify the common marginal-utility envelope,
			observe that
			\[
			M_*:=\max_{K\in\mathfrak R}T_K(1)<\bar t.
			\]
			Indeed, the maximum exists by compactness.
			Equality would require both $\pi(K)=\bar\pi$
			and $K(1)=\bar x$, which is impossible because
			$\pi(K)=\bar\pi$ implies $K\equiv0$.
			Consequently, for sufficiently small $h$, every
			discrete total outflow also belongs to $[0,\bar t]$.
			
			The mean value theorem and Assumption~\ref{ass:gint}
			now give
			\[
			\left|
			F_{\epsilon,h}(\boldsymbol s(K))
			-F(K,C_\epsilon^*)
			\right|
			\le
			\frac{2+\theta}{2}h
			\E[u'(\varpi+Y-\bar t)].
			\]
			
			Every vector in $[0,1]^n$ admits a piecewise-linear
			reconstruction in the original feasible set.
			Taking suprema therefore proves the optimal-value
			bound.
			
			Let $K_{\epsilon,h}$ denote any reconstructed discrete
			optimiser. The preceding estimates imply
			\[
			0\le
			F(K_\epsilon,C_\epsilon^*)
			-F(K_{\epsilon,h},C_\epsilon^*)
			\le2Ch.
			\]
			By compactness, every sequence with $h\downarrow0$
			has a subsequence of reconstructed optimisers converging
			uniformly to some $\widehat K\in\mathfrak R$.
			Continuity of the objective implies optimality of
			$\widehat K$ for the continuous problem.
			Uniqueness yields $\widehat K=K_\epsilon$.
			The entire sequence therefore converges uniformly.
			
		\end{proof}
		The estimate concerns approximation of the loss domain
		with exact integrated conditional moments.
		Numerical quadrature and inexact optimisation introduce
		separate errors.

	\subsection{Discrete optimality diagnostics}
	\label{app:validation}

		For completeness, define
		\[
		b_{ij}:=
		\1_{\{i>j\}}+\frac12\1_{\{i=j\}},
		\qquad i=0,\ldots,n,\quad j=1,\ldots,n.
		\]
		The discrete marginal price associated with slope $s_j$
		is
		\[
		c_j^h
		=
		(1+\theta)
		\left(
		\sum_{i>j}\Delta W_i+\frac12\Delta W_j
		\right).
		\]
		
		Put $K_{-\frac12}^h:=0$ for the zero-loss state and let
		\[
		M_i^h
		=
		\sum_{\ell=1}^L b_\ell w_{\ell,i}
		\exp\left(
		-\eta_\ell[
		\varpi-w_{\mathrm{ref}}-\pi_h-K_{i-\frac12}^h
		]
		\right),
		\qquad i=0,\ldots,n.
		\]
		The normalised discrete switching function is
		\[
		\phi_j^h
		=
		c_j^h-
		\frac{\sum_{i=0}^n b_{ij}M_i^h}
		{\sum_{i=0}^n M_i^h}.
		\]
		Direct differentiation gives
		\[
		\frac{\partial F_{\epsilon,h}}{\partial s_j}
		=
		\Delta x_j
		\left(\sum_{i=0}^nM_i^h\right)\phi_j^h.
		\]
		Hence a scale-adjusted complementary-slackness residual
		is
		\begin{equation}
			\label{eq:discrete_residual}
			\max_{1\le j\le n}
			\max\left\{
			\frac{\phi_j^h(1-s_j)}{\g(1-p_{j-1})},
			-\frac{\phi_j^hs_j}{\g(1-p_{j-1})},
			0
			\right\}.
		\end{equation}
		A zero residual is equivalent to the discrete
		first-order optimality conditions.
		
		For unbounded tails, logarithmically graded grids in
		the tail probability resolve loss layers near
		$p=1$.
		The closed-form examples provide independent benchmarks
		for the discretisation, while \eqref{eq:arc} provides
		an analytical comparison on smooth coinsurance intervals.

	
	\section{Additional Examples and Comparative Statics}
	\label{sec:numerics}
	
	\subsection{An analytical example of expenditure contraction}
	\label{subsec:concave_example}
	
	\begin{example}[Falling expenditure with interior coinsurance]
		\label{ex:concave_falling}
		
		Let
		\[
		u(w)=-e^{-w},
		\qquad Q_X(p)=4p,
		\qquad Y\sim\mathrm{Unif}[-1,0],
		\]
		and take the strictly concave distortion
		\[
		\g(s)=\frac{1-e^{-2s}}{1-e^{-2}}.
		\]
		Then
		\[
		W'(p)=\frac2{e^2-1}e^{2p},
		\qquad
		\frac{W''(p)}{W'(p)}=2.
		\]
		
		Take $p_0=1/2$ and define $C_0$ to coincide with
		$C^-$ on $\{U>1/2\}$, so $Y=-U$ there.
		On $\{U\le1/2\}$, let $Y$ be independent of $U$
		with conditional law $\mathrm{Unif}[-1/2,0]$.
		
		This preserves the marginal distribution of $Y$,
		and
		\[
		a_\epsilon(p)=
		\begin{cases}
			(1-\epsilon)M_0+\epsilon e^p,
			&0\le p<1/2,\\
			e^p,&1/2\le p\le1,
		\end{cases}
		\]
		where
		\[
		M_0=2\int_0^{1/2}e^t\dt=2(e^{1/2}-1).
		\]
		
		On $(1/2,1)$,
		\[
		\gamma_\epsilon=1-2=-1\in(-4,0).
		\]
		For $r\in[1/2,1)$, consider
		\[
		K^r(p)=
		\begin{cases}
			4p,&0\le p\le r,\\
			3r+p,&r\le p\le1,
		\end{cases}
		\qquad
		I^r(x)=\frac34(x-4r)^+.
		\]
		This contract has an interior coinsurance rate $3/4$
		above its deductible.
		
		Set
		\[
		\widetilde m_\epsilon(p;r)
		=e^{K^r(p)}a_\epsilon(p),
		\qquad
		\widetilde\lambda(r)
		=\frac{e^2-1}{2}e^{3r}.
		\]
		On $[r,1]$,
		\[
		\widetilde m_\epsilon(p;r)
		=\widetilde\lambda(r)W'(p).
		\]
		On $[1/2,r)$,
		\[
		\frac{\widetilde m_\epsilon(p;r)}{W'(p)}
		=\frac{e^2-1}{2}e^{3p}
		<\widetilde\lambda(r).
		\]
		On $[0,1/2)$, the inequalities
		$M_0<e^{1/2}$ and $e^p<e^{1/2}$ give
		\[
		\frac{\widetilde m_\epsilon(p;r)}{W'(p)}
		<
		\frac{e^2-1}{2}e^{3/2}
		\le\widetilde\lambda(r).
		\]
		
		Consequently, whenever
		\[
		(1+\theta)
		\int_0^1\widetilde m_\epsilon(p;r)\ddp
		=\widetilde\lambda(r),
		\]
		the switching function is zero above $r$
		and strictly positive below $r$.
		Theorem~\ref{lem:vi} proves global optimality.
		
		Define
		\[
		I_{0,C_0}:=M_0\int_0^{1/2}e^{4p}\ddp,
		\qquad
		I_{0,C^-}:=\int_0^{1/2}e^{5p}\ddp,
		\]
		\[
		N_\epsilon(r)
		:=
		(1-\epsilon)I_{0,C_0}+\epsilon I_{0,C^-}
		+\int_{1/2}^r e^{5p}\ddp.
		\]
		Direct integration yields
		\[
		\Psi_\epsilon(r)
		:=
		\frac{\int_0^1\widetilde m_\epsilon(p;r)\ddp}
		{\widetilde\lambda(r)}
		=
		\frac2{e^2-1}
		\left[
		e^{-3r}N_\epsilon(r)
		+\frac{e^2-e^{2r}}2
		\right],
		\]
		with
		\[
		\Psi_\epsilon'(r)
		=
		-\frac6{e^2-1}e^{-3r}N_\epsilon(r)<0.
		\]
		
		Chebyshev's integral inequality gives
		$I_{0,C^-}>I_{0,C_0}$.
		Hence $\Psi_\epsilon(r)$ is strictly increasing in
		$\epsilon$ and strictly decreasing in $r$.
		
		Choose
		\[
		1+\theta:=\frac1{\Psi_0(1/2)},
		\qquad \theta\simeq0.1418.
		\]
		Then $r(0)=1/2$ is the reference optimum.
		Furthermore,
		\[
		\Psi_1(1)
		=
		\frac2{e^2-1}\frac{e^2-e^{-3}}5
		<
		\frac2{e^2-1}\frac{e^2-e}2
		<
		\Psi_0(1/2)<\Psi_1(1/2).
		\]
		Thus the equation
		\[
		\Psi_\epsilon(r)=\Psi_0(1/2)
		\]
		has a unique root $r(\epsilon)\in[1/2,1)$, with
		\[
		r'(\epsilon)
		=
		\frac{I_{0,C^-}-I_{0,C_0}}
		{3N_\epsilon(r(\epsilon))}>0.
		\]
		
		The optimal contract
		\[
		I_\epsilon(x)
		=
		\frac34(x-4r(\epsilon))^+
		\]
		therefore preserves its coinsurance rate while strictly
		increasing its deductible and decreasing expenditure.

			The exposure reduction in this example is particularly
			transparent. The reference and adverse laws differ
			only on ranks below $1/2$, where the optimal retention
			does not change. Consequently,
		
		\[
		\Delta(K_\epsilon)
		=
		e^{-\varpi+\pi_\epsilon}
		(I_{0,C^-}-I_{0,C_0}).
		\]
	
			The reduction in exposure is generated entirely by the
			wealth preserved through lower insurance expenditure.
		
	\end{example}
	Figure~\ref{fig:ex_concave_falling} illustrates these schedules and the accompanying decline in dependence exposure.
	\paperfig[1]{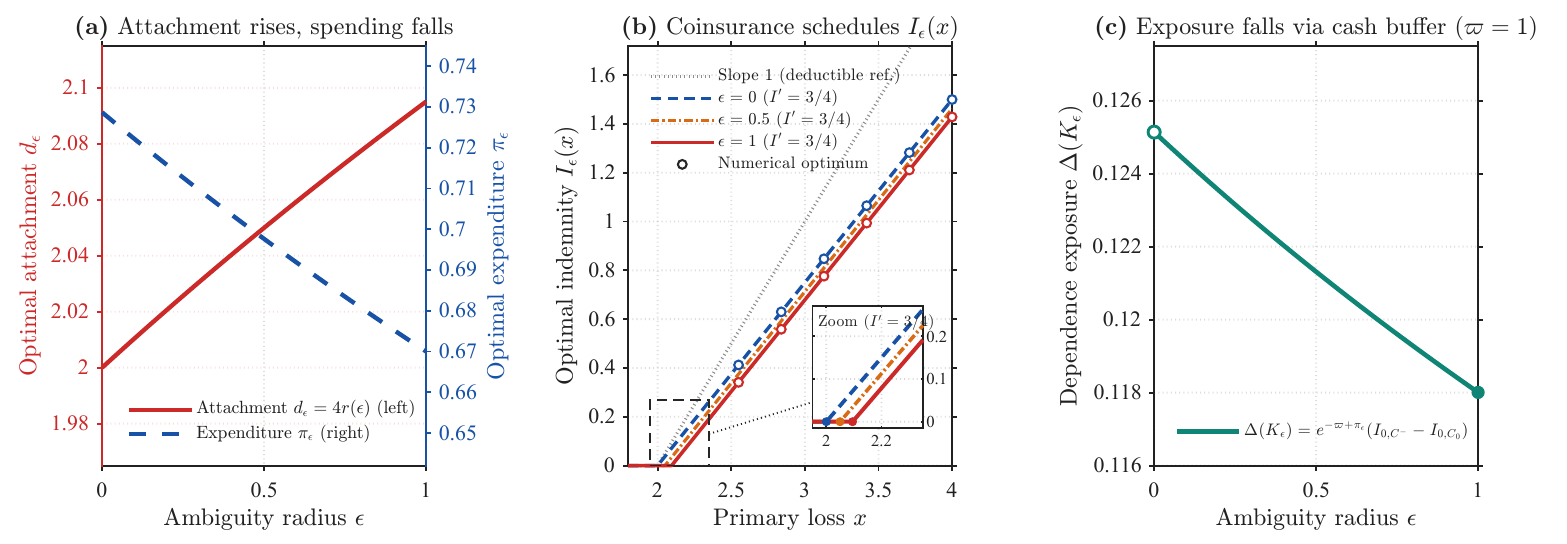}
	{fig:ex_concave_falling}{
			Expenditure contraction with a constant interior
			coinsurance rate in Example~\ref{ex:concave_falling}.
			\textbf{(a)} The attachment increases from approximately
			$2.000$ to $2.095$, while expenditure decreases from
			approximately $0.729$ to $0.670$.
			\textbf{(b)} The analytical indemnities and numerical
			solutions.
			\textbf{(c)} Dependence exposure at $\varpi=1$.}
	
	\subsection{Full insurance without a no-loss atom}
	\label{subsec:dara_full_example}
	
	\begin{example}[A DARA transition from coinsurance to full insurance]
		\label{ex:signed}
		
		Let $Q_X(p)=p$, $Q_v(s)=2s-1$,
		$C_0=\Pi$, $\theta=0$, and
		\[
		u(w)=-e^{-(w-1)}-\frac12e^{-2(w-1)}.
		\]
		This utility exhibits DARA with $1<A_u(w)<2$.

			Choose an increasing pricing density $W'$,
			and hence a strictly concave distortion $\g$,
			by setting
		
		\[
		M(k):=\E[u'(1+Y-k)],
		\qquad
		Z_0:=\int_0^1M(t/2)\dt,
		\]
		\[
		W'(p):=\frac{M(p/2)}{Z_0},
		\qquad
		\pi_0:=\frac12\int_0^1p\dw(p),
		\qquad
		\varpi:=1+\pi_0.
		\]
		Here
		\[
		M(p/2)
		=
		\sinh(1)e^{p/2}
		+\frac12\sinh(2)e^p.
		\]
		
		At $\epsilon=0$, setting $K_0(p)=p/2$ gives
		\[
		\pi(K_0)=\pi_0,\qquad
		m(p)=M(p/2),\qquad
		\lambda_0=Z_0.
		\]
		Thus $m-\lambda_0W'\equiv0$, and
		Theorem~\ref{lem:vi} gives the unique optimum
		$I_0(x)=x/2$.
		
		At $\epsilon=1$, $y(p)=1-2p$ and
		$\bar\pi=2\pi_0$. Therefore
		\begin{align*}
			\frac{\dd}{\dd p}
			\log\frac{u'(1-\pi_0+y(p))}{W'(p)}
			&=
			2A_u(1-\pi_0+y(p))
			-\frac12\bar A_u(1-p/2)\\
			&>2-\frac12\cdot2=1.
		\end{align*}
		Proposition~\ref{prop:fair}(i) gives full insurance.
		
			Moreover, \eqref{eq:primitive_test} holds uniformly:
			its left-hand side exceeds two, whereas its right-hand
			side is less than one.
			Corollary~\ref{cor:general_independence} therefore
			gives nondecreasing expenditure throughout the ambiguity
			range and pointwise indemnity dominance over the
			reference contract.
			The full-insurance threshold is determined by
			Theorem~\ref{thm:full}.
	\end{example}
	Figure~\ref{fig:ex_signed} illustrates the full transition across $\epsilon\in[0,1]$.
	\paperfig[0.94]{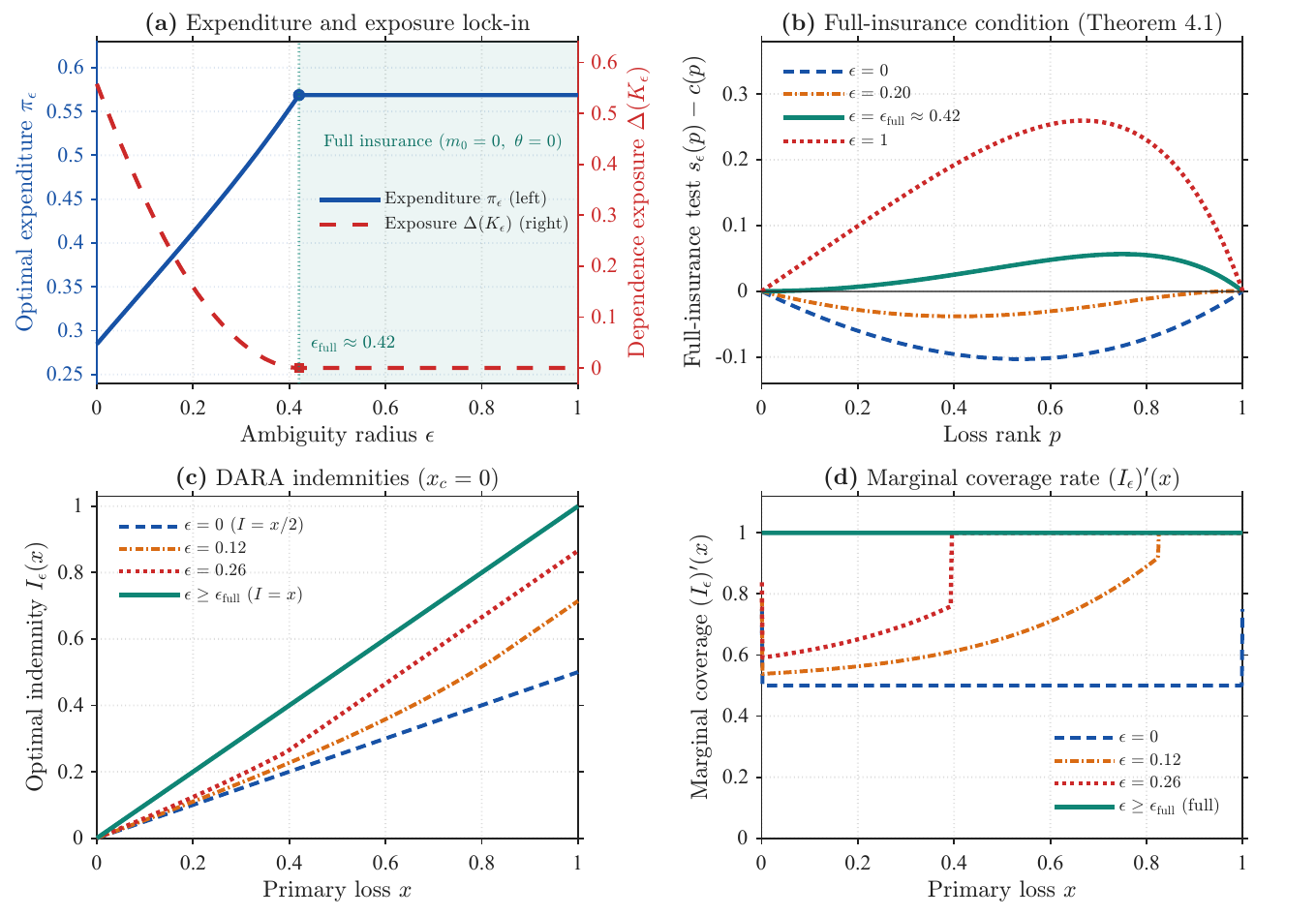}
	{fig:ex_signed}{
			Non-CARA preferences and full coverage without a
			zero-loss atom in Example~\ref{ex:signed}.
			\textbf{(a)} Expenditure and dependence exposure.
			\textbf{(b)} The full-insurance condition
			$s_\epsilon(p)-c(p)$, with critical radius
			approximately $0.42$.
			\textbf{(c)} Optimal indemnities between proportional
			coinsurance and full insurance.
			\textbf{(d)} Corresponding marginal indemnity rates.
		}

	\subsection{Equal tail indices under Prelec pricing}
	\label{subsec:prelec_example}
	
	\begin{example}[Boundary sensitivity at equal tail indices]
		\label{ex:prelec_critical}
		
		Under Prelec pricing \eqref{eq:tail_prelec_distortion},
		fix $t_0>0$ such that
		\[
		\beta_{\mathrm P}\alpha_{\mathrm P}
		t_0^{\alpha_{\mathrm P}-1}<1.
		\]
		For
		$c\in(0,t_0^{1-\alpha_{\mathrm P}}/\alpha_{\mathrm P})$,
		set
		\[
		r:=\log(1/s),\qquad
		\tau(s):=r+t_0
		\]
		and
		\begin{equation}
			\label{eq:prelec_critical_quantile}
			Q_{v,c}(s)
			=
			\eta^{-1}
			[-\tau(s)+c\tau(s)^{\alpha_{\mathrm P}}],
			\qquad s\in(0,1].
		\end{equation}
		
		Because $Q_{v,c}'(s)=(\eta s)^{-1}[1-c\alpha_{\mathrm P}\tau(s)^{\alpha_{\mathrm P}-1}]>0$
		and the adverse tail integral
		$H_{Y_c}(s):=\int_0^s e^{-\eta Q_{v,c}(v)}\dd v
		=e^{t_0}\int_{r+t_0}^\infty e^{-c\tau^{\alpha_{\mathrm P}}}\dd\tau<\infty$,
		the quantile is strictly increasing and satisfies
		Assumption~\ref{ass:gint}.
		It has $\nu=1=\kappa_{\mathrm P}$.
		
		Direct calculation gives
		\begin{align*}
			\g_{\mathrm P}'(s)e^{\eta Q_{v,c}(s)}
			={}&
			\beta_{\mathrm P}\alpha_{\mathrm P}
			e^{-t_0}r^{\alpha_{\mathrm P}-1}
			\exp\left[
			c(r+t_0)^{\alpha_{\mathrm P}}
			-\beta_{\mathrm P}r^{\alpha_{\mathrm P}}
			\right].
		\end{align*}
		Since
		$(r+t_0)^{\alpha_{\mathrm P}}
		-r^{\alpha_{\mathrm P}}\to0$,
		the product tends to zero when $c\le\beta_{\mathrm P}$
		and diverges when $c>\beta_{\mathrm P}$.
		
		In the first case,
		Proposition~\ref{prop:tail_race} gives terminal full
		marginal coverage at every positive ambiguity radius.
		In the second case,
		$H_{Y_c}(s)/\g_{\mathrm P}(s)\to0$,
		yielding an endogenous payout cap at every radius.
		
	\end{example}
	Figure~\ref{fig:ex_prelec_critical} displays the resulting upper-tail indemnity flip.
	\paperfig{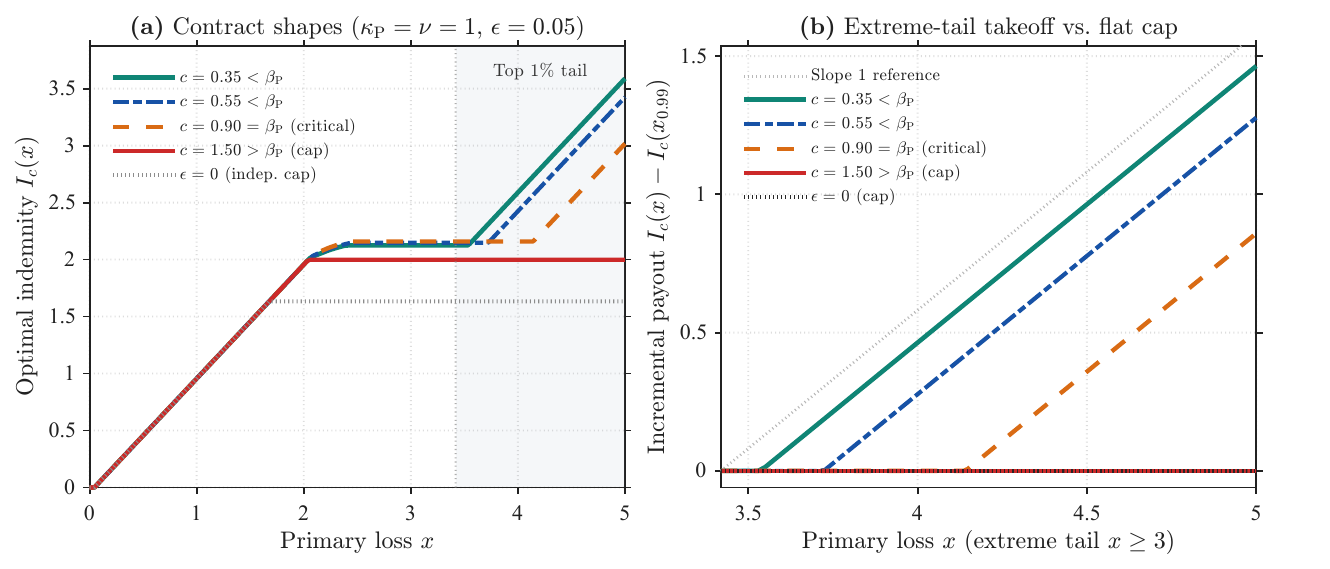}
	{fig:ex_prelec_critical}{
			Boundary-sensitive tail coverage in
			Example~\ref{ex:prelec_critical}.
			The parameters are $\alpha_{\mathrm P}=0.50$,
			$\beta_{\mathrm P}=0.90$, $t_0=1$, $\eta=1$,
			$C_0=\Pi$, $\theta=0.15$, $\epsilon=0.05$ and
			$Q_X(p)=5[1-(1-p)^{1/4}]$.
			\textbf{(a)} Optimal indemnities.
			\textbf{(b)} Incremental payments within the highest
			one per cent of primary-loss ranks.
			The critical specification $c=\beta_{\mathrm P}$
			has terminal full marginal coverage despite equal
			logarithmic tail indices.
		}

	\subsection{Comparative statics on a common baseline}
	\label{subsec:common_baseline}
	
	To compare pricing distortions, wealth effects and
	secondary dispersion on a common risk profile, fix
	$m_0=0.10$,
	\[
	X\mid X>0\sim5\,\mathrm{Beta}(1,3),
	\qquad
	\E[X]=1.125.
	\]
	Thus
	\[
	Q_X(p)
	=
	5\left[1-\left(\frac{1-p}{0.9}\right)^{1/3}\right]
	\qquad(p\ge0.1).
	\]
	
	Let $\theta=0.20$, $C_0=\Pi$ and
	\[
	Y_{\tau_Y}
	=
	\mu_Y+\tau_Yh_Y(2V-1),
	\qquad V\sim\mathrm{Unif}(0,1),
	\]
	with $(\mu_Y,h_Y)=(-0.35,1)$ and baseline
	$\tau_Y=1$.
	
	Alongside CARA utility with $\eta=1$, consider
	the exponential mixture
	\begin{equation}
		\label{eq:dara_mixture_baseline}
		u(w)
		=
		-\frac a{\eta_1}e^{-\eta_1(w-w_{\mathrm{ref}})}
		-\frac{1-a}{\eta_2}e^{-\eta_2(w-w_{\mathrm{ref}})},
	\end{equation}
	where
	\[
	(a,\eta_1,\eta_2,w_{\mathrm{ref}})
	=(0.5,0.5,1.5,2).
	\]
	Its absolute risk aversion equals one at $w=2$
	and decreases strictly from $1.5$ towards $0.5$
	as wealth increases.
	
		Figure~\ref{fig:unified_comparative} compares
		three changes in the common baseline. Panel~(a) varies the pricing distortion at a fixed
		ambiguity radius. Expected-value pricing produces a
		straight deductible, whereas concave distortions
		introduce coinsurance, and the inverse-$S$ Gaussian
		distortion generates a terminal payout cap. Panel~(b) distinguishes wealth-invariant CARA demand
		from the wealth sensitivity of the DARA specification.
		Panel~(c) varies the dispersion of the secondary cash
		flow at a fixed mean. Under independence, exponential
		utility separates the secondary risk from contract
		choice. Under adverse dependence, this separability
		no longer holds.

	\paperfig[1]{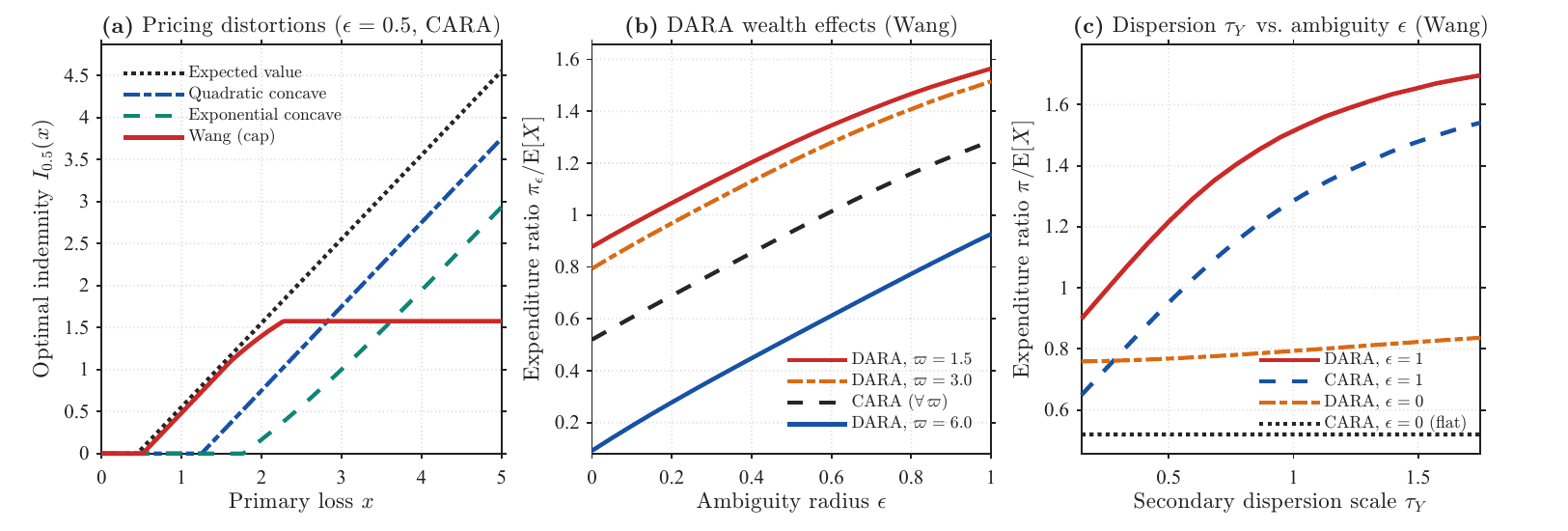}
	{fig:unified_comparative}{
			Comparative statics on a common baseline.
			\textbf{(a)} Optimal indemnities at $\epsilon=0.5$
			under expected-value, quadratic concave, exponential
			concave and Gaussian pricing.
			The quadratic coefficient is $0.7$, the exponential
			coefficient is $2.5$, and the Gaussian parameters
			are $(0.35,0.60)$.
			\textbf{(b)} Expenditure ratios under CARA and DARA
			preferences at different initial wealth levels.
			\textbf{(c)} Secondary dispersion at fixed mean under
			reference independence and complete dependence ambiguity.
			The DARA wealth in panel~(c) is $\varpi=3$.	}
	
	
	\clearpage

	
	\clearpage
	
	\begingroup
	\small
	\bibliographystyle{abbrvnat}
	\bibliography{insurance-general-references_new}
	\endgroup
	
\end{document}